\documentclass[journal]{IEEEtran}

\usepackage{cite}
\usepackage{amsmath,amssymb}
\usepackage{graphicx}
\usepackage{url}
\usepackage{booktabs}
\usepackage[hidelinks]{hyperref}

\newcommand{\issueurl}[1]{\url{https://github.com/The-OpenROAD-Project/OpenROAD/issues/#1}}

\graphicspath{{./images/}}

\usepackage{tikz}
\usetikzlibrary{arrows.meta,calc,positioning,decorations.pathreplacing,backgrounds,fit}
\usepackage{pgfplots}
\pgfplotsset{compat=1.18}
\usepgfplotslibrary{groupplots}
\colorlet{Flow}{black}
\colorlet{Eone}{blue}
\colorlet{Etwo}{violet}
\colorlet{Small}{orange}
\colorlet{Meas}{teal}
\colorlet{Thr}{red}%

\newcommand{\paperstart}[2]{\IEEEPARstart{#1}{#2}}

\begin{document}

\author{Christian~Pilato,~\IEEEmembership{Senior~Member,~IEEE}%
\thanks{C. Pilato is with Politecnico di Milano, Italy (e-mail: christian.pilato@polimi.it).}%
\thanks{This work has been submitted to the IEEE for possible publication. Copyright may be transferred without notice, after which this version may no longer be accessible.}%
}

\markboth{Submitted to IEEE Transactions on Computer-Aided Design of Integrated Circuits and Systems}%
{Pilato: Reproducible but Not Robust: An Empirical Study of Open-Source RTL-to-GDS Flows}

\title{Reproducible but Not Robust: An Empirical Study of Open-Source RTL-to-GDS Flows}

\maketitle

\begin{abstract}
Open-source RTL-to-GDS flows, such as OpenROAD-flow-scripts (ORFS) and LibreLane, can give a strong push to research on physical design, because AI agents can run them freely, and open PDKs let everyone use the same setup. Researchers assume that a result is reproducible if they fix its inputs: the tool versions, the PDK, the RTL and constraints, and the flow configuration and seeds, and they often compare methods with a single run. We test this assumption and the robustness of the result. We study two flows, five PDKs, and four main designs in about 1,900 runs. First, changing one hidden factor at a time never changes the metrics in the tested configurations. Then, we use equivalent inputs, which keep the design the same: new seeds, new signal names, and a new module order. In pools of 11 runs, these changes move the effective clock period by up to 8.7\% (32\% with a rare seed). In 18 of 21 ORFS cases, this noise is at least as large as a 2\% change of the target clock, and it can change whether timing passes or fails near a margin. A \emph{null tuner}, which keeps the best of 10 equivalent runs, finds an apparent improvement of up to 5.1\%. Seven of 28 published results cannot be separated from this noise. Our paired comparison tells if a gain is clear, only detectable, or noise: a single run can show 19.3\% less power when the median gain is 3.3\%. We release our data and framework.
\end{abstract}

\begin{IEEEkeywords}
open-source EDA, RTL-to-GDS, reproducibility, determinism, QoR noise, OpenROAD
\end{IEEEkeywords}

\IEEEpeerreviewmaketitle

\section{Introduction}
\label{sec:intro}

\paperstart{O}{pen-source} RTL-to-GDS flows, such as OpenROAD-flow-scripts (ORFS)~\cite{ajayi2019openroad,orfs} and LibreLane~\cite{librelane}, can give a strong push to research on physical design, flow tuning, and optimization based on machine learning (ML), large language models (LLMs), and AI agents: an agent can run, inspect, and change the flow many times, without licenses~\cite{ghose2025orfsagent,ghose2026audopeda}. A flow does not need an open PDK, but open PDKs, such as SKY130, GF180MCU, and IHP SG13G2, and academic libraries, such as ASAP7 and NanGate45, can be shared freely, so everyone can work with the same setup and compare results. For this reason, researchers usually assume that a result is reproducible if they publish its \emph{inputs}: the tool versions, the PDK, the design (the RTL and its constraints), and the flow configuration with its random seeds. Many papers report QoR differences of a few percent, often from a single run on each side~\cite{ghose2025orfsagent,ghose2026audopeda}, and tuning methods compare the best of hundreds or thousands of runs with one run that uses the default settings~\cite{jung2021metrics,ghose2025orfsagent}.

\begin{figure}[t]
  \centering
  \resizebox{\columnwidth}{!}{\begin{tikzpicture}[
  font=\sffamily\scriptsize,
  stage/.style={draw=Flow!60, fill=Flow!4, rounded corners=2pt, align=center, inner sep=3pt},
  io/.style={draw=Flow!70, fill=Flow!14, align=center, inner sep=3pt},
  panel/.style={draw=#1!65!black, fill=#1!6, rounded corners=4pt, inner sep=4pt},
  flow/.style={-{Stealth[length=4pt]}, thick, draw=Flow!60},
  into/.style={-{Stealth[length=4pt]}, semithick, densely dashed, draw=#1!65!black},
]
\node[io, text width=1.75cm] (in) {visible inputs:\\ tools, PDK,\\ design, scripts};
\node[stage, text width=2.6cm, right=0.45cm of in] (flow) {%
  \textbf{open RTL-to-GDS flow}\\[1pt] synthesis $\rightarrow$ \dots{} $\rightarrow$ routing};
\node[io, text width=1.35cm, right=0.45cm of flow] (out) {result:\\ QoR,\\ pass/fail};
\draw[flow] (in) -- (flow);
\draw[flow] (flow) -- (out);
\node[above=0.3cm of flow, text=Eone!65!black, align=center] (hid) {hidden factors};
\draw[into=Eone] (hid) -- (flow);
\node[above=0.3cm of in, text=Etwo!65!black, align=center] (eq) {equivalent inputs};
\draw[into=Etwo] (eq) -- (in);

\path let \p1=(in.south), \p2=(flow.south), \p3=(out.south), \p4=(in.west) in
  coordinate (rowbot) at (\x4+0.1cm,{min(\y1,\y2,\y3)-0.45cm});
\node[anchor=north west, text width=3.35cm, align=center] (qa) at (rowbot) {%
  {\color{Eone!65!black}\textbf{Reproducibility (E1)}}\\[1pt]
  {\itshape Same inputs, same result?}\\[1pt]
  change one hidden factor};
\node[anchor=north west, text width=3.35cm, align=center] (qb) at ($(qa.north east)+(0.45,0)$) {%
  {\color{Etwo!65!black}\textbf{Robustness (E2)}}\\[1pt]
  {\itshape Same design, similar result?}\\[1pt]
  change the inputs, not the design};
\path let \p1=(qa.south), \p2=(qb.south) in coordinate (iconbase) at (0pt,{min(\y1,\y2)-0.45cm});
\path let \p0=(iconbase), \p1=(qa.center) in coordinate (ia) at (\x1,\y0);
\path let \p0=(iconbase), \p1=(qb.center) in coordinate (ib) at (\x1,\y0);
\node[io, minimum width=0.55cm, minimum height=0.3cm, inner sep=1pt] (ra) at ($(ia)+(-0.55,0.15)$) {run};
\node[io, minimum width=0.55cm, minimum height=0.3cm, inner sep=1pt] (rb) at ($(ia)+(0.55,0.15)$) {run};
\node[text=Eone!65!black, font=\sffamily\footnotesize\bfseries] at ($(ia)+(0,0.15)$) {$\overset{?}{=}$};
\begin{scope}[shift={(ib)}, xscale=0.6, yscale=0.6]
  \fill[Etwo!20] plot[domain=-1.15:1.15, samples=40, smooth]
    (\x,{0.55*exp(-4*\x*\x)}) -- (1.15,0) -- (-1.15,0) -- cycle;
  \draw[Etwo!65!black, thick] plot[domain=-1.15:1.15, samples=40, smooth]
    (\x,{0.55*exp(-4*\x*\x)});
  \draw[Flow!60] (-1.3,0) -- (1.3,0);
  \coordinate (ib-l) at (-1.3,0);
  \coordinate (ib-r) at (1.3,0);
\end{scope}

\begin{pgfonlayer}{background}
  \node[panel=Eone, fit=(qa)(ra)(rb)] {};
  \node[panel=Etwo, fit=(qb)(ib-l)(ib-r)] {};
\end{pgfonlayer}
\end{tikzpicture}}
  \caption{The two questions of this paper. Reproducibility (E1): do hidden factors change the result of the same visible inputs? Robustness (E2): how much does the result change with inputs that describe the same design? In all the figures, the flow is gray, E1 is blue, and E2 is violet.}
  \label{fig:teaser}
\end{figure}
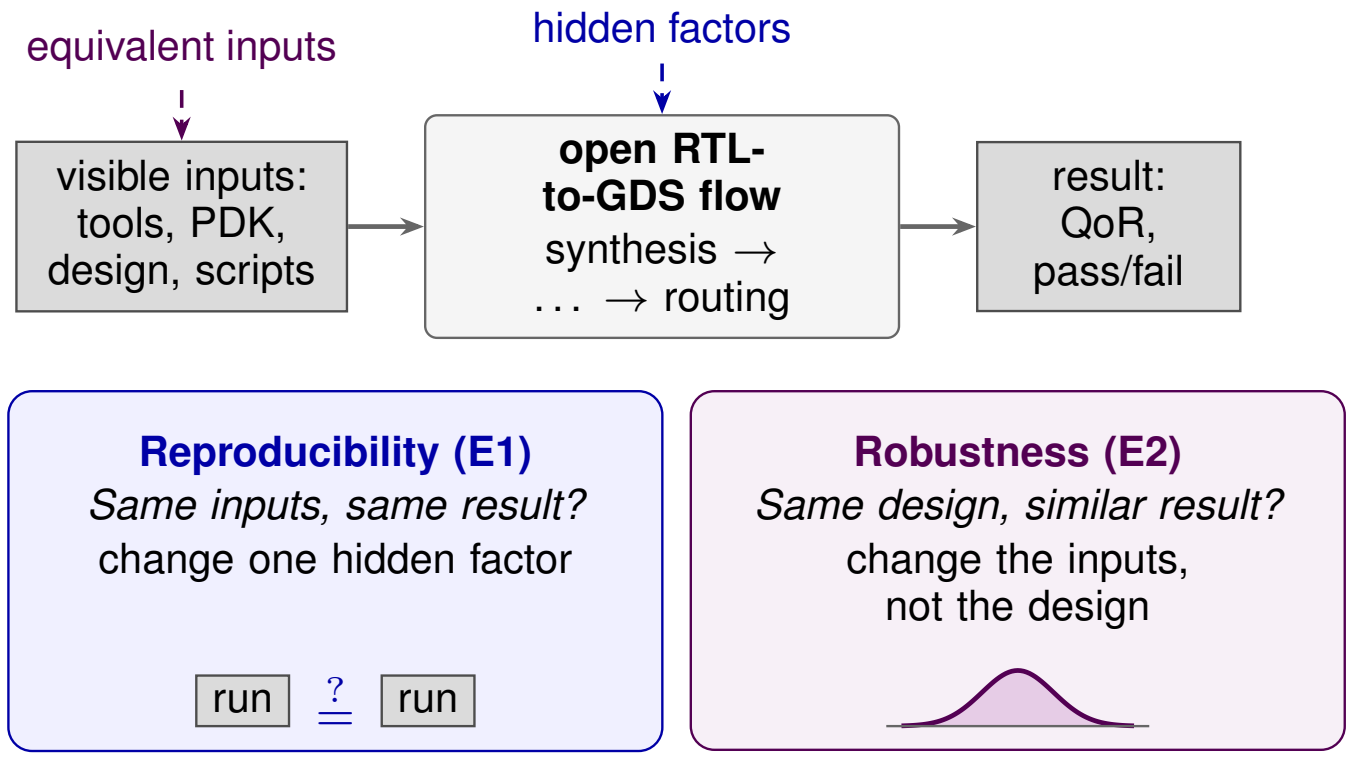

\begin{figure*}[t]
  \centering
  \resizebox{\textwidth}{!}{\begin{tikzpicture}[
  font=\sffamily\scriptsize,
  stage/.style={draw=Flow!60, fill=Flow!4, rounded corners=2pt,
    minimum width=1.5cm, minimum height=0.8cm, align=center, inner sep=1.5pt},
  io/.style={draw=Flow!70, fill=Flow!14,
    minimum width=1.5cm, minimum height=0.8cm, align=center, inner sep=1.5pt},
  tool/.style={font=\sffamily\scriptsize\itshape, text=black!60, align=center,
    text width=1.8cm, anchor=north, inner sep=0.5pt},
  art/.style={draw=Meas!60!black, fill=Meas!12, rounded corners=1pt, inner sep=1.2pt,
    anchor=north},
  ppa/.style={draw=Meas!60!black, fill=Meas!25, rounded corners=1pt, inner sep=1.2pt,
    anchor=north},
  eqtag/.style={draw=Etwo!65!black, fill=Etwo!12, text=Etwo!65!black, rounded corners=1pt,
    inner sep=1.5pt, font=\sffamily\scriptsize\bfseries},
  smtag/.style={draw=Small!80!black, fill=Small!12, text=Small!80!black, rounded corners=1pt,
    inner sep=1.5pt, font=\sffamily\scriptsize\bfseries},
  injA/.style={-{Stealth[length=4pt]}, thick, draw=Etwo!65!black},
  injB/.style={-{Stealth[length=4pt]}, thick, draw=Small!80!black},
  flow/.style={-{Stealth[length=4pt]}, thick, draw=black!60},
]
\colorlet{classA}{Etwo!65!black}%
\colorlet{classB}{Small!80!black}%

\node[io]    (rtl) at (0,0)  {RTL\\+ SDC};
\node[stage] (syn) at (2,0)  {Logic\\synthesis};
\node[stage] (fp)  at (4,0)  {Floorplan};
\node[stage] (pl)  at (6,0)  {Placement};
\node[stage] (cts) at (8,0)  {CTS};
\node[stage] (grt) at (10,0) {Global\\routing};
\node[stage] (drt) at (12,0) {Detailed\\routing};
\node[stage] (fin) at (14,0) {Finishing\\\& signoff};
\node[io]    (gds) at (16,0) {GDS};

\foreach \src/\dst in {rtl/syn, syn/fp, fp/pl, pl/cts, cts/grt, grt/drt, drt/fin, fin/gds}
  \draw[flow] (\src.east) -- (\dst.west);

\foreach \n/\t in {syn/{Yosys, ABC or syn}, fp/{IO placer, PDN}, pl/{RePlAce, OpenDP},
                   cts/{TritonCTS, Resizer}, grt/{FastRoute}, drt/{TritonRoute},
                   fin/{OpenSTA, KLayout}}
  \path (\n.south) ++(0,-0.05) node[tool] {\t};

\path (syn.south) ++(0,-0.72) node[art] {netlist\,\#};
\foreach \n in {fp, pl, cts, grt, drt}
  \path (\n.south) ++(0,-0.72) node[art] {ODB\,\#};
\path (fin.south) ++(0,-0.72) node[ppa] {PPA};
\path (gds.south) ++(0,-0.72) node[art] {GDS\,\#};

\node[eqtag, anchor=south west] (tRTL) at ($(rtl.north west)+(-0.1,0.35)$) {signal names, module order};
\draw[injA] (tRTL.south -| rtl.north) -- (rtl.north);
\node[smtag, anchor=north] (tSDC) at ($(rtl.south)+(0,-0.35)$) {clock period $\pm$};
\draw[injB] (tSDC.north) -- (rtl.south);
\node[smtag, anchor=south] (tFP) at ($(fp.north)+(0,0.35)$) {utilization $\pm$};
\draw[injB] (tFP.south) -- (fp.north);
\foreach \n in {pl, grt, drt} {
  \node[eqtag, anchor=south] (t\n) at ($(\n.north)+(0,0.35)$) {seed (ORFS)};
  \draw[injA] (t\n.south) -- (\n.north);
}

\node[anchor=north, align=center, inner sep=1pt] at ($(cts.south)+(0,-1.45)$) {%
  \fcolorbox{classA}{Etwo!12}{\rule{0pt}{5pt}\hspace{9pt}}\,\textcolor{classA}{$\boldsymbol{\rightarrow}$}~where an equivalent input change (E2) enters\qquad
  \fcolorbox{classB}{Small!12}{\rule{0pt}{5pt}\hspace{9pt}}\,\textcolor{classB}{$\boldsymbol{\rightarrow}$}~where a small real change (E2) enters\\[3pt]
  \textcolor{Eone!65!black}{hidden factors (E1), such as build, CPU, and threads: all stages}\qquad
  \fcolorbox{Meas!60!black}{Meas!12}{\#}~hashed after the stage\qquad
  \fcolorbox{Meas!60!black}{Meas!25}{PPA}~main metrics};
\end{tikzpicture}}
  \caption{RTL-to-GDS flow used in this work. ORFS and LibreLane use OpenROAD and, in most cases, Yosys (ORFS uses \texttt{syn} in some cases). LibreLane also runs Magic and Netgen for signoff; ORFS runs LVS with KLayout only on SKY130. Colored labels: where the changes of E2 enter the flow (violet: equivalent inputs; orange: small real changes). Labels under the stages: hashed files and metrics. Hidden factors act on all the stages.}
  \label{fig:eda_flow}
\end{figure*}
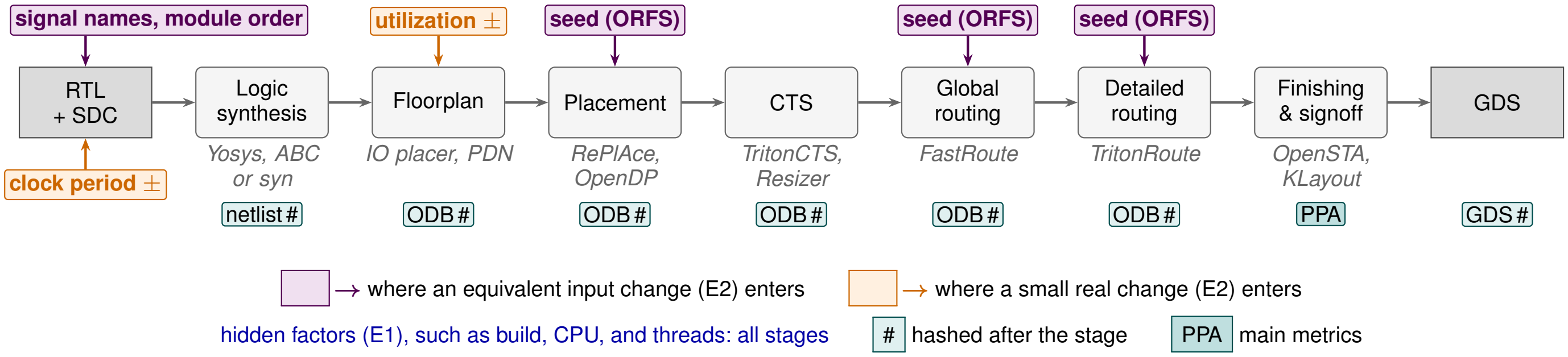

These comparisons assume that the result of a run depends only on its inputs, and that a small difference between two runs comes from the method. Neither assumption is obvious. First, a run also depends on hidden factors, such as the build of the tools, the threads, and the CPU, and the developers of OpenROAD have found cases where these factors changed the result~\cite{or9781,or10023,or10336}. Second, implementation tools are deterministic but chaotic~\cite{kahng2002noise,jeong2010chaos}: a change that keeps the design the same, such as a new order of the netlist, can move the routed wirelength of a commercial tool by up to 7\%~\cite{chan2020noise}. The developers of ORFS know this: their regression checks accepted up to 15\% more standard-cell area before they reported a regression~\cite{orfsrules}. However, as far as we know, no study has measured how much the result of a complete open RTL-to-GDS flow changes, and how this compares with the improvements that papers report.

In this paper, we separate two questions (Fig.~\ref{fig:teaser}). \emph{Reproducibility} (E1): with the same inputs, do we get the same result? We change one hidden factor at a time, from the state of the process to the CPU, and we hash the files after each stage of the flow. For the metrics, the answer is yes, and only a few files change. \emph{Robustness} (E2): with inputs that describe the same design, do we get a similar result? We use \emph{equivalent inputs}, which change nothing real: new seeds, new signal names, and a new order of the modules. Here, the answer is no: in pools of 11 runs, the noise threshold of the effective clock period reaches 8.7\% (32\% with a rare seed), the noise is often larger than the effect of a real change of the clock period, it can change whether timing passes or fails near a margin, and 7 of the 28 published results that we checked cannot be separated from it. So, a fixed seed makes a run reproducible, but it only hides the variation: the run is reproducible but not robust. Our study uses two flows, five PDKs, four main designs, and about 1,900 runs, and we release all its code and data, so that anyone can repeat every run and every figure. 

This paper makes the following contributions:
\begin{itemize}
  \item A method that separates the two questions: a ladder of hidden factors, with three result strengths and the first stage that differs (Sections~\ref{sec:method-ladder}, \ref{sec:method-strength}, and \ref{sec:method-stage}), and equivalent inputs, with a noise threshold, a paired comparison that tells if a gain is clear, only detectable, or noise, and a null tuner that shows how much improvement comes only from choosing the best of many runs (Sections~\ref{sec:method-equiv}, \ref{sec:method-verdicts}, and \ref{sec:method-nulltuner}).
  \item An open-source framework that runs all the experiments and records their provenance (Section~\ref{sec:setup}).
  \item A measurement of reproducibility under hidden factors (Sections~\ref{sec:res-ladder} and~\ref{sec:res-causes}) and, above all, of robustness under equivalent inputs: a noise threshold for each case and metric, its effect on pass or fail decisions, and its size as an equivalent change of the clock period (Section~\ref{sec:res-fragile}).
  \item An evaluation of real changes of the flow and of 28 published results against this noise (Sections~\ref{sec:res-paired} and~\ref{sec:res-nulltuner}), and recommendations (Section~\ref{sec:recommendations}).
\end{itemize}

\section{Background and Related Work}
\label{sec:background}

\subsection{Open RTL-to-GDS Flows}
\label{sec:bg-flow}

Fig.~\ref{fig:eda_flow} shows the flow: synthesis, floorplanning, placement, clock tree synthesis (CTS), global and detailed routing, and a final step that checks the timing and writes the layout (GDS). ORFS and LibreLane use the same main tools: Yosys~\cite{yosys} and ABC~\cite{brayton2010abc} for synthesis, and OpenROAD~\cite{ajayi2019openroad} for the physical steps. For some designs and PDKs, ORFS uses a synthesis tool inside OpenROAD (\texttt{syn}; Section~\ref{sec:setup-designs}). LibreLane also runs Magic and Netgen for DRC and LVS signoff.

\subsection{Nondeterminism Reported in Open Tools}
\label{sec:bg-issues}

The developers of open tools want them to be deterministic: the documentation of the OpenROAD global placer lists ``verified deterministic solution generation with various compilers and OS'' as a feature~\cite{openroadgpl}, and Cheng et al. write that any nondeterminism of a physical design tool must be stated and analyzed~\cite{cheng2023rl}. However, the issue tracker of OpenROAD shows many cases, most of them from 2025 and 2026, where the same inputs did not give the same result. \texttt{repair\_timing} gave different results with more than one thread, because a cache was not updated~\cite{or9781}. The resizer iterated over containers keyed by pointers, and some of its tests failed in up to 5 of 100 runs~\cite{or8698}. Global routing wrote different databases in identical runs~\cite{or10023}, and the netlist of Yosys changed between runs because of the order of the modules~\cite{or9943}. Scan chains were built in a different order on Linux and on macOS~\cite{or6411}. Two builds of OpenROAD from the same source gave a total negative slack of $-1.2$ instead of $-16.0$ on a larger design, partly because a priority queue had no total order~\cite{or10336}. Finally, the RTL macro placer has no option to set its seed~\cite{or11315}. One developer proposed to print the database hash after each stage, to find where two runs become different~\cite{or7736}; our study systematically applies this idea.

\subsection{Noise in EDA Tools and Equivalent Inputs}
\label{sec:bg-noise}

Kahng and Mantik studied the \emph{inherent noise} of EDA tools~\cite{kahng2002noise,kahng2000mismatch}, and Jeong and Kahng described implementation tools as chaotic and proposed to keep the best of several runs~\cite{jeong2010chaos}. In commercial place-and-route tools, a new order of the instances and nets changed the routed wirelength by up to 7\%, and a small shift of the macro blockages by up to 11.5\%~\cite{chan2020noise}. In logic synthesis, equivalent transformations of the Verilog code~\cite{puggelli2011robust} or a new order of the variables~\cite{fiser2014bias,schmidt2014robustness} give inconsistent results, because deterministic heuristics break ties by taking the first candidate, and the structure of the input can change the size of the result by several times~\cite{fiser2024structural}. In FPGA routing, very small changes of the routing graph move the critical path by 17\% to 110\%~\cite{rubin2011pathfinder}. Other works evaluate tools on classes of equivalent circuits~\cite{harlow2001doe,ghosh1998mutants} or on zero-change netlist transformations, which keep the optimal cost and so measure how far a placer is from the optimum~\cite{kahng2005placer}. Our equivalent inputs use the same idea of a change that should not change the result, but on a complete flow, and we measure the spread of the result, not the distance from an optimum. Most of these works study one stage or commercial tools, with versions from 2000 to 2020, and none of them also changes the hidden factors of the execution.

\subsection{Reproducibility in Other Fields}
\label{sec:bg-other}

Reproducible builds ask that the same source always gives bit-identical binaries, so a build must remove timestamps and paths and fix the order of the files~\cite{lamb2022reproducible}; we compare the files of the flow in the same way (Section~\ref{sec:method-strength}). Containers fix the software~\cite{boettiger2015docker}, but not the CPU, the threads, or the state of the process, and floating-point sums change with the order of the operations~\cite{demmel2013sum}. In performance evaluation, harmless changes can reverse a conclusion~\cite{mytkowicz2009wrong,georges2007java}. In machine learning, seeds and the environment make reported gains hard to interpret~\cite{henderson2018rl,pham2020variance,zhuang2022randomness}, and benchmarks must include all the sources of variance, not only the seed~\cite{bouthillier2021variance}. We apply two lessons: ``the same inputs'' must include the environment, checked one factor at a time; and a result is robust only if it holds over the variation that should not matter.

\begin{table}[t]
  \centering
  \caption{Related work compared with this study. Hidden factors: same inputs, different execution (threads, build, CPU). Equiv.\ inputs: inputs that describe the same design. Claims checked: published results evaluated again. \checkmark: yes; $\circ$: in part; --: no; ?: not clear from the sources.}
  \label{tab:related}
  \footnotesize
  \setlength{\tabcolsep}{3pt}
  \begin{tabular}{@{}lllccc@{}}
    \toprule
    Work & Scope & Tools & Hidden  & Equiv.  & Claims \\
         &       &       & factors & inputs  & checked \\
    \midrule
    \cite{jeong2010chaos}      & IC flow           & ?          & --         & \checkmark & --  \\
    \cite{puggelli2011robust}  & logic synthesis   & ?          & --         & \checkmark & --  \\
    \cite{fiser2014bias}       & logic synthesis   & ?          & --         & \checkmark & --  \\
    \cite{rubin2011pathfinder} & FPGA routing      & open       & --         & \checkmark & --  \\
    \cite{chan2020noise}       & P\&R              & commercial & --         & \checkmark & --  \\
    \cite{cheng2023rl}         & macro placement   & open       & --         & $\circ$    & \checkmark \\
    OpenROAD issues & open EDA tools & open & $\circ$ & --         & --  \\
    \cite{lamb2022reproducible} & SW builds        & open       & \checkmark & --         & --  \\
    \cite{bouthillier2021variance} & ML training   & open       & $\circ$    & \checkmark & $\circ$ \\
    \midrule
    This work & RTL-to-GDS & open, fixed & \checkmark & \checkmark & \checkmark \\
    \bottomrule
  \end{tabular}
\end{table}

\subsection{How Papers Evaluate Open Flows}
\label{sec:bg-practice}

Flow tuning methods, such as the AutoTuner of OpenROAD, search over many parameters~\cite{jung2021metrics}. Recent works use LLM agents. ORFS-agent tunes the parameters of ORFS and reports average improvements of more than 13\% in routed wirelength and effective clock period~\cite{ghose2025orfsagent}. AuDoPEDA, a coding agent that modifies OpenROAD, reports changes in routed wirelength of a few percent (up to $-5.96\%$), and up to $-10\%$ in effective clock period~\cite{ghose2026audopeda}. These works use the same designs and PDKs as our study, but most of their results come from single runs, without variance or a discussion of seeds. A careful evaluation can change a headline claim, as for reinforcement learning for macro placement~\cite{cheng2023rl,markov2024rl}. As far as we know, no work measures the noise of a complete open RTL-to-GDS flow under equivalent inputs and hidden factors, and compares it with published claims on the same designs and PDKs (Table~\ref{tab:related}).

\section{Methodology}
\label{sec:method}

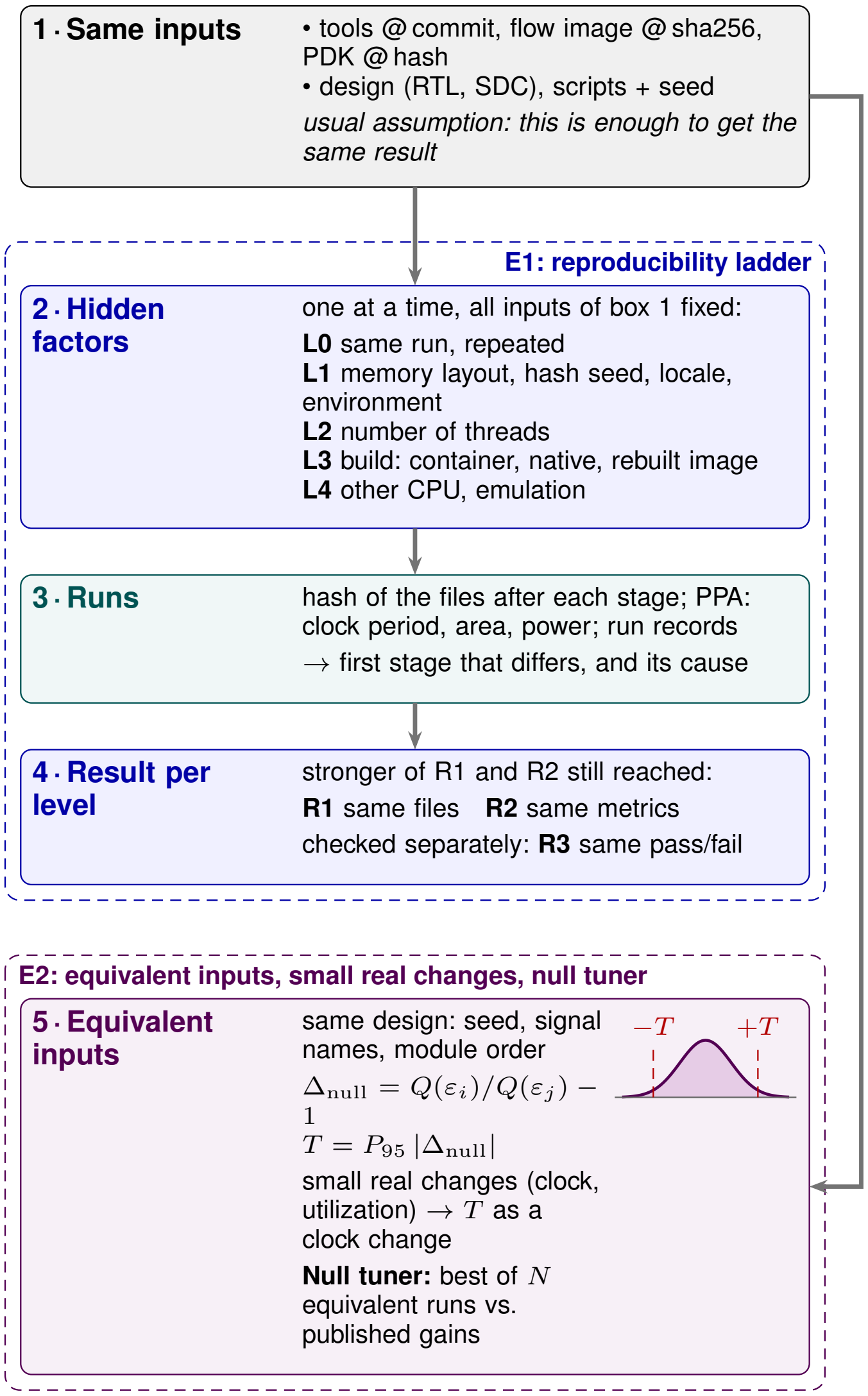
\begin{figure}[t]
  \centering
  \resizebox{\columnwidth}{!}{\begin{tikzpicture}[
  font=\sffamily\scriptsize,
  head/.style={anchor=north west, inner sep=3pt, text width=2.3cm, align=left,
    font=\sffamily\footnotesize\bfseries, text=#1!65!black},
  body/.style={anchor=north west, text width=4.8cm, align=left, inner sep=3pt,
    font=\sffamily\scriptsize},
  group/.style={draw=#1!65!black, densely dashed, rounded corners=4pt},
  grouplabel/.style={anchor=north west, inner sep=2pt, font=\sffamily\scriptsize\bfseries,
    text=#1!65!black},
  flow/.style={-{Stealth[length=5pt]}, very thick, draw=black!55},
  dep/.style={-{Stealth[length=5pt]}, thick, densely dashed, draw=Thr!70!black},
]
\def\W{7.6}%
\def\colx{2.6}%
\def\gap{0.45}%
\def\ggap{0.95}%
\def\gpad{0.15}%

\coordinate (top1) at (0,0);
\node[head=Flow] (h1) at (top1) {1\,·\,Same inputs};
\node[body] (t1) at ($(top1)+(\colx,0)$) {%
  \textbullet\ tools @\,commit, flow image @\,sha256, PDK @\,hash\\
  \textbullet\ design (RTL, SDC), scripts + seed\\[2pt]
  {\itshape usual assumption: this is enough to get the same result}};
\path let \p1=(h1.south), \p2=(t1.south) in coordinate (bot1) at (0pt,{min(\y1,\y2)-4pt});

\coordinate (top2) at ($(bot1)+(0,-\ggap)$);
\node[head=Eone] (h2) at (top2) {2\,·\,Hidden factors};
\node[body] (t2) at ($(top2)+(\colx,0)$) {%
  one at a time, all inputs of box 1 fixed:\\[2pt]
  \textbf{L0} same run, repeated\\
  \textbf{L1} memory layout, hash seed, locale, environment\\
  \textbf{L2} number of threads\\
  \textbf{L3} build: container, native, rebuilt image\\
  \textbf{L4} other CPU, emulation};
\path let \p1=(h2.south), \p2=(t2.south) in coordinate (bot2) at (0pt,{min(\y1,\y2)-4pt});

\coordinate (top3) at ($(bot2)+(0,-\gap)$);
\node[head=Meas] (h3) at (top3) {3\,·\,Runs};
\node[body] (t3) at ($(top3)+(\colx,0)$) {%
  hash of the files after each stage; PPA: clock period, area, power; run records\\[2pt]
  $\rightarrow$ first stage that differs, and its cause};
\path let \p1=(h3.south), \p2=(t3.south) in coordinate (bot3) at (0pt,{min(\y1,\y2)-4pt});

\coordinate (top4) at ($(bot3)+(0,-\gap)$);
\node[head=Eone] (h4) at (top4) {4\,·\,Result per level};
\node[body] (t4) at ($(top4)+(\colx,0)$) {%
  stronger of R1 and R2 still reached:\\[2pt]
  \textbf{R1} same files\quad
  \textbf{R2} same metrics\\[2pt]
  checked separately: \textbf{R3} same pass/fail};
\path let \p1=(h4.south), \p2=(t4.south) in coordinate (bot4) at (0pt,{min(\y1,\y2)-4pt});

\coordinate (top5) at ($(bot4)+(0,-\gpad-\ggap)$);
\node[head=Etwo] (h5) at (top5) {5\,·\,Equivalent inputs};
\node[body, text width=2.9cm] (t5) at ($(top5)+(\colx,0)$) {%
  same design: seed, signal names, module order\\[2pt]
  $\Delta_{\mathrm{null}} = Q(\varepsilon_i)/Q(\varepsilon_j) - 1$\\
  $T = P_{95}\,|\Delta_{\mathrm{null}}|$\\[2pt]
  small real changes (clock, utilization) $\rightarrow$ $T$ as a clock change\\[2pt]
  \textbf{Null tuner:} best of $N$ equivalent runs vs.\ published gains};
\coordinate (p5) at ($(top5)+(\colx+4.0,-0.95)$);
\begin{scope}[shift={(p5)}, xscale=0.7]
  \fill[Etwo!20] plot[domain=-1.15:1.15, samples=50, smooth]
    (\x,{0.55*exp(-4*\x*\x)}) -- (1.15,0) -- (-1.15,0) -- cycle;
  \draw[Etwo!65!black, thick] plot[domain=-1.15:1.15, samples=50, smooth]
    (\x,{0.55*exp(-4*\x*\x)});
  \draw[black!60] (-1.25,0) -- (1.25,0);
  \draw[densely dashed, Thr!70!black] (-0.72,0) -- (-0.72,0.5);
  \draw[densely dashed, Thr!70!black] (0.72,0) -- (0.72,0.5);
  \node[font=\sffamily\scriptsize, text=Thr!70!black, above] at (-0.72,0.45) {$-T$};
  \node[font=\sffamily\scriptsize, text=Thr!70!black, above] at (0.72,0.45) {$+T$};
\end{scope}
\path let \p1=(h5.south), \p2=(t5.south), \p3=(p5) in
  coordinate (bot5) at (0pt,{min(\y1,\y2,\y3)-4pt});

\foreach \i in {1,4,5}
  \path let \p1=(top\i), \p2=(bot\i) in coordinate (m\i) at (0pt,{(\y1+\y2)/2});

\begin{pgfonlayer}{background}
\foreach \i/\col in {1/Flow, 2/Eone, 3/Meas, 4/Eone, 5/Etwo}
  \draw[draw=\col!65!black, fill=\col!6, rounded corners=3pt]
    (top\i) rectangle ($(bot\i)+(\W,0)$);
\draw[group=Eone]   ($(top2)+(-\gpad,0.42)$) rectangle ($(bot4)+(\W+\gpad,-\gpad)$);
\draw[group=Etwo] ($(top5)+(-\gpad,0.42)$) rectangle ($(bot5)+(\W+\gpad,-\gpad)$);
\end{pgfonlayer}
\node[grouplabel=Eone, anchor=north east] at ($(top2)+(\W+\gpad-0.05,0.40)$)
  {E1: reproducibility ladder};
\node[grouplabel=Etwo] at ($(top5)+(-\gpad+0.05,0.40)$)
  {E2: equivalent inputs, small real changes, null tuner};

\foreach \i/\j in {1/2, 2/3, 3/4}
  \draw[flow] ($(bot\i)+(\W/2,0)$) -- ($(top\j)+(\W/2,0)$);
\draw[flow] ($(m1)+(\W,0)$) -- ($(m1)+(\W+0.5,0)$) |- ($(m5)+(\W,0)$);
\end{tikzpicture}}
  \caption{Overview of our study. Both experiments start from the same visible inputs (1). E1 changes one hidden factor at a time (levels L0 to L4, 2), compares the hashes and the metrics after each stage (3), and reports the strengths R1 to R3 of each level (4). E2 changes the inputs without changing the design, and makes very small real changes (5): this gives the noise threshold $T$, its value as a clock change, the comparison with a baseline, and the null tuner.}
  \label{fig:overview}
\end{figure}

Our study uses three kinds of names.
\begin{itemize}
  \item \textbf{Experiments, E1 and E2}, are the two parts of the study. \emph{E1, the reproducibility ladder}, keeps the inputs fixed and changes one hidden factor at a time. \emph{E2} measures robustness: it changes the inputs in ways that keep the design the same, and it makes very small real changes.
  \item \textbf{Levels, L0 to L4}, are the steps of the ladder in E1. Each level says \emph{which} hidden factor we change: repetition (L0), process state (L1), threads (L2), build of the tools (L3), and CPU or emulation (L4).
  \item \textbf{Strengths, R1 to R3}, say \emph{how much} two runs agree: the same files (R1), the same metrics (R2), and the same pass or fail result (R3).
\end{itemize}

Fig.~\ref{fig:overview} shows the steps of the study. Sections~\ref{sec:method-ladder} to~\ref{sec:method-stage} describe E1 (steps 2 to 4), and Sections~\ref{sec:method-equiv} to~\ref{sec:method-nulltuner} describe E2 (step~5).

\subsection{Visible Inputs and Hidden Factors}
\label{sec:method-ladder}

Fig.~\ref{fig:eda_flow} shows where the inputs of a run enter the flow. We call \emph{visible inputs} the four inputs of Section~\ref{sec:intro} that a paper usually publishes: the tool versions (the commits and the image digest), the PDK (the hashes of its files), the design (the RTL and its SDC constraints), and the flow configuration with its random seeds (the dots in Fig.~\ref{fig:eda_flow}). The common assumption is that these four inputs fix the result.

We call \emph{hidden factors} all the other things that can change the result; each of them can act on every stage. We order them in a \emph{ladder} of five levels (Section~\ref{sec:setup-ladder}). At each level, we change one hidden factor and keep everything else as in the reference run:
\begin{itemize}
  \item \textbf{L0, repetition.} We run the flow again on the same machine, with the same image and settings.
  \item \textbf{L1, state of the process.} We change what the operating system or the runtime choose for each process: the memory layout (ASLR), the hash seed of Python, the locale, and the size of the environment.
  \item \textbf{L2, number of threads.} Parallel steps can split the work, or finish their tasks, in a different order.
  \item \textbf{L3, build of the tools.} We use the official image or a native build of the same commits. A different compiler or library can change the order of equal elements and floating-point results.
  \item \textbf{L4, CPU and emulation.} We run the flow on a different CPU architecture (x86\_64 or arm64), or we emulate x86\_64 on an arm64 machine.
\end{itemize}
The levels go from factors inside one machine (L0 to L2) to factors of another installation or computer (L3 and L4). If a result changes at a level, the factor of that level must be fixed and reported, or the result must be reported with its spread.

\subsection{Three Strengths of Reproducibility}
\label{sec:method-strength}

We define three \emph{strengths} of reproducibility, from the strongest to the weakest. A \emph{case} is a design, a PDK, a flow, and a version of the flow (for example, \texttt{aes} on SKY130 with ORFS 26Q4). The three \emph{primary metrics} are the effective clock period (the target clock period minus the setup WNS), the standard-cell area, and the total power; for all of them, a lower value is better, and $Q_m(a)$ is the value of metric $m$ in run $a$. In E2, we also use the routed wirelength, which many papers report.

\textbf{R1, same files.} After each stage of the flow, we hash the files that describe the design (Fig.~\ref{fig:eda_flow}), after we remove the fields that do not describe it, such as timestamps, paths, and banners (Section~\ref{sec:setup-metrics}). Two runs reach R1 if the hashes are equal after every stage. When only the raw hashes differ, the difference is in the metadata, and we report which fields caused it. We report apart the files that the signoff tools extract for LVS, because they do not describe the design.

\textbf{R2, same metrics.} Two runs reach R2 if all the primary metrics are equal. R2 can hold when R1 does not: for example, two databases can store the same cells in a different order.

\textbf{R3, same pass or fail result.} Two runs reach R3 if they give the same result for the signoff checks: timing at a relaxed clock (below), DRC, and LVS where the flow runs it (always in LibreLane, and in ORFS only on SKY130, the only PDK of the image with LVS rules). R3 is the weakest strength, but it often matters most for a designer.

No case meets timing at its default clock, so we check the timing at a \emph{relaxed clock} $P_{\mathrm{r}} = (1+\mu)\,P_{\mathrm{ref}}$, where $P_{\mathrm{ref}}$ is the effective clock period of the reference run of the case. A run passes if its effective clock period is not larger than $P_{\mathrm{r}}$. Our designs have one real clock, so every setup slack moves by the same amount, and we do not need to run the timing analysis again. We use $\mu = 1\%$, where a small change decides if timing is met, and also $\mu = 5\%$. So, this check shows how sensitive the timing result is near a margin; it does not measure how often timing closure fails at the original clock.

R1 implies R2, because the metrics come from the files; R3 also uses DRC and LVS, so we check it separately. For each level of the ladder, we compare every run with the reference run of the case. A level \emph{reaches} a strength if all its runs reach it. We report the stronger of R1 and R2 that the level reaches, if it reaches R3, and the fraction of runs that reach each strength.

\subsection{Finding the First Stage That Differs}
\label{sec:method-stage}

When two runs do not reach R1, we look for the \emph{first stage that differs}. The stages run in a fixed order (Fig.~\ref{fig:eda_flow}), so the first stage whose hash differs is where the difference starts: all the stages before it produced the same files. We also report if the difference reaches the layout and the metrics. To find the cause, we use the ladder: each level changes one factor, and inside a level we change one setting at a time (for example, one thread, or ASLR off) until the difference disappears. Every level also includes repeated runs with the same setting (Section~\ref{sec:setup-ladder}). A difference between these repetitions means that the flow is \emph{nondeterministic}, and a single run is only one sample. A difference only between settings means that the flow is deterministic but \emph{depends on the factor}, and the result is reproducible if the factor is fixed and reported.

\subsection{Equivalent Inputs, Noise Threshold, and Sensitivity}
\label{sec:method-equiv}

A run can be reproducible and still not robust: a fixed seed always picks the same sample of the variation, and so it hides it. To measure this variation, we use \emph{equivalent inputs}, which keep the design the same: new random \emph{seeds} for the steps that expose one, new \emph{signal names} for the internal signals of the RTL (with the same ports), and a new \emph{module order} in the RTL files and in the list of the files. We check that each RTL variant is formally equivalent to the original design (Section~\ref{sec:setup-equiv}). E2 follows one chain of steps: for each case and type of equivalent input, we build a pool of runs; from its pairs, we compute a noise threshold $T$; and we use $T$ to compare the noise with small real changes (below), a method with a baseline (Section~\ref{sec:method-verdicts}), and published results with the null tuner (Section~\ref{sec:method-nulltuner}).

The \emph{pool} has the reference run $\varepsilon_0$ and $N = 10$ equivalent runs of one type, with all the hidden factors fixed: 11 runs and 55 pairs. For each pair $(i, j)$ and each metric $m$ (the primary metrics and the routed wirelength), the relative differences
\begin{equation}
  \Delta_m(i, j) = \frac{Q_m(\varepsilon_i)}{Q_m(\varepsilon_j)} - 1
\end{equation}
form the \emph{null distribution} of the case, and the \emph{noise threshold} is
\begin{equation}
  T_m = P_{95}\bigl( |\Delta_m(i, j)| \bigr) .
\end{equation}
A difference between two single runs larger than $T_m$ is unlikely to be only noise. The pairs are not independent, so $T_m$ is a threshold, not a statistical test. We compute a 95\% interval of $T_m$ with a Bayesian bootstrap (random Dirichlet weights on the 11 runs), to see how stable the threshold is. The interval cannot contain differences larger than the ones in the pool, so a threshold from 11 runs is an uncertain estimate, which is often too small (Section~\ref{sec:res-fragile}).

We compute $T_m$ for each type separately, because a type that never changes the result would make a pooled threshold smaller. $T^{\mathrm{design}}_m$ is the larger threshold of the two types of RTL variants, and $T^{\mathrm{seed}}_m$ is the threshold of the seeds; neither is always the larger one (Section~\ref{sec:res-fragile}). We call $T^{\mathrm{low}}_m$ and $T^{\mathrm{high}}_m$ the smaller and the larger of the two, and we use $T^{\mathrm{high}}_m$ to decide if a difference is larger than the noise. The cases without RTL variants (\texttt{ibex}, \texttt{jpeg}, and \texttt{ariane133}) have only $T^{\mathrm{seed}}_m$, and the cases of LibreLane only $T^{\mathrm{design}}_m$; then, $T^{\mathrm{low}}_m = T^{\mathrm{high}}_m$. $T_m$ without a label means $T^{\mathrm{design}}_m$ when it exists, and $T^{\mathrm{seed}}_m$ otherwise. In ORFS, a seed of global routing also turns on a randomized mode of the router: our main runs use this mode with fixed seeds, and the normal mode, the default of ORFS, checks all the thresholds and is the reference for the published results (Section~\ref{sec:setup-equiv}).

To give the noise a scale, we make \emph{small real changes}: the target clock period changes by $\pm 0.5\%$ and $\pm 1\%$, and the core utilization by $\pm 1\%$. The slope $S_{m,p}$ of a line fitted to the relative change of $Q_m$ against the change of the parameter $p$ is the \emph{sensitivity}, and $p^{\mathrm{eq}}_m = T_m / |S_{m,p}|$ is the noise as an equivalent change of $p$.

\subsection{Comparing a Method with a Baseline}
\label{sec:method-verdicts}

A method can also be compared with a baseline on many runs. We run both on the same $N$ equivalent inputs, and for each input we compute
\begin{equation}
  \Delta_m(i) = \frac{Q_m(\text{method}, \varepsilon_i)}{Q_m(\text{baseline}, \varepsilon_i)} - 1 .
\end{equation}
For each metric, and separately for the seed pairs and the RTL pairs, we give one of three verdicts:
\begin{itemize}
  \item \emph{Clear}: the median of $\Delta_m(i)$ is larger than $T^{\mathrm{high}}_m$ in absolute value, the Wilcoxon signed-rank test rejects a median of zero, and at least 80\% of the pairs have the same sign (\emph{sign consistency}).
  \item \emph{Detectable}: the test and the sign consistency hold, but the median is not larger than $T^{\mathrm{high}}_m$: the effect is real, but a single run cannot show it.
  \item \emph{Not detectable}: the test or the sign consistency fails.
\end{itemize}
We use $\alpha = 0.05$ with the Holm correction over the three primary metrics, and $\alpha = 0.05$ for the wirelength. We use $T^{\mathrm{high}}$ because a method must win against all the noise that we know. When $T^{\mathrm{design}}_m = 0$, the RTL pairs are copies of one pair, and the test would also accept one sample of the noise of the seeds; we call these pairs \emph{not testable}, and we use only the seed pairs.

To know how many pairs a comparison needs, we simulate it: we draw the two runs of each pair from the pool of the case, we make one of them better by a true effect $e$, and we find the smallest $N \geq 10$, up to 100, that gives a verdict in at least 80\% of 2000 comparisons (power 0.8). A real method and its baseline share part of their noise, so these numbers are conservative.

\subsection{The Null Tuner}
\label{sec:method-nulltuner}

Flow tuning methods and AI-based optimizers often keep the best of many runs and compare it with one run of the default flow~\cite{jung2021metrics,ghose2025orfsagent}. If the result changes from run to run, the best of many runs is better than a typical run, even if nothing real has changed. The \emph{null tuner} measures this effect: it changes no parameter, and it only runs the flow on $N$ equivalent inputs and keeps the best result. For a metric $m$, its apparent improvement is
\begin{equation}
  G_m(N) = 1 - \frac{\mathrm{E}\bigl[\min_{i=1,\dots,N} Q_m(\varepsilon_i)\bigr]}{\operatorname{median}\, Q_m} ,
\end{equation}
where the $N$ runs are drawn with replacement from the pool of one type, and the median is the one of the whole pool; so, $G_m(1)$ is not zero when the mean and the median of the pool differ. As for the thresholds, the null tuner of the RTL variants uses the type with more noise, and we report it together with the null tuner of the seeds. We use the median, and not the reference run, because a single run can be lucky or unlucky by chance. We compute the expected value exactly from the sorted values of the pool. For large $N$, $G_m(N)$ tends to the best run of the pool, and the true improvement of the best of $N$ runs is likely larger.

Finally, we compare published improvements with the noise. For each published improvement $\Delta$, we use the case with the same design and PDK, the metric that the paper optimized, and the number of runs of the method. The papers used other versions and, for some results, other configurations of ORFS; we assume that the noise does not change much between them, and we check their baselines in Section~\ref{sec:res-nulltuner}. We put $\Delta$ in one of three groups: \emph{within} the noise ($|\Delta| \leq T^{\mathrm{low}}_m$), \emph{between} the two thresholds, or \emph{above} the noise ($|\Delta| > T^{\mathrm{high}}_m$). We also check if $\Delta$ is larger than the apparent improvement of the null tuner with a similar number of runs. The null tuner does not show that a method does not work: it is the baseline that a method must beat before its improvement can be called clear.

\section{Experimental Setup}
\label{sec:setup}

\subsection{Flows, Designs, and PDKs}
\label{sec:setup-flows}
\label{sec:setup-designs}

We use ORFS release 26Q4~\cite{orfs} (commit \texttt{ecb3cfdeb1ca}, Yosys 0.68) and LibreLane release 3.0.16~\cite{librelane} (Yosys 0.62). We fix each flow by the commit of the flow, the digest of the official container image, and the commits of the tools inside it; the PDKs are fixed in the same way.

Our four main designs come from ORFS, with their default clock period, utilization, and pin constraints: \texttt{gcd} (small), \texttt{aes} (medium, with large combinational tables), \texttt{ibex} (a 32-bit RISC-V core in SystemVerilog), and \texttt{jpeg} (an encoder with multipliers). With ORFS, we use five PDKs: SKY130 (\texttt{sky130hd}), NanGate45, and ASAP7, on which recent papers report improvements~\cite{ghose2025orfsagent,ghose2026audopeda}, and GF180MCU and IHP SG13G2, to see if the noise depends on the PDK. This gives 20 cases (Table~\ref{tab:cases}). LibreLane supports only SKY130 among them, so we run it on \texttt{gcd} and \texttt{aes} on SKY130. We wrote the missing configurations of \texttt{gcd} on GF180MCU (clock 1.1~ns, utilization 50\%) and of \texttt{aes} in LibreLane (from ORFS). ORFS uses its own synthesis tool (\texttt{syn}) instead of Yosys for some designs on ASAP7 and IHP SG13G2; we keep this choice, because it is what a user of ORFS gets. We also study one larger case with fewer runs: \texttt{ariane133} on NanGate45, a 64-bit RISC-V core with SRAM macros, placed by the RTL macro placer, which has no user seed (Section~\ref{sec:bg-issues}). We use it for levels L0 and L2 and for E2 with seeds and small real changes. So, ORFS has 21 cases, and the study has 23 cases with the two of LibreLane. All the cases complete without DRC violations.

\begin{table}[t]
  \centering
  \caption{The cases of this study. \checkmark: configuration of ORFS; p: written by us; L: also with LibreLane; --: not used. Last column: E2 also uses RTL variants (new names and new module order).}
  \label{tab:cases}
  \footnotesize
  \setlength{\tabcolsep}{3pt}
  \begin{tabular}{@{}lcccccc@{}}
    \toprule
    Design & SKY130 & NanGate45 & ASAP7 & GF180 & IHP & RTL variants \\
    \midrule
    \texttt{gcd}  & \checkmark, L & \checkmark & \checkmark & p & \checkmark & yes \\
    \texttt{aes}  & \checkmark, L & \checkmark & \checkmark & \checkmark & \checkmark & yes \\
    \texttt{ibex} & \checkmark & \checkmark & \checkmark & \checkmark & \checkmark & no \\
    \texttt{jpeg} & \checkmark & \checkmark & \checkmark & \checkmark & \checkmark & no \\
    \midrule
    \texttt{ariane133}$^{*}$ & -- & \checkmark & -- & -- & -- & no \\
    \bottomrule
  \end{tabular}\\[2pt]
  {\footnotesize $^{*}$Additional case with fewer runs.}
\end{table}

\subsection{Equivalent Inputs and Small Real Changes}
\label{sec:setup-equiv}

For E2, each case has 10 runs for each type of equivalent input. In ORFS, the seeds are those of global placement, global routing, and detailed routing. Because a seed of global routing turns on the randomized mode of the router, all our main runs of ORFS use this mode, with all the seeds set to 1 (also where a configuration sets its own seed, as \texttt{ariane133}), and the seed runs use the values 2 to 11. This reference is not the default run of ORFS (for \texttt{gcd} on NanGate45, the wirelength differs by 21\%), so we repeat L0 also with the default configuration, and we repeat E2 in the normal mode of the router for all the 21 cases of ORFS (324 runs), with the default seeds of ORFS, 10 new seeds without a seed for global routing, and 10 new signal names for \texttt{gcd} and \texttt{aes}. A script generates the RTL variants with a recorded seed, and we check that each variant is formally equivalent to the original RTL with the equivalence passes of Yosys, after we restore the original names; we discard the variants that fail the check. \texttt{ibex} (in SystemVerilog), \texttt{ariane133} (too large), and \texttt{jpeg} (whose check does not finish, because of its multipliers) use only seeds. LibreLane has no seed that the user can set (detailed routing uses a fixed seed), so its cases use only RTL variants.

Five more checks help to read the thresholds. First, on \texttt{aes} on SKY130 and NanGate45, we change one seed at a time (10 runs for each of the three seeds). Second, when an RTL variant gives exactly the same result as the reference, we check that its files are really different, and we record the first step where the difference disappears. Third, we extend the pools of seeds of \texttt{aes} on SKY130, ASAP7, and NanGate45 to 41 runs (76 more runs, because 14 seeds of SKY130 come from the comparison with a baseline). Fourth, for the published results (Section~\ref{sec:res-nulltuner}), we run in the normal mode three more designs of AuDoPEDA on NanGate45 (\texttt{ariane136}, \texttt{bp\_fe}, and \texttt{swerv\_wrapper}), with 10 seeds at the clock of each result (90 runs), and \texttt{ariane133} at the clock of its result (3.4~ns, 11 runs), and we extend to 41 seeds the pools of the cases of the four results that are closest to their threshold: \texttt{aes} on SKY130 and ASAP7 and \texttt{jpeg} on ASAP7 in the normal mode, and \texttt{jpeg} on ASAP7 also with fixed seeds (120 runs). Finally, we run \texttt{aes} on SKY130 at the versions of ORFS of the two papers (3 runs: the default flow for each paper, and the floorplan settings of AuDoPEDA).

The small real changes add 6 runs to each case (4 for \texttt{aes} on NanGate45, which has a fixed floorplan).

\subsection{Metrics, Hashes, and Thresholds}
\label{sec:setup-metrics}

After each stage, we compute the SHA-256 hash of the files of the flow (netlist, ODB and DEF after each physical step, SPEF, GDS, and the final views of LibreLane), on the raw file and after we remove the fields that do not describe the design: the banner of Yosys, timestamps, and dates. Strength R1 uses the normalized hashes. The primary metrics are measured after routing. The total power comes from OpenSTA without simulation activity: in both flows, primary inputs use the default toggle density of 0.1 per clock period, clocks toggle twice per period, and the activity is propagated through the logic and the registers. So, the power is a vectorless estimate, which we use only to compare runs of the same case. On SKY130, both flows use the typical corner. For R3, DRC is the number of violations of the detailed router, and LVS is checked where the flow runs it: with Netgen in LibreLane, and with KLayout in ORFS only on SKY130, the only platform of the image with LVS rules. We use the routed wirelength reported by the detailed router only in E2.

\subsection{Machines and Hidden Factors}
\label{sec:setup-hosts}
\label{sec:setup-ladder}

A Linux server runs all the experiments except L4: two AMD EPYC 7282 CPUs (Zen~2, x86\_64, 64 threads, AVX2 but no AVX-512), 251~GiB of memory, Ubuntu 24.04.3, and Docker 29.1.3. An Apple M4 computer (arm64, 32~GB, Docker Desktop 29.9.2) runs only L4. The server was shared with another user during E2; a shared load can change the run time, but not the result, because the repetitions of L0 give the same metrics also under this load (Section~\ref{sec:res-ladder}). The reference run of each case uses the official image on the server, the default number of threads, a normal process environment, and fixed seeds; E1 and E2 share it.

\begin{figure}[t]
\centering
\resizebox{\columnwidth}{!}{\begin{tikzpicture}[font=\scriptsize]
\node[anchor=south, align=center, font=\scriptsize\bfseries] at (0.475,0.050) {L0\strut};
\node[anchor=south, align=center, font=\scriptsize\bfseries] at (1.425,0.050) {L1\strut};
\node[anchor=south, align=center, font=\scriptsize\bfseries] at (2.375,0.050) {L2\strut};
\node[anchor=south, align=center, font=\scriptsize\bfseries] at (3.325,0.050) {L3\strut};
\node[anchor=south, align=center, font=\scriptsize\bfseries] at (4.275,0.050) {L4\\QEMU\strut};
\node[anchor=south, align=center, font=\scriptsize\bfseries] at (5.225,0.050) {L4\\arm64\strut};
\node[anchor=east] at (-0.05,-0.170) {IHP SG13G2, \texttt{gcd}};
\fill[Meas!70] (0.000,-0.340) rectangle (0.950,0.000);
\draw[white, line width=0.6pt] (0.000,-0.340) rectangle (0.950,0.000);
\node at (0.475,-0.170) {R1};
\draw[black!15] (0.950,-0.340) rectangle (1.900,0.000);
\draw[black!15] (1.900,-0.340) rectangle (2.850,0.000);
\draw[black!15] (2.850,-0.340) rectangle (3.800,0.000);
\draw[black!15] (3.800,-0.340) rectangle (4.750,0.000);
\draw[black!15] (4.750,-0.340) rectangle (5.700,0.000);
\node[anchor=east] at (-0.05,-0.510) {IHP SG13G2, \texttt{aes}};
\fill[Meas!70] (0.000,-0.680) rectangle (0.950,-0.340);
\draw[white, line width=0.6pt] (0.000,-0.680) rectangle (0.950,-0.340);
\node at (0.475,-0.510) {R1};
\draw[black!15] (0.950,-0.680) rectangle (1.900,-0.340);
\draw[black!15] (1.900,-0.680) rectangle (2.850,-0.340);
\draw[black!15] (2.850,-0.680) rectangle (3.800,-0.340);
\draw[black!15] (3.800,-0.680) rectangle (4.750,-0.340);
\draw[black!15] (4.750,-0.680) rectangle (5.700,-0.340);
\node[anchor=east] at (-0.05,-0.850) {IHP SG13G2, \texttt{ibex}};
\fill[Meas!70] (0.000,-1.020) rectangle (0.950,-0.680);
\draw[white, line width=0.6pt] (0.000,-1.020) rectangle (0.950,-0.680);
\node at (0.475,-0.850) {R1};
\draw[black!15] (0.950,-1.020) rectangle (1.900,-0.680);
\draw[black!15] (1.900,-1.020) rectangle (2.850,-0.680);
\draw[black!15] (2.850,-1.020) rectangle (3.800,-0.680);
\draw[black!15] (3.800,-1.020) rectangle (4.750,-0.680);
\draw[black!15] (4.750,-1.020) rectangle (5.700,-0.680);
\node[anchor=east] at (-0.05,-1.190) {IHP SG13G2, \texttt{jpeg}};
\fill[Meas!70] (0.000,-1.360) rectangle (0.950,-1.020);
\draw[white, line width=0.6pt] (0.000,-1.360) rectangle (0.950,-1.020);
\node at (0.475,-1.190) {R1};
\draw[black!15] (0.950,-1.360) rectangle (1.900,-1.020);
\draw[black!15] (1.900,-1.360) rectangle (2.850,-1.020);
\draw[black!15] (2.850,-1.360) rectangle (3.800,-1.020);
\draw[black!15] (3.800,-1.360) rectangle (4.750,-1.020);
\draw[black!15] (4.750,-1.360) rectangle (5.700,-1.020);
\draw[black!40] (-3.0,-1.360) -- (5.700,-1.360);
\node[anchor=east] at (-0.05,-1.530) {SKY130, \texttt{gcd}};
\fill[Meas!70] (0.000,-1.700) rectangle (0.950,-1.360);
\draw[white, line width=0.6pt] (0.000,-1.700) rectangle (0.950,-1.360);
\node at (0.475,-1.530) {R1};
\fill[black] (0.850,-1.450) circle (0.9pt);
\fill[Meas!70] (0.950,-1.700) rectangle (1.900,-1.360);
\draw[white, line width=0.6pt] (0.950,-1.700) rectangle (1.900,-1.360);
\node at (1.425,-1.530) {R1};
\fill[black] (1.800,-1.450) circle (0.9pt);
\fill[Meas!70] (1.900,-1.700) rectangle (2.850,-1.360);
\draw[white, line width=0.6pt] (1.900,-1.700) rectangle (2.850,-1.360);
\node at (2.375,-1.530) {R1};
\fill[black] (2.750,-1.450) circle (0.9pt);
\fill[Meas!30] (2.850,-1.700) rectangle (3.800,-1.360);
\draw[white, line width=0.6pt] (2.850,-1.700) rectangle (3.800,-1.360);
\node at (3.325,-1.530) {R2$^{\mathrm{b}}$};
\fill[black] (3.700,-1.450) circle (0.9pt);
\fill[Meas!70] (3.800,-1.700) rectangle (4.750,-1.360);
\draw[white, line width=0.6pt] (3.800,-1.700) rectangle (4.750,-1.360);
\node at (4.275,-1.530) {R1};
\fill[black] (4.650,-1.450) circle (0.9pt);
\draw[black!15] (4.750,-1.700) rectangle (5.700,-1.360);
\node[anchor=east] at (-0.05,-1.870) {SKY130, \texttt{aes}};
\fill[Meas!70] (0.000,-2.040) rectangle (0.950,-1.700);
\draw[white, line width=0.6pt] (0.000,-2.040) rectangle (0.950,-1.700);
\node at (0.475,-1.870) {R1};
\fill[Meas!70] (0.950,-2.040) rectangle (1.900,-1.700);
\draw[white, line width=0.6pt] (0.950,-2.040) rectangle (1.900,-1.700);
\node at (1.425,-1.870) {R1};
\fill[black] (1.800,-1.790) circle (0.9pt);
\fill[Meas!70] (1.900,-2.040) rectangle (2.850,-1.700);
\draw[white, line width=0.6pt] (1.900,-2.040) rectangle (2.850,-1.700);
\node at (2.375,-1.870) {R1};
\fill[black] (2.750,-1.790) circle (0.9pt);
\fill[Meas!30] (2.850,-2.040) rectangle (3.800,-1.700);
\draw[white, line width=0.6pt] (2.850,-2.040) rectangle (3.800,-1.700);
\node at (3.325,-1.870) {R2$^{\mathrm{b}}$};
\fill[black] (3.700,-1.790) circle (0.9pt);
\fill[Meas!70] (3.800,-2.040) rectangle (4.750,-1.700);
\draw[white, line width=0.6pt] (3.800,-2.040) rectangle (4.750,-1.700);
\node at (4.275,-1.870) {R1};
\fill[black] (4.650,-1.790) circle (0.9pt);
\draw[black!15] (4.750,-2.040) rectangle (5.700,-1.700);
\node[anchor=east] at (-0.05,-2.210) {SKY130, \texttt{ibex}};
\fill[Meas!70] (0.000,-2.380) rectangle (0.950,-2.040);
\draw[white, line width=0.6pt] (0.000,-2.380) rectangle (0.950,-2.040);
\node at (0.475,-2.210) {R1};
\fill[black] (0.850,-2.130) circle (0.9pt);
\draw[black!15] (0.950,-2.380) rectangle (1.900,-2.040);
\fill[Meas!70] (1.900,-2.380) rectangle (2.850,-2.040);
\draw[white, line width=0.6pt] (1.900,-2.380) rectangle (2.850,-2.040);
\node at (2.375,-2.210) {R1};
\fill[black] (2.750,-2.130) circle (0.9pt);
\fill[Meas!30] (2.850,-2.380) rectangle (3.800,-2.040);
\draw[white, line width=0.6pt] (2.850,-2.380) rectangle (3.800,-2.040);
\node at (3.325,-2.210) {R2$^{\mathrm{b}}$};
\fill[black] (3.700,-2.130) circle (0.9pt);
\draw[black!15] (3.800,-2.380) rectangle (4.750,-2.040);
\draw[black!15] (4.750,-2.380) rectangle (5.700,-2.040);
\node[anchor=east] at (-0.05,-2.550) {SKY130, \texttt{jpeg}};
\fill[Meas!70] (0.000,-2.720) rectangle (0.950,-2.380);
\draw[white, line width=0.6pt] (0.000,-2.720) rectangle (0.950,-2.380);
\node at (0.475,-2.550) {R1};
\draw[black!15] (0.950,-2.720) rectangle (1.900,-2.380);
\draw[black!15] (1.900,-2.720) rectangle (2.850,-2.380);
\draw[black!15] (2.850,-2.720) rectangle (3.800,-2.380);
\draw[black!15] (3.800,-2.720) rectangle (4.750,-2.380);
\draw[black!15] (4.750,-2.720) rectangle (5.700,-2.380);
\draw[black!40] (-3.0,-2.720) -- (5.700,-2.720);
\node[anchor=east] at (-0.05,-2.890) {GF180MCU, \texttt{gcd}};
\fill[Meas!70] (0.000,-3.060) rectangle (0.950,-2.720);
\draw[white, line width=0.6pt] (0.000,-3.060) rectangle (0.950,-2.720);
\node at (0.475,-2.890) {R1};
\draw[black!15] (0.950,-3.060) rectangle (1.900,-2.720);
\draw[black!15] (1.900,-3.060) rectangle (2.850,-2.720);
\draw[black!15] (2.850,-3.060) rectangle (3.800,-2.720);
\draw[black!15] (3.800,-3.060) rectangle (4.750,-2.720);
\draw[black!15] (4.750,-3.060) rectangle (5.700,-2.720);
\node[anchor=east] at (-0.05,-3.230) {GF180MCU, \texttt{aes}};
\fill[Meas!70] (0.000,-3.400) rectangle (0.950,-3.060);
\draw[white, line width=0.6pt] (0.000,-3.400) rectangle (0.950,-3.060);
\node at (0.475,-3.230) {R1};
\draw[black!15] (0.950,-3.400) rectangle (1.900,-3.060);
\draw[black!15] (1.900,-3.400) rectangle (2.850,-3.060);
\draw[black!15] (2.850,-3.400) rectangle (3.800,-3.060);
\draw[black!15] (3.800,-3.400) rectangle (4.750,-3.060);
\draw[black!15] (4.750,-3.400) rectangle (5.700,-3.060);
\node[anchor=east] at (-0.05,-3.570) {GF180MCU, \texttt{ibex}};
\fill[Meas!70] (0.000,-3.740) rectangle (0.950,-3.400);
\draw[white, line width=0.6pt] (0.000,-3.740) rectangle (0.950,-3.400);
\node at (0.475,-3.570) {R1};
\draw[black!15] (0.950,-3.740) rectangle (1.900,-3.400);
\draw[black!15] (1.900,-3.740) rectangle (2.850,-3.400);
\draw[black!15] (2.850,-3.740) rectangle (3.800,-3.400);
\draw[black!15] (3.800,-3.740) rectangle (4.750,-3.400);
\draw[black!15] (4.750,-3.740) rectangle (5.700,-3.400);
\node[anchor=east] at (-0.05,-3.910) {GF180MCU, \texttt{jpeg}};
\fill[Meas!30] (0.000,-4.080) rectangle (0.950,-3.740);
\draw[white, line width=0.6pt] (0.000,-4.080) rectangle (0.950,-3.740);
\node at (0.475,-3.910) {R2$^{\mathrm{a}}$};
\draw[black!15] (0.950,-4.080) rectangle (1.900,-3.740);
\draw[black!15] (1.900,-4.080) rectangle (2.850,-3.740);
\draw[black!15] (2.850,-4.080) rectangle (3.800,-3.740);
\draw[black!15] (3.800,-4.080) rectangle (4.750,-3.740);
\draw[black!15] (4.750,-4.080) rectangle (5.700,-3.740);
\draw[black!40] (-3.0,-4.080) -- (5.700,-4.080);
\node[anchor=east] at (-0.05,-4.250) {ASAP7, \texttt{gcd}};
\fill[Meas!70] (0.000,-4.420) rectangle (0.950,-4.080);
\draw[white, line width=0.6pt] (0.000,-4.420) rectangle (0.950,-4.080);
\node at (0.475,-4.250) {R1};
\draw[black!15] (0.950,-4.420) rectangle (1.900,-4.080);
\draw[black!15] (1.900,-4.420) rectangle (2.850,-4.080);
\draw[black!15] (2.850,-4.420) rectangle (3.800,-4.080);
\draw[black!15] (3.800,-4.420) rectangle (4.750,-4.080);
\draw[black!15] (4.750,-4.420) rectangle (5.700,-4.080);
\node[anchor=east] at (-0.05,-4.590) {ASAP7, \texttt{aes}};
\fill[Meas!70] (0.000,-4.760) rectangle (0.950,-4.420);
\draw[white, line width=0.6pt] (0.000,-4.760) rectangle (0.950,-4.420);
\node at (0.475,-4.590) {R1};
\draw[black!15] (0.950,-4.760) rectangle (1.900,-4.420);
\fill[Meas!70] (1.900,-4.760) rectangle (2.850,-4.420);
\draw[white, line width=0.6pt] (1.900,-4.760) rectangle (2.850,-4.420);
\node at (2.375,-4.590) {R1};
\draw[black!15] (2.850,-4.760) rectangle (3.800,-4.420);
\draw[black!15] (3.800,-4.760) rectangle (4.750,-4.420);
\draw[black!15] (4.750,-4.760) rectangle (5.700,-4.420);
\node[anchor=east] at (-0.05,-4.930) {ASAP7, \texttt{ibex}};
\fill[Meas!70] (0.000,-5.100) rectangle (0.950,-4.760);
\draw[white, line width=0.6pt] (0.000,-5.100) rectangle (0.950,-4.760);
\node at (0.475,-4.930) {R1};
\draw[black!15] (0.950,-5.100) rectangle (1.900,-4.760);
\draw[black!15] (1.900,-5.100) rectangle (2.850,-4.760);
\draw[black!15] (2.850,-5.100) rectangle (3.800,-4.760);
\draw[black!15] (3.800,-5.100) rectangle (4.750,-4.760);
\draw[black!15] (4.750,-5.100) rectangle (5.700,-4.760);
\node[anchor=east] at (-0.05,-5.270) {ASAP7, \texttt{jpeg}};
\fill[Meas!70] (0.000,-5.440) rectangle (0.950,-5.100);
\draw[white, line width=0.6pt] (0.000,-5.440) rectangle (0.950,-5.100);
\node at (0.475,-5.270) {R1};
\draw[black!15] (0.950,-5.440) rectangle (1.900,-5.100);
\draw[black!15] (1.900,-5.440) rectangle (2.850,-5.100);
\draw[black!15] (2.850,-5.440) rectangle (3.800,-5.100);
\draw[black!15] (3.800,-5.440) rectangle (4.750,-5.100);
\draw[black!15] (4.750,-5.440) rectangle (5.700,-5.100);
\draw[black!40] (-3.0,-5.440) -- (5.700,-5.440);
\node[anchor=east] at (-0.05,-5.610) {Nangate45, \texttt{gcd}};
\fill[Meas!70] (0.000,-5.780) rectangle (0.950,-5.440);
\draw[white, line width=0.6pt] (0.000,-5.780) rectangle (0.950,-5.440);
\node at (0.475,-5.610) {R1};
\draw[black!15] (0.950,-5.780) rectangle (1.900,-5.440);
\fill[Meas!70] (1.900,-5.780) rectangle (2.850,-5.440);
\draw[white, line width=0.6pt] (1.900,-5.780) rectangle (2.850,-5.440);
\node at (2.375,-5.610) {R1};
\fill[Meas!30] (2.850,-5.780) rectangle (3.800,-5.440);
\draw[white, line width=0.6pt] (2.850,-5.780) rectangle (3.800,-5.440);
\node at (3.325,-5.610) {R2$^{\mathrm{b}}$};
\draw[black!15] (3.800,-5.780) rectangle (4.750,-5.440);
\draw[black!15] (4.750,-5.780) rectangle (5.700,-5.440);
\node[anchor=east] at (-0.05,-5.950) {Nangate45, \texttt{aes}};
\fill[Meas!70] (0.000,-6.120) rectangle (0.950,-5.780);
\draw[white, line width=0.6pt] (0.000,-6.120) rectangle (0.950,-5.780);
\node at (0.475,-5.950) {R1};
\draw[black!15] (0.950,-6.120) rectangle (1.900,-5.780);
\fill[Meas!70] (1.900,-6.120) rectangle (2.850,-5.780);
\draw[white, line width=0.6pt] (1.900,-6.120) rectangle (2.850,-5.780);
\node at (2.375,-5.950) {R1};
\fill[Meas!30] (2.850,-6.120) rectangle (3.800,-5.780);
\draw[white, line width=0.6pt] (2.850,-6.120) rectangle (3.800,-5.780);
\node at (3.325,-5.950) {R2$^{\mathrm{b}}$};
\draw[black!15] (3.800,-6.120) rectangle (4.750,-5.780);
\draw[black!15] (4.750,-6.120) rectangle (5.700,-5.780);
\node[anchor=east] at (-0.05,-6.290) {Nangate45, \texttt{ibex}};
\fill[Meas!70] (0.000,-6.460) rectangle (0.950,-6.120);
\draw[white, line width=0.6pt] (0.000,-6.460) rectangle (0.950,-6.120);
\node at (0.475,-6.290) {R1};
\draw[black!15] (0.950,-6.460) rectangle (1.900,-6.120);
\fill[Meas!70] (1.900,-6.460) rectangle (2.850,-6.120);
\draw[white, line width=0.6pt] (1.900,-6.460) rectangle (2.850,-6.120);
\node at (2.375,-6.290) {R1};
\fill[Meas!30] (2.850,-6.460) rectangle (3.800,-6.120);
\draw[white, line width=0.6pt] (2.850,-6.460) rectangle (3.800,-6.120);
\node at (3.325,-6.290) {R2$^{\mathrm{b}}$};
\draw[black!15] (3.800,-6.460) rectangle (4.750,-6.120);
\draw[black!15] (4.750,-6.460) rectangle (5.700,-6.120);
\node[anchor=east] at (-0.05,-6.630) {Nangate45, \texttt{jpeg}};
\fill[Meas!70] (0.000,-6.800) rectangle (0.950,-6.460);
\draw[white, line width=0.6pt] (0.000,-6.800) rectangle (0.950,-6.460);
\node at (0.475,-6.630) {R1};
\draw[black!15] (0.950,-6.800) rectangle (1.900,-6.460);
\draw[black!15] (1.900,-6.800) rectangle (2.850,-6.460);
\draw[black!15] (2.850,-6.800) rectangle (3.800,-6.460);
\draw[black!15] (3.800,-6.800) rectangle (4.750,-6.460);
\draw[black!15] (4.750,-6.800) rectangle (5.700,-6.460);
\node[anchor=east] at (-0.05,-6.970) {Nangate45, \texttt{ariane133}};
\fill[Meas!70] (0.000,-7.140) rectangle (0.950,-6.800);
\draw[white, line width=0.6pt] (0.000,-7.140) rectangle (0.950,-6.800);
\node at (0.475,-6.970) {R1};
\draw[black!15] (0.950,-7.140) rectangle (1.900,-6.800);
\fill[Meas!70] (1.900,-7.140) rectangle (2.850,-6.800);
\draw[white, line width=0.6pt] (1.900,-7.140) rectangle (2.850,-6.800);
\node at (2.375,-6.970) {R1};
\draw[black!15] (2.850,-7.140) rectangle (3.800,-6.800);
\draw[black!15] (3.800,-7.140) rectangle (4.750,-6.800);
\draw[black!15] (4.750,-7.140) rectangle (5.700,-6.800);
\draw[black!40] (-3.0,-7.140) -- (5.700,-7.140);
\node[anchor=east] at (-0.05,-7.310) {LibreLane, SKY130, \texttt{gcd}};
\fill[Meas!70] (0.000,-7.480) rectangle (0.950,-7.140);
\draw[white, line width=0.6pt] (0.000,-7.480) rectangle (0.950,-7.140);
\node at (0.475,-7.310) {R1};
\fill[Meas!70] (0.950,-7.480) rectangle (1.900,-7.140);
\draw[white, line width=0.6pt] (0.950,-7.480) rectangle (1.900,-7.140);
\node at (1.425,-7.310) {R1};
\fill[Meas!70] (1.900,-7.480) rectangle (2.850,-7.140);
\draw[white, line width=0.6pt] (1.900,-7.480) rectangle (2.850,-7.140);
\node at (2.375,-7.310) {R1};
\draw[black!15] (2.850,-7.480) rectangle (3.800,-7.140);
\fill[Meas!30] (3.800,-7.480) rectangle (4.750,-7.140);
\draw[white, line width=0.6pt] (3.800,-7.480) rectangle (4.750,-7.140);
\node at (4.275,-7.310) {R2$^{\mathrm{c}}$};
\fill[Meas!30] (4.750,-7.480) rectangle (5.700,-7.140);
\draw[white, line width=0.6pt] (4.750,-7.480) rectangle (5.700,-7.140);
\node at (5.225,-7.310) {R2$^{\mathrm{c}}$};
\node[anchor=east] at (-0.05,-7.650) {LibreLane, SKY130, \texttt{aes}};
\fill[Meas!70] (0.000,-7.820) rectangle (0.950,-7.480);
\draw[white, line width=0.6pt] (0.000,-7.820) rectangle (0.950,-7.480);
\node at (0.475,-7.650) {R1};
\fill[Meas!70] (0.950,-7.820) rectangle (1.900,-7.480);
\draw[white, line width=0.6pt] (0.950,-7.820) rectangle (1.900,-7.480);
\node at (1.425,-7.650) {R1};
\fill[Meas!70] (1.900,-7.820) rectangle (2.850,-7.480);
\draw[white, line width=0.6pt] (1.900,-7.820) rectangle (2.850,-7.480);
\node at (2.375,-7.650) {R1};
\draw[black!15] (2.850,-7.820) rectangle (3.800,-7.480);
\fill[Meas!30] (3.800,-7.820) rectangle (4.750,-7.480);
\draw[white, line width=0.6pt] (3.800,-7.820) rectangle (4.750,-7.480);
\node at (4.275,-7.650) {R2$^{\mathrm{c}}$};
\fill[Meas!30] (4.750,-7.820) rectangle (5.700,-7.480);
\draw[white, line width=0.6pt] (4.750,-7.820) rectangle (5.700,-7.480);
\node at (5.225,-7.650) {R2$^{\mathrm{c}}$};
\node[anchor=north west, align=left, text width=8.70cm] at (-3.0,-7.900) {%
\tikz\fill[Meas!70] (0,0) rectangle (0.3,0.18); R1 same files \quad
\tikz\fill[Meas!30] (0,0) rectangle (0.3,0.18); R2 same metrics \quad
\tikz\fill[black] (0,0) circle (0.9pt); LVS extraction differs\\
a: hierarchy in the database; b: version and file paths in the files; c: order of the library files};
\end{tikzpicture}}
\caption{Strongest strength reached by each case at each level of E1, over all its runs. Empty: level not tested. Dot: the netlist that KLayout extracts for LVS differs in some runs (LVS always passes; not part of R1). Letters: cause of R2 (Section~\ref{sec:res-causes}).}
\label{fig:ladder}
\end{figure}

For E1, L0 repeats each of the 23 cases five times, and seven of them also with the default seeds of ORFS. The other levels use 3 runs for each setting. L1 (ASLR off, \texttt{PYTHONHASHSEED=0}, locale \texttt{C} or \texttt{C.UTF-8}, and an environment larger by 1000 bytes) uses \texttt{gcd} and \texttt{aes} on SKY130 with ORFS, and \texttt{gcd} with LibreLane. L2 (1 to 16 threads) uses \texttt{gcd}, \texttt{aes}, and \texttt{ibex} on SKY130 and NanGate45, \texttt{aes} on ASAP7, and \texttt{ariane133} with 8 and 16 threads, with ORFS, and \texttt{gcd} and \texttt{aes} with LibreLane. L3 (a native build of the same commits) uses \texttt{gcd}, \texttt{aes}, and \texttt{ibex} on SKY130 and NanGate45. L4 uses \texttt{gcd} and \texttt{aes} on SKY130, with QEMU for ORFS, and with QEMU and native arm64 for LibreLane, because ORFS has no official arm64 image. The native build turns off the caches of Bazel, so all the about 15{,}500 compile actions of OpenROAD run on our server. Under QEMU, ORFS needs \texttt{KMP\_AFFINITY=disabled} to avoid a stop of OpenMP, so L1 also has control runs with this setting. In LibreLane, we set every thread setting explicitly, because by default it uses the number of cores of the host, also inside a container.

\subsection{Framework and Run Budget}
\label{sec:setup-framework}

Our open-source framework~\cite{pilato2026code} runs the flows from a configuration file, in a container or natively, and records for each run the provenance (digests, tool commits, PDK hashes, resolved configuration, machine, threads, and environment), the hashes after each stage, and the metrics. E1 used 348 runs (Section~\ref{sec:res-ladder}), and E2 646 runs. The comparison with a baseline (Section~\ref{sec:res-paired}) used 280 more runs, the normal mode of the router 324, the larger pools 76, the checks of the published results 221, and the runs at the versions of the two papers 3. In total, the study used 1{,}898 runs, including \texttt{ariane133}. With 4 threads, a single run of ORFS takes 1.3 to 2.3 minutes for \texttt{gcd}, 105 minutes for \texttt{jpeg} on IHP SG13G2, and 145 minutes for \texttt{ariane133}.

\section{Results}
\label{sec:results}

\begin{figure}[t]
\centering
\resizebox{\columnwidth}{!}{\begin{tikzpicture}[font=\scriptsize]
\node[anchor=south, align=center, font=\scriptsize\bfseries] at (0.450,0.03) {synth.\strut};
\node[anchor=south, align=center, font=\scriptsize\bfseries] at (1.350,0.03) {floorpl.\strut};
\node[anchor=south, align=center, font=\scriptsize\bfseries] at (2.250,0.03) {place\strut};
\node[anchor=south, align=center, font=\scriptsize\bfseries] at (3.150,0.03) {CTS\strut};
\node[anchor=south, align=center, font=\scriptsize\bfseries] at (4.050,0.03) {gl.\\route\strut};
\node[anchor=south, align=center, font=\scriptsize\bfseries] at (4.950,0.03) {det.\\route\strut};
\node[anchor=south, align=center, font=\scriptsize\bfseries] at (5.850,0.03) {finish\strut};
\node[anchor=south, align=center, font=\scriptsize\bfseries] at (6.950,0.03) {final\\layout\strut};
\node[anchor=south, align=center, font=\scriptsize\bfseries] at (7.850,0.03) {metrics\strut};
\node[anchor=south, align=center, font=\scriptsize\bfseries] at (8.750,0.03) {runs\strut};
\node[anchor=east] at (-0.05,-0.180) {L0, repetition};
\fill[Flow!7] (0.000,-0.360) rectangle (0.900,0.000);
\node at (0.450,-0.180) {2};
\draw[white, line width=0.6pt] (0.000,-0.360) rectangle (0.900,0.000);
\fill[Flow!7] (0.900,-0.360) rectangle (1.800,0.000);
\node at (1.350,-0.180) {2};
\draw[white, line width=0.6pt] (0.900,-0.360) rectangle (1.800,0.000);
\fill[Flow!7] (1.800,-0.360) rectangle (2.700,0.000);
\node at (2.250,-0.180) {2};
\draw[white, line width=0.6pt] (1.800,-0.360) rectangle (2.700,0.000);
\fill[Flow!7] (2.700,-0.360) rectangle (3.600,0.000);
\node at (3.150,-0.180) {2};
\draw[white, line width=0.6pt] (2.700,-0.360) rectangle (3.600,0.000);
\fill[Flow!7] (3.600,-0.360) rectangle (4.500,0.000);
\node at (4.050,-0.180) {2};
\draw[white, line width=0.6pt] (3.600,-0.360) rectangle (4.500,0.000);
\fill[Flow!7] (4.500,-0.360) rectangle (5.400,0.000);
\node at (4.950,-0.180) {2};
\draw[white, line width=0.6pt] (4.500,-0.360) rectangle (5.400,0.000);
\fill[Flow!7] (5.400,-0.360) rectangle (6.300,0.000);
\node at (5.850,-0.180) {2};
\draw[white, line width=0.6pt] (5.400,-0.360) rectangle (6.300,0.000);
\node[black!35] at (6.950,-0.180) {--};
\draw[white, line width=0.6pt] (6.500,-0.360) rectangle (7.400,0.000);
\node[black!35] at (7.850,-0.180) {--};
\draw[white, line width=0.6pt] (7.400,-0.360) rectangle (8.300,0.000);
\node at (8.750,-0.180) {140};
\node[anchor=east] at (-0.05,-0.540) {L1, process state};
\node[black!35] at (0.450,-0.540) {--};
\draw[white, line width=0.6pt] (0.000,-0.720) rectangle (0.900,-0.360);
\node[black!35] at (1.350,-0.540) {--};
\draw[white, line width=0.6pt] (0.900,-0.720) rectangle (1.800,-0.360);
\node[black!35] at (2.250,-0.540) {--};
\draw[white, line width=0.6pt] (1.800,-0.720) rectangle (2.700,-0.360);
\node[black!35] at (3.150,-0.540) {--};
\draw[white, line width=0.6pt] (2.700,-0.720) rectangle (3.600,-0.360);
\node[black!35] at (4.050,-0.540) {--};
\draw[white, line width=0.6pt] (3.600,-0.720) rectangle (4.500,-0.360);
\node[black!35] at (4.950,-0.540) {--};
\draw[white, line width=0.6pt] (4.500,-0.720) rectangle (5.400,-0.360);
\node[black!35] at (5.850,-0.540) {--};
\draw[white, line width=0.6pt] (5.400,-0.720) rectangle (6.300,-0.360);
\node[black!35] at (6.950,-0.540) {--};
\draw[white, line width=0.6pt] (6.500,-0.720) rectangle (7.400,-0.360);
\node[black!35] at (7.850,-0.540) {--};
\draw[white, line width=0.6pt] (7.400,-0.720) rectangle (8.300,-0.360);
\node at (8.750,-0.540) {30};
\node[anchor=east] at (-0.05,-0.900) {L2, threads};
\node[black!35] at (0.450,-0.900) {--};
\draw[white, line width=0.6pt] (0.000,-1.080) rectangle (0.900,-0.720);
\node[black!35] at (1.350,-0.900) {--};
\draw[white, line width=0.6pt] (0.900,-1.080) rectangle (1.800,-0.720);
\node[black!35] at (2.250,-0.900) {--};
\draw[white, line width=0.6pt] (1.800,-1.080) rectangle (2.700,-0.720);
\node[black!35] at (3.150,-0.900) {--};
\draw[white, line width=0.6pt] (2.700,-1.080) rectangle (3.600,-0.720);
\node[black!35] at (4.050,-0.900) {--};
\draw[white, line width=0.6pt] (3.600,-1.080) rectangle (4.500,-0.720);
\node[black!35] at (4.950,-0.900) {--};
\draw[white, line width=0.6pt] (4.500,-1.080) rectangle (5.400,-0.720);
\node[black!35] at (5.850,-0.900) {--};
\draw[white, line width=0.6pt] (5.400,-1.080) rectangle (6.300,-0.720);
\node[black!35] at (6.950,-0.900) {--};
\draw[white, line width=0.6pt] (6.500,-1.080) rectangle (7.400,-0.720);
\node[black!35] at (7.850,-0.900) {--};
\draw[white, line width=0.6pt] (7.400,-1.080) rectangle (8.300,-0.720);
\node at (8.750,-0.900) {90};
\node[anchor=east] at (-0.05,-1.260) {L3, native build};
\fill[Flow!45] (0.000,-1.440) rectangle (0.900,-1.080);
\node at (0.450,-1.260) {18};
\draw[white, line width=0.6pt] (0.000,-1.440) rectangle (0.900,-1.080);
\fill[Flow!37] (0.900,-1.440) rectangle (1.800,-1.080);
\node at (1.350,-1.260) {15};
\draw[white, line width=0.6pt] (0.900,-1.440) rectangle (1.800,-1.080);
\fill[Flow!37] (1.800,-1.440) rectangle (2.700,-1.080);
\node at (2.250,-1.260) {15};
\draw[white, line width=0.6pt] (1.800,-1.440) rectangle (2.700,-1.080);
\fill[Flow!37] (2.700,-1.440) rectangle (3.600,-1.080);
\node at (3.150,-1.260) {15};
\draw[white, line width=0.6pt] (2.700,-1.440) rectangle (3.600,-1.080);
\fill[Flow!37] (3.600,-1.440) rectangle (4.500,-1.080);
\node at (4.050,-1.260) {15};
\draw[white, line width=0.6pt] (3.600,-1.440) rectangle (4.500,-1.080);
\fill[Flow!37] (4.500,-1.440) rectangle (5.400,-1.080);
\node at (4.950,-1.260) {15};
\draw[white, line width=0.6pt] (4.500,-1.440) rectangle (5.400,-1.080);
\fill[Flow!45] (5.400,-1.440) rectangle (6.300,-1.080);
\node at (5.850,-1.260) {18};
\draw[white, line width=0.6pt] (5.400,-1.440) rectangle (6.300,-1.080);
\node[black!35] at (6.950,-1.260) {--};
\draw[white, line width=0.6pt] (6.500,-1.440) rectangle (7.400,-1.080);
\node[black!35] at (7.850,-1.260) {--};
\draw[white, line width=0.6pt] (7.400,-1.440) rectangle (8.300,-1.080);
\node at (8.750,-1.260) {18};
\node[anchor=east] at (-0.05,-1.620) {L4, QEMU on arm64};
\node[black!35] at (0.450,-1.620) {--};
\draw[white, line width=0.6pt] (0.000,-1.800) rectangle (0.900,-1.440);
\node[black!35] at (1.350,-1.620) {--};
\draw[white, line width=0.6pt] (0.900,-1.800) rectangle (1.800,-1.440);
\node[black!35] at (2.250,-1.620) {--};
\draw[white, line width=0.6pt] (1.800,-1.800) rectangle (2.700,-1.440);
\node[black!35] at (3.150,-1.620) {--};
\draw[white, line width=0.6pt] (2.700,-1.800) rectangle (3.600,-1.440);
\node[black!35] at (4.050,-1.620) {--};
\draw[white, line width=0.6pt] (3.600,-1.800) rectangle (4.500,-1.440);
\node[black!35] at (4.950,-1.620) {--};
\draw[white, line width=0.6pt] (4.500,-1.800) rectangle (5.400,-1.440);
\node[black!35] at (5.850,-1.620) {--};
\draw[white, line width=0.6pt] (5.400,-1.800) rectangle (6.300,-1.440);
\node[black!35] at (6.950,-1.620) {--};
\draw[white, line width=0.6pt] (6.500,-1.800) rectangle (7.400,-1.440);
\node[black!35] at (7.850,-1.620) {--};
\draw[white, line width=0.6pt] (7.400,-1.800) rectangle (8.300,-1.440);
\node at (8.750,-1.620) {6};
\draw[black!50] (-3.2,-1.800) -- (9.150,-1.800);
\node[anchor=east] at (-0.05,-1.980) {all seeds};
\fill[Flow!7] (0.000,-2.160) rectangle (0.900,-1.800);
\node at (0.450,-1.980) {10};
\draw[white, line width=0.6pt] (0.000,-2.160) rectangle (0.900,-1.800);
\fill[Flow!7] (0.900,-2.160) rectangle (1.800,-1.800);
\node at (1.350,-1.980) {10};
\draw[white, line width=0.6pt] (0.900,-2.160) rectangle (1.800,-1.800);
\fill[Thr!60] (1.800,-2.160) rectangle (2.700,-1.800);
\node at (2.250,-1.980) {210};
\draw[white, line width=0.6pt] (1.800,-2.160) rectangle (2.700,-1.800);
\fill[Thr!60] (2.700,-2.160) rectangle (3.600,-1.800);
\node at (3.150,-1.980) {210};
\draw[white, line width=0.6pt] (2.700,-2.160) rectangle (3.600,-1.800);
\fill[Thr!60] (3.600,-2.160) rectangle (4.500,-1.800);
\node at (4.050,-1.980) {210};
\draw[white, line width=0.6pt] (3.600,-2.160) rectangle (4.500,-1.800);
\fill[Thr!60] (4.500,-2.160) rectangle (5.400,-1.800);
\node at (4.950,-1.980) {210};
\draw[white, line width=0.6pt] (4.500,-2.160) rectangle (5.400,-1.800);
\fill[Thr!60] (5.400,-2.160) rectangle (6.300,-1.800);
\node at (5.850,-1.980) {210};
\draw[white, line width=0.6pt] (5.400,-2.160) rectangle (6.300,-1.800);
\fill[Thr!60] (6.500,-2.160) rectangle (7.400,-1.800);
\node at (6.950,-1.980) {210};
\draw[white, line width=0.6pt] (6.500,-2.160) rectangle (7.400,-1.800);
\fill[Thr!60] (7.400,-2.160) rectangle (8.300,-1.800);
\node at (7.850,-1.980) {210};
\draw[white, line width=0.6pt] (7.400,-2.160) rectangle (8.300,-1.800);
\node at (8.750,-1.980) {210};
\node[anchor=east] at (-0.05,-2.340) {global placement seed};
\node[black!35] at (0.450,-2.340) {--};
\draw[white, line width=0.6pt] (0.000,-2.520) rectangle (0.900,-2.160);
\node[black!35] at (1.350,-2.340) {--};
\draw[white, line width=0.6pt] (0.900,-2.520) rectangle (1.800,-2.160);
\fill[Thr!60] (1.800,-2.520) rectangle (2.700,-2.160);
\node at (2.250,-2.340) {20};
\draw[white, line width=0.6pt] (1.800,-2.520) rectangle (2.700,-2.160);
\fill[Thr!60] (2.700,-2.520) rectangle (3.600,-2.160);
\node at (3.150,-2.340) {20};
\draw[white, line width=0.6pt] (2.700,-2.520) rectangle (3.600,-2.160);
\fill[Thr!60] (3.600,-2.520) rectangle (4.500,-2.160);
\node at (4.050,-2.340) {20};
\draw[white, line width=0.6pt] (3.600,-2.520) rectangle (4.500,-2.160);
\fill[Thr!60] (4.500,-2.520) rectangle (5.400,-2.160);
\node at (4.950,-2.340) {20};
\draw[white, line width=0.6pt] (4.500,-2.520) rectangle (5.400,-2.160);
\fill[Thr!60] (5.400,-2.520) rectangle (6.300,-2.160);
\node at (5.850,-2.340) {20};
\draw[white, line width=0.6pt] (5.400,-2.520) rectangle (6.300,-2.160);
\fill[Thr!60] (6.500,-2.520) rectangle (7.400,-2.160);
\node at (6.950,-2.340) {20};
\draw[white, line width=0.6pt] (6.500,-2.520) rectangle (7.400,-2.160);
\fill[Thr!60] (7.400,-2.520) rectangle (8.300,-2.160);
\node at (7.850,-2.340) {20};
\draw[white, line width=0.6pt] (7.400,-2.520) rectangle (8.300,-2.160);
\node at (8.750,-2.340) {20};
\node[anchor=east] at (-0.05,-2.700) {global routing seed};
\node[black!35] at (0.450,-2.700) {--};
\draw[white, line width=0.6pt] (0.000,-2.880) rectangle (0.900,-2.520);
\node[black!35] at (1.350,-2.700) {--};
\draw[white, line width=0.6pt] (0.900,-2.880) rectangle (1.800,-2.520);
\node[black!35] at (2.250,-2.700) {--};
\draw[white, line width=0.6pt] (1.800,-2.880) rectangle (2.700,-2.520);
\node[black!35] at (3.150,-2.700) {--};
\draw[white, line width=0.6pt] (2.700,-2.880) rectangle (3.600,-2.520);
\fill[Thr!60] (3.600,-2.880) rectangle (4.500,-2.520);
\node at (4.050,-2.700) {20};
\draw[white, line width=0.6pt] (3.600,-2.880) rectangle (4.500,-2.520);
\fill[Thr!60] (4.500,-2.880) rectangle (5.400,-2.520);
\node at (4.950,-2.700) {20};
\draw[white, line width=0.6pt] (4.500,-2.880) rectangle (5.400,-2.520);
\fill[Thr!60] (5.400,-2.880) rectangle (6.300,-2.520);
\node at (5.850,-2.700) {20};
\draw[white, line width=0.6pt] (5.400,-2.880) rectangle (6.300,-2.520);
\fill[Thr!60] (6.500,-2.880) rectangle (7.400,-2.520);
\node at (6.950,-2.700) {20};
\draw[white, line width=0.6pt] (6.500,-2.880) rectangle (7.400,-2.520);
\fill[Thr!60] (7.400,-2.880) rectangle (8.300,-2.520);
\node at (7.850,-2.700) {20};
\draw[white, line width=0.6pt] (7.400,-2.880) rectangle (8.300,-2.520);
\node at (8.750,-2.700) {20};
\node[anchor=east] at (-0.05,-3.060) {OpenROAD seed};
\node[black!35] at (0.450,-3.060) {--};
\draw[white, line width=0.6pt] (0.000,-3.240) rectangle (0.900,-2.880);
\node[black!35] at (1.350,-3.060) {--};
\draw[white, line width=0.6pt] (0.900,-3.240) rectangle (1.800,-2.880);
\node[black!35] at (2.250,-3.060) {--};
\draw[white, line width=0.6pt] (1.800,-3.240) rectangle (2.700,-2.880);
\node[black!35] at (3.150,-3.060) {--};
\draw[white, line width=0.6pt] (2.700,-3.240) rectangle (3.600,-2.880);
\node[black!35] at (4.050,-3.060) {--};
\draw[white, line width=0.6pt] (3.600,-3.240) rectangle (4.500,-2.880);
\node[black!35] at (4.950,-3.060) {--};
\draw[white, line width=0.6pt] (4.500,-3.240) rectangle (5.400,-2.880);
\node[black!35] at (5.850,-3.060) {--};
\draw[white, line width=0.6pt] (5.400,-3.240) rectangle (6.300,-2.880);
\node[black!35] at (6.950,-3.060) {--};
\draw[white, line width=0.6pt] (6.500,-3.240) rectangle (7.400,-2.880);
\node[black!35] at (7.850,-3.060) {--};
\draw[white, line width=0.6pt] (7.400,-3.240) rectangle (8.300,-2.880);
\node at (8.750,-3.060) {20};
\node[anchor=east] at (-0.05,-3.420) {new signal names};
\fill[Thr!60] (0.000,-3.600) rectangle (0.900,-3.240);
\node at (0.450,-3.420) {100};
\draw[white, line width=0.6pt] (0.000,-3.600) rectangle (0.900,-3.240);
\fill[Thr!60] (0.900,-3.600) rectangle (1.800,-3.240);
\node at (1.350,-3.420) {100};
\draw[white, line width=0.6pt] (0.900,-3.600) rectangle (1.800,-3.240);
\fill[Thr!60] (1.800,-3.600) rectangle (2.700,-3.240);
\node at (2.250,-3.420) {100};
\draw[white, line width=0.6pt] (1.800,-3.600) rectangle (2.700,-3.240);
\fill[Thr!60] (2.700,-3.600) rectangle (3.600,-3.240);
\node at (3.150,-3.420) {100};
\draw[white, line width=0.6pt] (2.700,-3.600) rectangle (3.600,-3.240);
\fill[Thr!60] (3.600,-3.600) rectangle (4.500,-3.240);
\node at (4.050,-3.420) {100};
\draw[white, line width=0.6pt] (3.600,-3.600) rectangle (4.500,-3.240);
\fill[Thr!60] (4.500,-3.600) rectangle (5.400,-3.240);
\node at (4.950,-3.420) {100};
\draw[white, line width=0.6pt] (4.500,-3.600) rectangle (5.400,-3.240);
\fill[Thr!60] (5.400,-3.600) rectangle (6.300,-3.240);
\node at (5.850,-3.420) {100};
\draw[white, line width=0.6pt] (5.400,-3.600) rectangle (6.300,-3.240);
\fill[Thr!48] (6.500,-3.600) rectangle (7.400,-3.240);
\node at (6.950,-3.420) {80};
\draw[white, line width=0.6pt] (6.500,-3.600) rectangle (7.400,-3.240);
\fill[Thr!42] (7.400,-3.600) rectangle (8.300,-3.240);
\node at (7.850,-3.420) {70};
\draw[white, line width=0.6pt] (7.400,-3.600) rectangle (8.300,-3.240);
\node at (8.750,-3.420) {100};
\node[anchor=east] at (-0.05,-3.780) {reordered modules};
\fill[Flow!27] (0.000,-3.960) rectangle (0.900,-3.600);
\node at (0.450,-3.780) {60};
\draw[white, line width=0.6pt] (0.000,-3.960) rectangle (0.900,-3.600);
\fill[Flow!22] (0.900,-3.960) rectangle (1.800,-3.600);
\node at (1.350,-3.780) {50};
\draw[white, line width=0.6pt] (0.900,-3.960) rectangle (1.800,-3.600);
\fill[Flow!22] (1.800,-3.960) rectangle (2.700,-3.600);
\node at (2.250,-3.780) {50};
\draw[white, line width=0.6pt] (1.800,-3.960) rectangle (2.700,-3.600);
\fill[Flow!22] (2.700,-3.960) rectangle (3.600,-3.600);
\node at (3.150,-3.780) {50};
\draw[white, line width=0.6pt] (2.700,-3.960) rectangle (3.600,-3.600);
\fill[Flow!22] (3.600,-3.960) rectangle (4.500,-3.600);
\node at (4.050,-3.780) {50};
\draw[white, line width=0.6pt] (3.600,-3.960) rectangle (4.500,-3.600);
\fill[Flow!22] (4.500,-3.960) rectangle (5.400,-3.600);
\node at (4.950,-3.780) {50};
\draw[white, line width=0.6pt] (4.500,-3.960) rectangle (5.400,-3.600);
\fill[Flow!22] (5.400,-3.960) rectangle (6.300,-3.600);
\node at (5.850,-3.780) {50};
\draw[white, line width=0.6pt] (5.400,-3.960) rectangle (6.300,-3.600);
\node[black!35] at (6.950,-3.780) {--};
\draw[white, line width=0.6pt] (6.500,-3.960) rectangle (7.400,-3.600);
\node[black!35] at (7.850,-3.780) {--};
\draw[white, line width=0.6pt] (7.400,-3.960) rectangle (8.300,-3.600);
\node at (8.750,-3.780) {100};
\node[anchor=east] at (-0.05,-4.140) {clock period $\pm$0.5--1\%};
\fill[Thr!60] (0.000,-4.320) rectangle (0.900,-3.960);
\node at (0.450,-4.140) {84};
\draw[white, line width=0.6pt] (0.000,-4.320) rectangle (0.900,-3.960);
\fill[Thr!60] (0.900,-4.320) rectangle (1.800,-3.960);
\node at (1.350,-4.140) {84};
\draw[white, line width=0.6pt] (0.900,-4.320) rectangle (1.800,-3.960);
\fill[Thr!60] (1.800,-4.320) rectangle (2.700,-3.960);
\node at (2.250,-4.140) {84};
\draw[white, line width=0.6pt] (1.800,-4.320) rectangle (2.700,-3.960);
\fill[Thr!60] (2.700,-4.320) rectangle (3.600,-3.960);
\node at (3.150,-4.140) {84};
\draw[white, line width=0.6pt] (2.700,-4.320) rectangle (3.600,-3.960);
\fill[Thr!60] (3.600,-4.320) rectangle (4.500,-3.960);
\node at (4.050,-4.140) {84};
\draw[white, line width=0.6pt] (3.600,-4.320) rectangle (4.500,-3.960);
\fill[Thr!60] (4.500,-4.320) rectangle (5.400,-3.960);
\node at (4.950,-4.140) {84};
\draw[white, line width=0.6pt] (4.500,-4.320) rectangle (5.400,-3.960);
\fill[Thr!60] (5.400,-4.320) rectangle (6.300,-3.960);
\node at (5.850,-4.140) {84};
\draw[white, line width=0.6pt] (5.400,-4.320) rectangle (6.300,-3.960);
\fill[Thr!59] (6.500,-4.320) rectangle (7.400,-3.960);
\node at (6.950,-4.140) {83};
\draw[white, line width=0.6pt] (6.500,-4.320) rectangle (7.400,-3.960);
\fill[Thr!60] (7.400,-4.320) rectangle (8.300,-3.960);
\node at (7.850,-4.140) {84};
\draw[white, line width=0.6pt] (7.400,-4.320) rectangle (8.300,-3.960);
\node at (8.750,-4.140) {84};
\node[anchor=east] at (-0.05,-4.500) {utilization $\pm$1};
\fill[Thr!9] (0.000,-4.680) rectangle (0.900,-4.320);
\node at (0.450,-4.500) {2};
\draw[white, line width=0.6pt] (0.000,-4.680) rectangle (0.900,-4.320);
\fill[Thr!60] (0.900,-4.680) rectangle (1.800,-4.320);
\node at (1.350,-4.500) {40};
\draw[white, line width=0.6pt] (0.900,-4.680) rectangle (1.800,-4.320);
\fill[Thr!60] (1.800,-4.680) rectangle (2.700,-4.320);
\node at (2.250,-4.500) {40};
\draw[white, line width=0.6pt] (1.800,-4.680) rectangle (2.700,-4.320);
\fill[Thr!60] (2.700,-4.680) rectangle (3.600,-4.320);
\node at (3.150,-4.500) {40};
\draw[white, line width=0.6pt] (2.700,-4.680) rectangle (3.600,-4.320);
\fill[Thr!60] (3.600,-4.680) rectangle (4.500,-4.320);
\node at (4.050,-4.500) {40};
\draw[white, line width=0.6pt] (3.600,-4.680) rectangle (4.500,-4.320);
\fill[Thr!60] (4.500,-4.680) rectangle (5.400,-4.320);
\node at (4.950,-4.500) {40};
\draw[white, line width=0.6pt] (4.500,-4.680) rectangle (5.400,-4.320);
\fill[Thr!60] (5.400,-4.680) rectangle (6.300,-4.320);
\node at (5.850,-4.500) {40};
\draw[white, line width=0.6pt] (5.400,-4.680) rectangle (6.300,-4.320);
\fill[Thr!60] (6.500,-4.680) rectangle (7.400,-4.320);
\node at (6.950,-4.500) {40};
\draw[white, line width=0.6pt] (6.500,-4.680) rectangle (7.400,-4.320);
\fill[Thr!60] (7.400,-4.680) rectangle (8.300,-4.320);
\node at (7.850,-4.500) {40};
\draw[white, line width=0.6pt] (7.400,-4.680) rectangle (8.300,-4.320);
\node at (8.750,-4.500) {40};
\node[rotate=90, font=\scriptsize\bfseries] at (-3.05,-0.900) {E1};
\node[rotate=90, font=\scriptsize\bfseries] at (-3.05,-3.240) {E2};
\end{tikzpicture}}
\caption{Runs in which the files of a stage differ from the reference run (ORFS). Layout: the final DEF, GDS, or netlist differ; metrics: at least one primary metric differs. Gray: only metadata or the database differ; red: the design changes. LVS files of KLayout are not counted. LibreLane names its files in another way and is not shown.}
\label{fig:stages}
\end{figure}

\subsection{Same Inputs, Same Result?}
\label{sec:res-ladder}

\textbf{Level L0.} We repeated each of the 23 cases five times on the same machine, and the seven ORFS cases of E1 also with the default seed configuration of ORFS (150 runs). In all the 30 groups, the primary metrics and the pass or fail result of every repetition are identical to the reference run, with $\mu = 1\%$ and $\mu = 5\%$, and LVS is clean in every run where the flow runs it. 29 of the 30 groups also reach R1; only \texttt{jpeg} on GF180MCU stays at R2 (Section~\ref{sec:res-causes}). So, the variation that we measure in E2 (Section~\ref{sec:res-fragile}) comes only from the equivalent inputs.

\textbf{Levels L1 to L4.} No other hidden factor changes a metric or a pass or fail result (Fig.~\ref{fig:ladder}). At L1 (48 runs) and L2 (114 runs, from 1 to 16 threads), every file of the flow is identical to the reference run: these factors change only the run time. At L3 (18 runs), the native build gives the same metrics and the same final DEF, GDS, and netlist as the image; only intermediate files that store the build and the source paths differ. At L4 (18 runs on the Mac), ORFS under emulation gives exactly the same files as the server, and LibreLane, both under emulation and native on arm64, gives the same metrics and final views, but a different final database (Section~\ref{sec:res-causes}).

\begin{table*}[t]
\centering
\caption{Noise thresholds, null tuner, and pass/fail changes under equivalent inputs (E2; main runs: randomized global routing with fixed seeds, Section~\ref{sec:setup-equiv}). Values in \%. $T$: 95th percentile of the relative difference between two equivalent runs. $G(10)$: expected gain of the best of 10 runs over the median. Flips: runs whose timing result at $\mu = 1\%$ differs from the reference run. Clock: effective clock period; WL: routed wirelength. --: no input of this type.}
\label{tab:noise}
\footnotesize
\setlength{\tabcolsep}{3.2pt}
\begin{tabular}{@{}lll rrrr rrrr rr rr@{}}
\toprule
 & & & \multicolumn{4}{c}{$T^{\mathrm{design}}$} & \multicolumn{4}{c}{$T^{\mathrm{seed}}$} & \multicolumn{2}{c}{$G(10)$, clock} & \multicolumn{2}{c}{Flips} \\
\cmidrule(lr){4-7}\cmidrule(lr){8-11}\cmidrule(lr){12-13}\cmidrule(l){14-15}
Flow & PDK & Design & clock & area & power & WL & clock & area & power & WL & design & seed & design & seed \\
\midrule
ORFS & SKY130 & \texttt{gcd} & 0.00 & 0.00 & 0.00 & 0.00 & 4.77 & 7.28 & 15.28 & 27.35 & 0.00 & 2.34 & 0/20 & 0/10 \\
 & & \texttt{aes} & 6.08 & 4.53 & 4.36 & 2.88 & 7.03 & 5.87 & 5.60 & 3.45 & 1.80 & 1.63 & 1/20 & 2/10 \\
 & & \texttt{ibex} & -- & -- & -- & -- & 3.33 & 5.45 & 5.39 & 5.84 & -- & 1.20 & -- & 7/10 \\
 & & \texttt{jpeg} & -- & -- & -- & -- & 2.23 & 1.67 & 3.43 & 3.26 & -- & 1.27 & -- & 0/10 \\
\addlinespace
 & NanGate45 & \texttt{gcd} & 0.00 & 0.00 & 0.00 & 0.00 & 4.55 & 11.22 & 13.94 & 47.15 & 0.00 & 1.02 & 0/20 & 3/10 \\
 & & \texttt{aes} & 1.57 & 0.67 & 0.72 & 0.62 & 1.20 & 0.57 & 0.40 & 0.54 & 0.42 & 0.52 & 1/20 & 0/10 \\
 & & \texttt{ibex} & -- & -- & -- & -- & 1.22 & 0.66 & 1.27 & 1.27 & -- & 0.71 & -- & 0/10 \\
 & & \texttt{jpeg} & -- & -- & -- & -- & 2.79 & 0.86 & 2.57 & 2.94 & -- & 1.04 & -- & 0/10 \\
 & & \texttt{ariane133} & -- & -- & -- & -- & 2.00 & 0.09 & 0.20 & 0.61 & -- & 1.17 & -- & 1/10 \\
\addlinespace
 & ASAP7 & \texttt{gcd} & 0.04 & 0.00 & 0.05 & 0.40 & 0.98 & 2.10 & 5.96 & 4.18 & 0.00 & 0.65 & 0/20 & 0/10 \\
 & & \texttt{aes} & 0.73 & 0.12 & 0.10 & 0.10 & 1.72 & 0.93 & 1.08 & 1.41 & 0.38 & 0.71 & 0/20 & 0/10 \\
 & & \texttt{ibex} & -- & -- & -- & -- & 1.25 & 1.00 & 1.84 & 1.44 & -- & 0.62 & -- & 1/10 \\
 & & \texttt{jpeg} & -- & -- & -- & -- & 4.72 & 0.62 & 1.02 & 1.36 & -- & 1.39 & -- & 1/10 \\
\addlinespace
 & GF180MCU & \texttt{gcd} & 0.00 & 0.00 & 0.00 & 0.00 & 2.38 & 4.65 & 6.82 & 10.92 & 0.00 & 1.84 & 0/20 & 1/10 \\
 & & \texttt{aes} & 1.34 & 3.93 & 3.28 & 2.51 & 1.82 & 2.83 & 2.32 & 1.92 & 0.45 & 1.19 & 0/20 & 0/10 \\
 & & \texttt{ibex} & -- & -- & -- & -- & 1.31 & 2.21 & 1.52 & 2.04 & -- & 0.83 & -- & 4/10 \\
 & & \texttt{jpeg} & -- & -- & -- & -- & 1.96 & 0.88 & 2.45 & 2.28 & -- & 1.13 & -- & 2/10 \\
\addlinespace
 & IHP SG13G2 & \texttt{gcd} & 0.13 & 0.00 & 0.01 & 0.09 & 5.21 & 5.09 & 4.91 & 8.75 & 0.08 & 1.62 & 0/20 & 1/10 \\
 & & \texttt{aes} & 2.39 & 1.09 & 1.59 & 0.93 & 5.48 & 2.74 & 3.90 & 3.87 & 1.23 & 2.25 & 9/20 & 8/10 \\
 & & \texttt{ibex} & -- & -- & -- & -- & 3.26 & 0.14 & 0.96 & 1.96 & -- & 2.07 & -- & 0/10 \\
 & & \texttt{jpeg} & -- & -- & -- & -- & 7.50 & 2.35 & 2.48 & 1.93 & -- & 4.18 & -- & 8/10 \\
\midrule
LibreLane & SKY130 & \texttt{gcd} & 0.00 & 0.00 & 0.00 & 0.00 & -- & -- & -- & -- & 0.00 & -- & 0/20 & -- \\
 & & \texttt{aes} & 8.69 & 5.53 & 7.19 & 5.89 & -- & -- & -- & -- & 5.08 & -- & 4/20 & -- \\
\bottomrule
\end{tabular}
\end{table*}

\subsection{Where and Why Runs Become Different}
\label{sec:res-causes}

Fig.~\ref{fig:stages} shows in which stages the files differ from the reference run. In E1, files differ only at L0 (in one case), at L3, and, for LibreLane, at L4, and never in the design. In E2, the first stage that differs is the stage where the input enters the flow (Fig.~\ref{fig:eda_flow}). A difference in the files is not always a difference in the result: new module orders change the intermediate files in 60 of 100 runs, but never a metric, and new signal names change the files of synthesis in all the runs, but the metrics only in 70 runs.

The differences of E1 have few causes, and none of them changes the design. At L0, in \texttt{jpeg} on GF180MCU, which uses the hierarchical flow of OpenROAD, the database after synthesis differs in 2 of the 5 runs, only in the part that stores the hierarchy. On SKY130, the netlist that KLayout extracts for LVS also changes between identical runs, but LVS always passes. At L3, the two builds write different versions and source paths into the intermediate files, so the path of the input is also a hidden factor. The official image also does not record the commit of Yosys that it contains. At L4, LibreLane takes the order of its library files from the file system, and this order is different on the server (ext4) and on the Mac (APFS). Finally, a pinned build is not always repeatable: the pinned source archive of a dependency of OpenROAD changed its hash after seven months, and a default build reads compiled objects from a remote cache (Section~\ref{sec:setup-ladder}).

\subsection{How Fragile Is a Reproducible Run?}
\label{sec:res-fragile}
Table~\ref{tab:noise} gives the noise thresholds of all the cases.

\textbf{Module order.} A new order of the modules and of the files never changes a metric: its threshold is 0 for every metric in every case, with both flows and with both Yosys and \texttt{syn}. Apart from the attributes that store the position of each line, all the files are identical to the reference run: the synthesis tool removes the order in its first steps. Fi\v{s}er et al.\ found the opposite for synthesis~\cite{fiser2014bias}: a recent flow seems to be robust to this change.

\textbf{Signal names.} New names for the internal signals are the noisy type of RTL variant, so $T^{\mathrm{design}}$ is always their threshold. For \texttt{gcd}, this threshold is zero or almost zero: it is 0 for all the metrics with Yosys, and below 0.5\% with \texttt{syn} (ASAP7 and IHP SG13G2). For \texttt{aes}, the threshold is between 0.1\% and 8.7\%. The largest value is 8.7\%, for the clock period with LibreLane on SKY130. So, new names in the code can move the clock period of \texttt{aes} by several percent.

\textbf{Seeds.} The seeds give a threshold of about 1\% to 7.5\% for the clock period in all the cases of ORFS. For small designs, the effect on the other metrics can be much larger: for \texttt{gcd}, the threshold of the wirelength is 27\% on SKY130 and 47\% on NanGate45, and the one of the power is up to 15\%. With a few hundred cells, a new placement or a new route of a few nets is a large part of the design. In most cases, $T^{\mathrm{seed}}$ is larger than $T^{\mathrm{design}}$, but not in all of them: on NanGate45, \texttt{aes} has a larger threshold with the RTL variants for all the four metrics, and on GF180MCU for the area, the power, and the wirelength. Changing one seed at a time on \texttt{aes} shows that the seed of detailed routing changes no metric, and that the noise comes from global placement and, for the clock period, also from global routing.

\textbf{Normal mode of global routing.} In the normal mode, the seeds give about the same thresholds: $T^{\mathrm{seed}}$ in the normal mode, divided by $T^{\mathrm{seed}}$ with fixed seeds, has a median of 1.00 over the 63 combinations of case and metric (from 0.56 to 4.54). The thresholds of the RTL variants become smaller: the median ratio is 0.70, and for the clock period of \texttt{aes} on IHP SG13G2 the threshold goes from 2.4\% to 0.3\%. LibreLane does not use this mode, so its thresholds do not change.

\textbf{Rare events and larger pools.} A pool of 11 runs misses rare events. In the normal mode, one seed of \texttt{aes} on SKY130 gives a clock period of 4.92~ns, 33\% more than the other 20 runs (from 3.63 to 3.94~ns), so the threshold of this clock period becomes 31.9\%. In the pool of 41 seeds of the same case, one seed stops in global routing because of congestion, and another one gives a clock period 20.6\% worse than the reference. With 41 runs, the threshold is larger than with 11 runs in all the 9 combinations of case and metric (\texttt{aes} on SKY130, ASAP7, and NanGate45; clock period, area, and power), by 1.5 times in the median (from 1.02 to 2.61 times). In the main runs, the 95\% interval of the threshold goes from 0.68 to 1.17 times $T$ in the median over the cases, for all the metrics. But the bootstrap over the 11 runs does not solve this problem: its 95\% interval contains the threshold of 41 runs in only 3 of the 9 combinations, and in only 26\% to 77\% of random pools of 11 runs, because it cannot create differences larger than the ones in the pool. In the larger pools of the published results (Section~\ref{sec:res-nulltuner}), the threshold of the wirelength grows by 1.05 to 1.62 times, but the threshold of the clock period can also become smaller, because a rare event weighs less in a larger pool: for \texttt{aes} on SKY130 in the normal mode, it goes from 31.9\% to 22.8\%. So, the thresholds of Table~\ref{tab:noise} are uncertain estimates: in most cases the real noise is larger, but a larger pool can also give a smaller threshold. A seed can even break the flow, and a small real change too: with a target clock 0.5\% shorter, the run of \texttt{bp\_fe} stops when it builds the power grid.

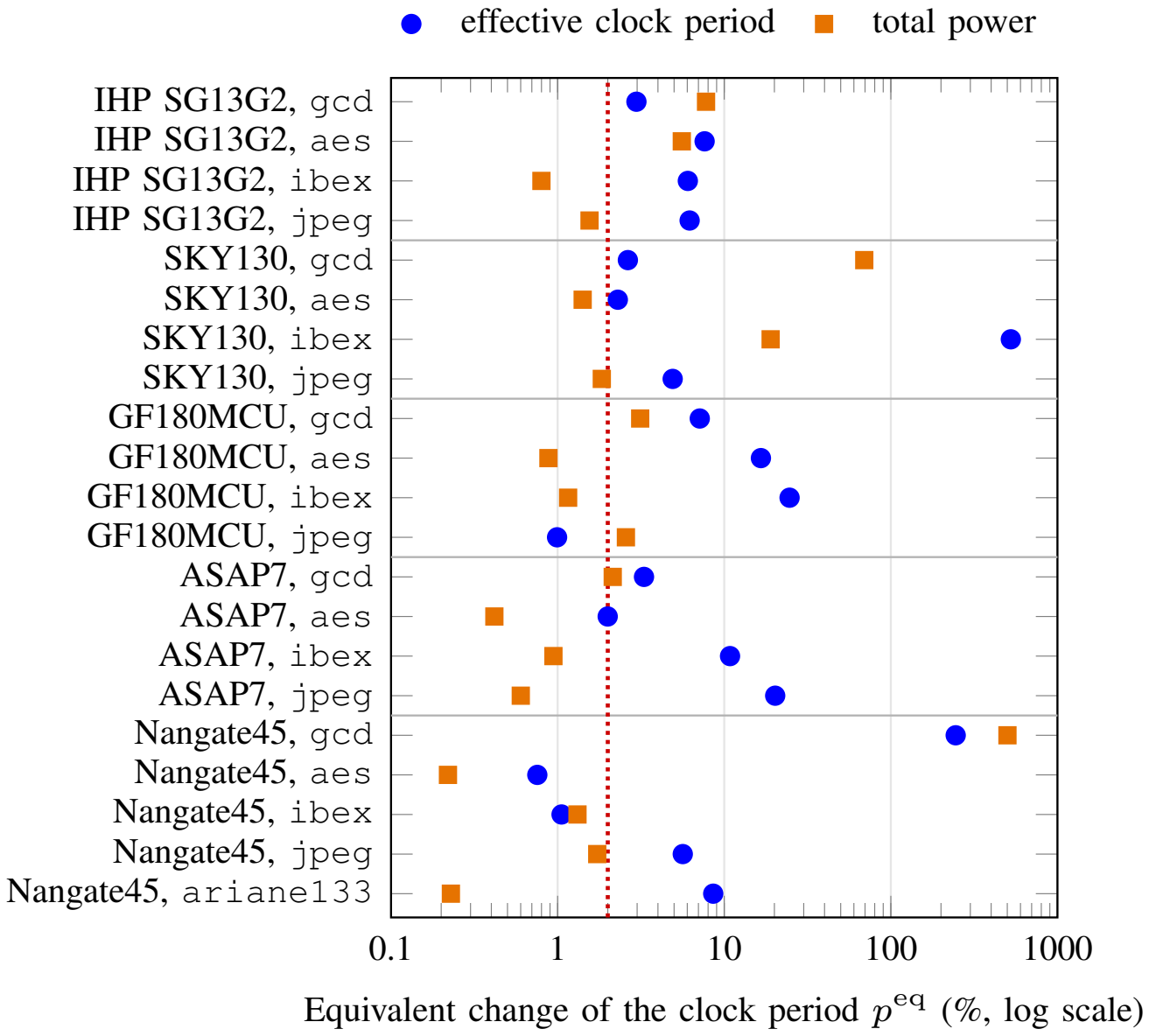
\begin{figure}[t]
\centering
\resizebox{\columnwidth}{!}{\begin{tikzpicture}
\begin{axis}[
  width=6.2cm, height=7.4cm,
  xmode=log, xmin=0.1, xmax=1000,
  xtick={0.1,1,10,100,1000}, xticklabels={0.1,1,10,100,1000},
  xlabel={Equivalent change of the clock period $p^{\mathrm{eq}}$ (\%, log scale)},
  ymin=0.4, ymax=21.6,
  ytick={21,20,19,18,17,16,15,14,13,12,11,10,9,8,7,6,5,4,3,2,1}, yticklabels={{IHP SG13G2, \texttt{gcd}},{IHP SG13G2, \texttt{aes}},{IHP SG13G2, \texttt{ibex}},{IHP SG13G2, \texttt{jpeg}},{SKY130, \texttt{gcd}},{SKY130, \texttt{aes}},{SKY130, \texttt{ibex}},{SKY130, \texttt{jpeg}},{GF180MCU, \texttt{gcd}},{GF180MCU, \texttt{aes}},{GF180MCU, \texttt{ibex}},{GF180MCU, \texttt{jpeg}},{ASAP7, \texttt{gcd}},{ASAP7, \texttt{aes}},{ASAP7, \texttt{ibex}},{ASAP7, \texttt{jpeg}},{Nangate45, \texttt{gcd}},{Nangate45, \texttt{aes}},{Nangate45, \texttt{ibex}},{Nangate45, \texttt{jpeg}},{Nangate45, \texttt{ariane133}}},
  tick label style={font=\scriptsize}, label style={font=\scriptsize},
  xmajorgrids, grid style={black!10},
  legend style={font=\scriptsize, draw=none, at={(0.5,1.02)}, anchor=south, legend columns=2, column sep=6pt},
]
\addplot[only marks, mark=*, mark size=1.8pt, Eone] coordinates {(2.9711,21) (7.6248,20) (6.0459,19) (6.1983,18) (2.6396,17) (2.2974,16) (525.1057,15) (4.9035,14) (7.1311,13) (16.6012,12) (24.6693,11) (0.9922,10) (3.2989,9) (1.9978,8) (10.8341,7) (20.2224,6) (245.0382,5) (0.7551,4) (1.0555,3) (5.6377,2) (8.5874,1)};
\addlegendentry{effective clock period}
\addplot[only marks, mark=square*, mark size=1.6pt, Small!90!black] coordinates {(7.7772,21) (5.5627,20) (0.7993,19) (1.5540,18) (69.2577,17) (1.4132,16) (18.9910,15) (1.8413,14) (3.1300,13) (0.8805,12) (1.1559,11) (2.5692,10) (2.1414,9) (0.4171,8) (0.9436,7) (0.6009,6) (501.1311,5) (0.2196,4) (1.3155,3) (1.7287,2) (0.2287,1)};
\addlegendentry{total power}
\draw[black!30] (axis cs:0.1,17.5) -- (axis cs:1000,17.5);
\draw[black!30] (axis cs:0.1,13.5) -- (axis cs:1000,13.5);
\draw[black!30] (axis cs:0.1,9.5) -- (axis cs:1000,9.5);
\draw[black!30] (axis cs:0.1,5.5) -- (axis cs:1000,5.5);
\draw[Thr!80!black, densely dotted, thick] (axis cs:2,0.4) -- (axis cs:2,21.6);
\end{axis}
\end{tikzpicture}}
\caption{Noise of the seeds as an equivalent change of the target clock period ($p^{\mathrm{eq}}$), for the 21 cases of ORFS (main runs; log scale). Right of the dotted line: the noise moves the metric more than a real change of 2\% of the target clock. Very large values: the metric does not respond to the clock.}
\label{fig:peq}
\end{figure}

\textbf{Small real changes.} The power responds most to the target clock, the effective clock period does not always follow it, and the utilization has almost no effect. Fig.~\ref{fig:peq} shows the noise of the seeds as an equivalent change of the target clock period ($p^{\mathrm{eq}}$). For the effective clock period, the noise of the seeds is the same as a change of the target clock period of at least 2\% in 18 of the 21 cases of ORFS, and of 0.8\% to 1.1\% in the other three. For the power, the noise of the seeds is the same as a clock change of at most 2\% in 13 of the 21 cases. So, in most cases, a single run cannot show the effect of a change of $\pm 1\%$ of the target clock period on the timing.

\begin{figure*}[t]
\centering
\resizebox{\textwidth}{!}{\begin{tikzpicture}
\begin{groupplot}[group style={group size=2 by 1, horizontal sep=0.35cm, y descriptions at=edge left},
  width=6.4cm, height=10.5cm,
  ymin=0.4, ymax=23.6, ytick={23,22,21,20,19,18,17,16,15,14,13,12,11,10,9,8,7,6,5,4,3,2,1},
  tick label style={font=\scriptsize}, label style={font=\scriptsize}, title style={font=\scriptsize\bfseries},
  xmajorgrids, grid style={black!10}, clip=false,
]
\nextgroupplot[title={Effective clock period}, xmin=-7, xmax=7, xlabel={Change from the reference run (\%)},
  yticklabels={{IHP SG13G2, \texttt{gcd}},{IHP SG13G2, \texttt{aes}},{IHP SG13G2, \texttt{ibex}},{IHP SG13G2, \texttt{jpeg}},{SKY130, \texttt{gcd}},{SKY130, \texttt{aes}},{SKY130, \texttt{ibex}},{SKY130, \texttt{jpeg}},{GF180MCU, \texttt{gcd}},{GF180MCU, \texttt{aes}},{GF180MCU, \texttt{ibex}},{GF180MCU, \texttt{jpeg}},{ASAP7, \texttt{gcd}},{ASAP7, \texttt{aes}},{ASAP7, \texttt{ibex}},{ASAP7, \texttt{jpeg}},{Nangate45, \texttt{gcd}},{Nangate45, \texttt{aes}},{Nangate45, \texttt{ibex}},{Nangate45, \texttt{jpeg}},{Nangate45, \texttt{ariane133}},{LibreLane, SKY130, \texttt{gcd}},{LibreLane, SKY130, \texttt{aes}}},
  legend to name=distlegend, legend columns=4, legend style={font=\scriptsize, draw=none, column sep=6pt}]
\addlegendimage{only marks, mark=*, mark size=1.3pt, Etwo, fill opacity=0.6}\addlegendentry{new seeds}
\addlegendimage{only marks, mark=diamond*, mark size=1.6pt, Eone}\addlegendentry{new signal names}
\addlegendimage{area legend, draw=none, fill=Thr!10}\addlegendentry{fails timing, $\mu = 1\%$}
\addlegendimage{area legend, draw=none, fill=Thr!30}\addlegendentry{fails timing, $\mu = 5\%$}
\fill[Thr!10] (axis cs:1,0.4) rectangle (axis cs:5,23.6);
\fill[Thr!30] (axis cs:5,0.4) rectangle (axis cs:7,23.6);
\draw[black!60] (axis cs:0,0.4) -- (axis cs:0,23.6);

\draw[black!30] (axis cs:-7,19.5) -- (axis cs:7,19.5);
\draw[black!30] (axis cs:-7,15.5) -- (axis cs:7,15.5);
\draw[black!30] (axis cs:-7,11.5) -- (axis cs:7,11.5);
\draw[black!30] (axis cs:-7,7.5) -- (axis cs:7,7.5);
\draw[black!30] (axis cs:-7,2.5) -- (axis cs:7,2.5);
\addplot[only marks, mark=*, mark size=1.3pt, Etwo, fill opacity=0.6, draw opacity=0.8] coordinates {(-3.241,23.17) (-1.251,23.17) (-2.020,23.17) (-1.880,23.17) (-3.596,23.17) (-2.538,23.17) (-3.026,23.17) (-2.208,23.17) (-4.014,23.17) (2.044,23.17) (-0.266,22.17) (2.990,22.17) (4.853,22.17) (2.226,22.17) (0.345,22.17) (1.164,22.17) (6.426,22.17) (3.354,22.17) (4.035,22.17) (2.068,22.17) (-1.582,21.17) (-0.560,21.17) (-2.213,21.17) (-1.637,21.17) (-1.014,21.17) (-0.795,21.17) (-1.423,21.17) (-1.195,21.17) (-4.083,21.17) (-2.706,21.17) (4.012,20.17) (4.488,20.17) (5.244,20.17) (6.239,20.17) (-2.721,20.17) (2.314,20.17) (5.779,20.17) (2.738,20.17) (1.268,20.17) (0.508,20.17) (-1.420,19.17) (-2.181,19.17) (0.160,19.17) (-2.322,19.17) (-4.580,19.17) (-3.754,19.17) (-3.827,19.17) (-4.803,19.17) (-3.817,19.17) (-1.315,19.17) (-2.396,18.17) (2.377,18.17) (-2.516,18.17) (-3.435,18.17) (-4.371,18.17) (-3.798,18.17) (3.434,18.17) (-3.486,18.17) (0.814,18.17) (-3.155,18.17) (1.417,17.17) (0.163,17.17) (2.205,17.17) (1.289,17.17) (3.721,17.17) (1.968,17.17) (0.115,17.17) (2.117,17.17) (1.002,17.17) (0.489,17.17) (-1.135,16.17) (-1.214,16.17) (-1.041,16.17) (-0.420,16.17) (-2.635,16.17) (-1.433,16.17) (-0.454,16.17) (-2.467,16.17) (-1.765,16.17) (-1.619,16.17) (-1.491,15.17) (0.869,15.17) (0.944,15.17) (0.750,15.17) (0.835,15.17) (1.552,15.17) (0.899,15.17) (0.654,15.17) (-0.060,15.17) (-0.766,15.17) (-0.677,14.17) (-1.037,14.17) (-0.759,14.17) (-2.399,14.17) (-1.582,14.17) (-2.081,14.17) (-1.689,14.17) (-1.057,14.17) (-0.689,14.17) (-0.537,14.17) (0.734,13.17) (0.306,13.17) (0.887,13.17) (1.315,13.17) (1.007,13.17) (0.539,13.17) (0.081,13.17) (1.316,13.17) (-0.208,13.17) (1.001,13.17) (1.250,12.17) (0.186,12.17) (0.768,12.17) (0.781,12.17) (0.804,12.17) (2.001,12.17) (0.052,12.17) (0.456,12.17) (-1.125,12.17) (0.272,12.17) (-0.238,11.17) (0.106,11.17) (-0.216,11.17) (-0.087,11.17) (0.016,11.17) (0.010,11.17) (0.424,11.17) (-0.058,11.17) (0.088,11.17) (-0.917,11.17) (-0.797,10.17) (-1.030,10.17) (-0.903,10.17) (0.692,10.17) (-1.024,10.17) (0.463,10.17) (-1.198,10.17) (-0.414,10.17) (0.628,10.17) (-0.305,10.17) (0.357,9.17) (0.166,9.17) (0.678,9.17) (-0.460,9.17) (0.398,9.17) (0.979,9.17) (1.295,9.17) (0.180,9.17) (0.586,9.17) (0.076,9.17) (-0.632,8.17) (0.201,8.17) (-1.248,8.17) (0.690,8.17) (0.815,8.17) (0.177,8.17) (-1.363,8.17) (-0.089,8.17) (0.736,8.17) (4.455,8.17) (3.159,7.17) (-1.201,7.17) (1.965,7.17) (-2.208,7.17) (2.409,7.17) (-1.477,7.17) (-0.929,7.17) (-0.571,7.17) (-1.279,7.17) (-1.564,7.17) (-0.615,6.17) (0.630,6.17) (-0.319,6.17) (0.144,6.17) (-0.533,6.17) (0.100,6.17) (-0.608,6.17) (-0.983,6.17) (-0.441,6.17) (0.170,6.17) (-0.477,5.17) (0.289,5.17) (0.381,5.17) (0.854,5.17) (0.318,5.17) (0.103,5.17) (-0.082,5.17) (-0.484,5.17) (0.320,5.17) (0.743,5.17) (-1.712,4.17) (0.043,4.17) (-1.425,4.17) (-2.922,4.17) (-2.570,4.17) (-1.196,4.17) (-0.046,4.17) (-2.252,4.17) (-2.082,4.17) (-1.726,4.17) (-0.238,3.17) (-0.892,3.17) (-0.491,3.17) (-1.122,3.17) (0.247,3.17) (0.730,3.17) (0.206,3.17) (0.299,3.17) (1.645,3.17) (0.639,3.17)};
\addplot[only marks, mark=diamond*, mark size=1.6pt, Eone, fill opacity=0.6, draw opacity=0.8] coordinates {(0.129,22.83) (0.129,22.83) (0.129,22.83) (0.129,22.83) (0.129,22.83) (0.126,22.83) (0.126,22.83) (0.129,22.83) (0.126,22.83) (0.129,22.83) (1.696,21.83) (2.475,21.83) (1.624,21.83) (1.623,21.83) (1.735,21.83) (3.207,21.83) (0.827,21.83) (1.460,21.83) (2.569,21.83) (1.112,21.83) (0.000,18.83) (0.000,18.83) (0.000,18.83) (0.000,18.83) (0.000,18.83) (0.000,18.83) (0.000,18.83) (0.000,18.83) (0.000,18.83) (0.000,18.83) (-4.548,17.83) (0.857,17.83) (-2.989,17.83) (-3.692,17.83) (-4.703,17.83) (-3.532,17.83) (2.425,17.83) (-2.509,17.83) (-1.398,17.83) (-2.761,17.83) (0.000,14.83) (0.000,14.83) (0.000,14.83) (0.000,14.83) (0.000,14.83) (0.000,14.83) (0.000,14.83) (0.000,14.83) (0.000,14.83) (0.000,14.83) (-0.864,13.83) (-0.651,13.83) (-1.157,13.83) (0.089,13.83) (-1.412,13.83) (-0.887,13.83) (-0.269,13.83) (-1.143,13.83) (-1.154,13.83) (0.083,13.83) (-0.000,10.83) (-0.000,10.83) (-0.000,10.83) (-0.000,10.83) (-0.000,10.83) (0.035,10.83) (0.035,10.83) (-0.000,10.83) (0.035,10.83) (-0.000,10.83) (0.383,9.83) (0.117,9.83) (0.371,9.83) (0.048,9.83) (0.418,9.83) (0.751,9.83) (0.570,9.83) (0.832,9.83) (0.482,9.83) (0.617,9.83) (0.000,6.83) (0.000,6.83) (0.000,6.83) (0.000,6.83) (0.000,6.83) (0.000,6.83) (0.000,6.83) (0.000,6.83) (0.000,6.83) (0.000,6.83) (-0.519,5.83) (-0.339,5.83) (0.186,5.83) (-0.086,5.83) (1.475,5.83) (0.252,5.83) (0.608,5.83) (0.133,5.83) (-0.027,5.83) (-0.130,5.83) (0.000,1.83) (0.000,1.83) (0.000,1.83) (0.000,1.83) (0.000,1.83) (0.000,1.83) (0.000,1.83) (0.000,1.83) (0.000,1.83) (0.000,1.83) (0.153,0.83) (-1.275,0.83) (2.670,0.83) (3.717,0.83) (-4.113,0.83) (2.316,0.83) (-3.250,0.83) (-6.020,0.83) (-1.150,0.83) (3.502,0.83)};
\nextgroupplot[title={Routed wirelength}, xmin=-30, xmax=20, xlabel={Change from the reference run (\%)}]
\draw[black!60] (axis cs:0,0.4) -- (axis cs:0,23.6);
\draw[black!30] (axis cs:-30,19.5) -- (axis cs:20,19.5);
\draw[black!30] (axis cs:-30,15.5) -- (axis cs:20,15.5);
\draw[black!30] (axis cs:-30,11.5) -- (axis cs:20,11.5);
\draw[black!30] (axis cs:-30,7.5) -- (axis cs:20,7.5);
\draw[black!30] (axis cs:-30,2.5) -- (axis cs:20,2.5);
\addplot[only marks, mark=*, mark size=1.3pt, Etwo, fill opacity=0.6, draw opacity=0.8] coordinates {(-7.186,23.17) (1.624,23.17) (1.799,23.17) (-0.033,23.17) (-4.047,23.17) (0.550,23.17) (-2.931,23.17) (-4.671,23.17) (1.540,23.17) (3.097,23.17) (1.392,22.17) (3.704,22.17) (-1.065,22.17) (0.928,22.17) (1.834,22.17) (0.969,22.17) (-0.560,22.17) (1.351,22.17) (1.012,22.17) (3.055,22.17) (-0.837,21.17) (-1.037,21.17) (-1.023,21.17) (-0.093,21.17) (0.997,21.17) (0.480,21.17) (-1.347,21.17) (-0.894,21.17) (-0.705,21.17) (0.187,21.17) (-0.872,20.17) (-0.464,20.17) (-0.552,20.17) (-0.232,20.17) (-1.938,20.17) (0.287,20.17) (-1.255,20.17) (-0.709,20.17) (-0.055,20.17) (-1.721,20.17) (-26.696,19.17) (-19.323,19.17) (-9.470,19.17) (-16.741,19.17) (-23.423,19.17) (-27.890,19.17) (-22.179,19.17) (-26.287,19.17) (-18.778,19.17) (-20.286,19.17) (0.410,18.17) (-0.261,18.17) (1.531,18.17) (1.519,18.17) (1.497,18.17) (1.043,18.17) (0.804,18.17) (-1.873,18.17) (2.745,18.17) (2.807,18.17) (-0.251,17.17) (-0.397,17.17) (1.200,17.17) (1.406,17.17) (4.581,17.17) (6.564,17.17) (1.050,17.17) (2.851,17.17) (1.716,17.17) (2.099,17.17) (-0.652,16.17) (-3.329,16.17) (-1.871,16.17) (-4.190,16.17) (-2.539,16.17) (-2.613,16.17) (-1.485,16.17) (-2.263,16.17) (-2.125,16.17) (-1.152,16.17) (-8.766,15.17) (-5.597,15.17) (-5.655,15.17) (-10.820,15.17) (-0.642,15.17) (2.509,15.17) (-2.737,15.17) (-4.004,15.17) (-5.830,15.17) (-2.609,15.17) (1.540,14.17) (0.921,14.17) (1.162,14.17) (-0.125,14.17) (2.118,14.17) (0.926,14.17) (-0.195,14.17) (1.366,14.17) (0.728,14.17) (0.742,14.17) (0.392,13.17) (0.976,13.17) (1.876,13.17) (-0.331,13.17) (0.800,13.17) (1.010,13.17) (0.416,13.17) (-0.439,13.17) (-0.436,13.17) (0.282,13.17) (-2.280,12.17) (-1.373,12.17) (-1.613,12.17) (-0.063,12.17) (-1.363,12.17) (-1.897,12.17) (-3.092,12.17) (-2.125,12.17) (-1.832,12.17) (-0.889,12.17) (-1.425,11.17) (-1.943,11.17) (1.684,11.17) (-2.591,11.17) (0.259,11.17) (-3.238,11.17) (-2.720,11.17) (-0.907,11.17) (-1.036,11.17) (0.777,11.17) (-0.182,10.17) (-0.323,10.17) (-0.802,10.17) (-0.451,10.17) (-1.239,10.17) (-1.293,10.17) (-0.421,10.17) (0.525,10.17) (-0.397,10.17) (-0.958,10.17) (1.562,9.17) (1.189,9.17) (1.714,9.17) (0.905,9.17) (0.896,9.17) (1.000,9.17) (1.644,9.17) (1.234,9.17) (1.321,9.17) (1.127,9.17) (-0.484,8.17) (0.529,8.17) (0.949,8.17) (0.403,8.17) (0.149,8.17) (-0.710,8.17) (0.027,8.17) (0.327,8.17) (-0.741,8.17) (-0.065,8.17) (10.440,7.17) (-19.669,7.17) (-11.135,7.17) (-24.425,7.17) (18.439,7.17) (-25.833,7.17) (-19.312,7.17) (-21.290,7.17) (-16.889,7.17) (-22.466,7.17) (0.070,6.17) (0.410,6.17) (0.647,6.17) (0.421,6.17) (0.336,6.17) (0.162,6.17) (0.082,6.17) (0.178,6.17) (0.325,6.17) (0.132,6.17) (0.453,5.17) (-0.358,5.17) (1.071,5.17) (-0.250,5.17) (0.402,5.17) (-0.178,5.17) (0.177,5.17) (0.943,5.17) (0.213,5.17) (-0.110,5.17) (-1.023,4.17) (1.413,4.17) (-0.272,4.17) (-1.325,4.17) (-0.674,4.17) (0.053,4.17) (1.930,4.17) (-0.233,4.17) (-1.222,4.17) (-1.013,4.17) (0.105,3.17) (-0.525,3.17) (-0.255,3.17) (-0.192,3.17) (-0.209,3.17) (-0.160,3.17) (-0.250,3.17) (-0.599,3.17) (-0.106,3.17) (-0.516,3.17)};
\addplot[only marks, mark=diamond*, mark size=1.6pt, Eone, fill opacity=0.6, draw opacity=0.8] coordinates {(0.092,22.83) (0.092,22.83) (0.092,22.83) (0.092,22.83) (0.092,22.83) (0.008,22.83) (0.008,22.83) (0.092,22.83) (0.008,22.83) (0.092,22.83) (0.924,21.83) (0.966,21.83) (1.007,21.83) (0.940,21.83) (0.918,21.83) (0.715,21.83) (0.853,21.83) (0.909,21.83) (0.918,21.83) (0.933,21.83) (0.000,18.83) (0.000,18.83) (0.000,18.83) (0.000,18.83) (0.000,18.83) (0.000,18.83) (0.000,18.83) (0.000,18.83) (0.000,18.83) (0.000,18.83) (-0.908,17.83) (-0.696,17.83) (-1.544,17.83) (-1.025,17.83) (-3.136,17.83) (-1.688,17.83) (0.018,17.83) (-1.936,17.83) (0.571,17.83) (-1.088,17.83) (0.000,14.83) (0.000,14.83) (0.000,14.83) (0.000,14.83) (0.000,14.83) (0.000,14.83) (0.000,14.83) (0.000,14.83) (0.000,14.83) (0.000,14.83) (0.182,13.83) (0.510,13.83) (-1.876,13.83) (2.257,13.83) (-1.848,13.83) (0.379,13.83) (0.119,13.83) (-0.367,13.83) (-0.115,13.83) (0.173,13.83) (0.259,10.83) (0.259,10.83) (0.259,10.83) (0.259,10.83) (0.259,10.83) (0.518,10.83) (0.518,10.83) (0.259,10.83) (0.518,10.83) (0.259,10.83) (0.086,9.83) (-0.006,9.83) (0.102,9.83) (0.014,9.83) (0.030,9.83) (0.002,9.83) (0.024,9.83) (0.070,9.83) (0.050,9.83) (0.092,9.83) (0.000,6.83) (0.000,6.83) (0.000,6.83) (0.000,6.83) (0.000,6.83) (0.000,6.83) (0.000,6.83) (0.000,6.83) (0.000,6.83) (0.000,6.83) (0.398,5.83) (-0.032,5.83) (0.655,5.83) (0.124,5.83) (0.090,5.83) (0.171,5.83) (-0.005,5.83) (0.201,5.83) (0.062,5.83) (0.306,5.83) (0.000,1.83) (0.000,1.83) (0.000,1.83) (0.000,1.83) (0.000,1.83) (0.000,1.83) (0.000,1.83) (0.000,1.83) (0.000,1.83) (0.000,1.83) (-3.797,0.83) (-1.680,0.83) (-6.868,0.83) (-5.880,0.83) (-4.033,0.83) (-5.518,0.83) (-2.083,0.83) (-0.321,0.83) (-3.667,0.83) (-1.549,0.83)};
\end{groupplot}
\node[anchor=north] at ($(group c1r1.outer south)!0.5!(group c2r1.outer south)+(0,-0.05cm)$) {\pgfplotslegendfromname{distlegend}};
\end{tikzpicture}}
\caption{Change of each equivalent run of E2 from the reference run of its case (main runs): new seeds (circles, top of each row) and new signal names (diamonds, bottom). New module orders never change a metric and are not shown. Left: effective clock period; red area: timing fails at $P_r = (1+\mu)P_{\mathrm{ref}}$ with $\mu = 1\%$ (light) or 5\% (dark). Right: routed wirelength.}
\label{fig:e2runs}
\end{figure*}
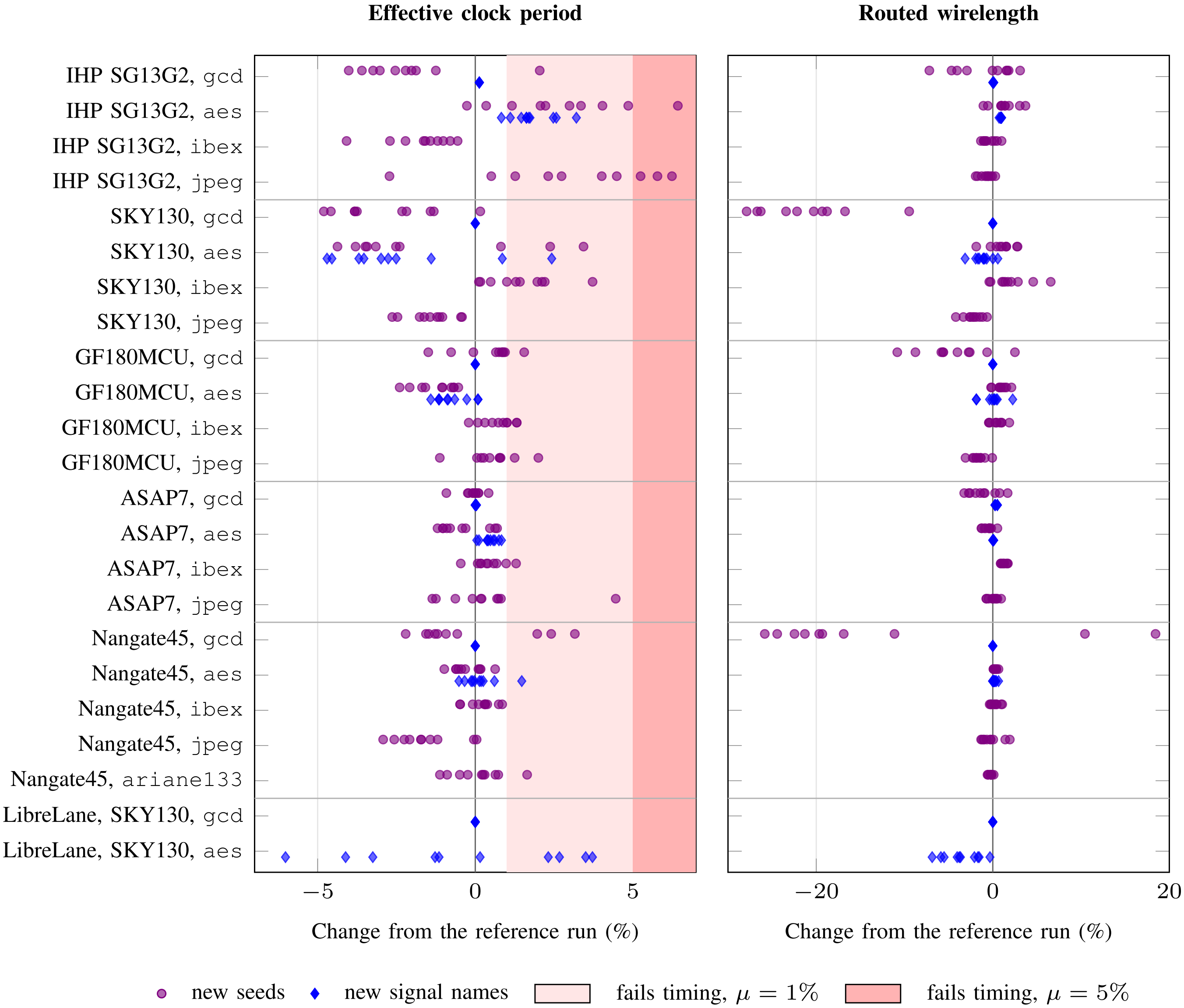

\textbf{Pass or fail.} Fig.~\ref{fig:e2runs} shows every equivalent run. Equivalent inputs also change the pass or fail result of timing at $\mu = 1\%$, when the reference run is close to the clock limit. For example, 8 of the 10 seeds of \texttt{aes} and of \texttt{jpeg} on IHP SG13G2, 7 of the 10 seeds of \texttt{ibex} on SKY130, and, with LibreLane, 4 of the 20 RTL variants of \texttt{aes} change the result. In only 8 of the 21 cases of ORFS, no equivalent run changes the result. With the larger margin $\mu = 5\%$, the changes almost disappear: only 1 of the 10 seeds of \texttt{aes} and 3 of the 10 seeds of \texttt{jpeg} on IHP SG13G2 change the result. So, a decision such as ``the design meets timing'' can depend on the seed or on the names in the code, when the margin is small.

\subsection{What a Comparison with a Baseline Shows}
\label{sec:res-paired}

We first ask how many pairs a comparison of a method with a baseline needs (Section~\ref{sec:method-verdicts}), and then we apply it to three real changes of the ORFS configuration.

\textbf{How many runs?} We simulate the comparison of Section~\ref{sec:method-verdicts} with a true effect $e$ of 0.5\%, 1\%, 2\%, or 5\% (Table~\ref{tab:runsneeded}). When the effect is larger than $T^{\mathrm{high}}$, 10 pairs are enough in 135 of 149 combinations; when it is not, no number of pairs gives a clear result. For the effective clock period with the noise of the seeds ($T$ from 1.0\% to 7.5\%), a true improvement of 1\% is clear in only 1 of the 21 cases of ORFS, 2\% in 8, and 5\% in 17. A detectable result is possible below the threshold, but only when the effect is about as large as the noise of a single pair: with at most 100 pairs, an improvement of 1\% is detectable in 9 of the 21 cases, 2\% in 15, and 5\% in all of them. So, more runs do not make an improvement smaller than the noise clear. They only show that a small effect exists, and only when it is not much smaller than the noise. The pairs for a detectable result are almost always 10 or more than 100, because the sign consistency depends on the size of the effect compared with the noise of one pair, and not on the number of pairs.
\begin{table*}[t]
\centering
\caption{Pairs of runs needed for a verdict on the effective clock period (power 0.8; main runs), when a method improves it by a true effect $e$: clear/detectable (Section~\ref{sec:method-verdicts}); 10 is the minimum. $T$: threshold of the type of noise (left: seeds; right: RTL variants). --: never clear, because $e \leq T^{\mathrm{high}}$. n.t.: not testable (all RTL variants give the same clock period). $>$100: not reached with 100 pairs.}
\label{tab:runsneeded}
\scriptsize
\setlength{\tabcolsep}{4pt}
\vspace{-4pt}\begin{tabular}{l rcccc rcccc}
\toprule
 & \multicolumn{5}{c}{Seeds} & \multicolumn{5}{c}{RTL variants} \\
\cmidrule(lr){2-6}\cmidrule(lr){7-11}
Case & $T$ (\%) & $e=0.5\%$ & $1\%$ & $2\%$ & $5\%$ & $T$ (\%) & $e=0.5\%$ & $1\%$ & $2\%$ & $5\%$ \\
\midrule
IHP SG13G2, \texttt{gcd} & 5.21 & --/$>$100 & --/$>$100 & --/$>$100 & --/10 & 0.13 & --/10 & --/10 & --/10 & --/10 \\
IHP SG13G2, \texttt{aes} & 5.48 & --/$>$100 & --/$>$100 & --/$>$100 & --/10 & 2.39 & --/$>$100 & --/100 & --/10 & --/10 \\
IHP SG13G2, \texttt{ibex} & 3.26 & --/$>$100 & --/$>$100 & --/11 & 10/10 &  &  &  &  &  \\
IHP SG13G2, \texttt{jpeg} & 7.50 & --/$>$100 & --/$>$100 & --/$>$100 & --/10 &  &  &  &  &  \\
\addlinespace[2pt]
SKY130, \texttt{gcd} & 4.77 & --/$>$100 & --/$>$100 & --/$>$100 & 19/10 & 0.00 & n.t. & n.t. & n.t. & n.t. \\
SKY130, \texttt{aes} & 7.03 & --/$>$100 & --/$>$100 & --/$>$100 & --/11 & 6.08 & --/$>$100 & --/$>$100 & --/$>$100 & --/10 \\
SKY130, \texttt{ibex} & 3.33 & --/$>$100 & --/$>$100 & --/10 & 10/10 &  &  &  &  &  \\
SKY130, \texttt{jpeg} & 2.23 & --/$>$100 & --/$>$100 & --/10 & 10/10 &  &  &  &  &  \\
\addlinespace[2pt]
GF180MCU, \texttt{gcd} & 2.38 & --/$>$100 & --/30 & --/10 & 10/10 & 0.00 & n.t. & n.t. & n.t. & n.t. \\
GF180MCU, \texttt{aes} & 1.82 & --/$>$100 & --/$>$100 & 17/10 & 10/10 & 1.34 & --/$>$100 & --/11 & 12/10 & 10/10 \\
GF180MCU, \texttt{ibex} & 1.31 & --/$>$100 & --/10 & 10/10 & 10/10 &  &  &  &  &  \\
GF180MCU, \texttt{jpeg} & 1.96 & --/$>$100 & --/100 & 35/10 & 10/10 &  &  &  &  &  \\
\addlinespace[2pt]
ASAP7, \texttt{gcd} & 0.98 & --/15 & 25/10 & 10/10 & 10/10 & 0.04 & --/10 & 10/10 & 10/10 & 10/10 \\
ASAP7, \texttt{aes} & 1.72 & --/$>$100 & --/90 & 10/10 & 10/10 & 0.73 & --/10 & --/10 & 10/10 & 10/10 \\
ASAP7, \texttt{ibex} & 1.25 & --/$>$100 & --/10 & 10/10 & 10/10 &  &  &  &  &  \\
ASAP7, \texttt{jpeg} & 4.72 & --/$>$100 & --/$>$100 & --/20 & 15/10 &  &  &  &  &  \\
\addlinespace[2pt]
NanGate45, \texttt{gcd} & 4.55 & --/$>$100 & --/$>$100 & --/$>$100 & 12/10 & 0.00 & n.t. & n.t. & n.t. & n.t. \\
NanGate45, \texttt{aes} & 1.20 & --/$>$100 & --/10 & 10/10 & 10/10 & 1.57 & --/$>$100 & --/10 & 10/10 & 10/10 \\
NanGate45, \texttt{ibex} & 1.22 & --/$>$100 & --/10 & 10/10 & 10/10 &  &  &  &  &  \\
NanGate45, \texttt{jpeg} & 2.79 & --/$>$100 & --/$>$100 & --/10 & 10/10 &  &  &  &  &  \\
NanGate45, \texttt{ariane133} & 2.00 & --/$>$100 & --/90 & --/10 & 10/10 &  &  &  &  &  \\
\addlinespace[2pt]
LibreLane, SKY130, \texttt{gcd} &  &  &  &  &  & 0.00 & n.t. & n.t. & n.t. & n.t. \\
LibreLane, SKY130, \texttt{aes} &  &  &  &  &  & 8.69 & --/$>$100 & --/$>$100 & --/$>$100 & --/15 \\
\bottomrule
\end{tabular}
\end{table*}

\textbf{A method against a baseline.} We test three real changes of the ORFS configuration (Table~\ref{tab:paired}): global placement without timing (\texttt{GPL\_TIMING\_DRIVEN=0}), global placement without the routability mode (\texttt{GPL\_ROUTABILITY\_DRIVEN=0}), and timing repair that stops earlier (\texttt{TNS\_END\_PERCENT=5}). We run each change on four cases, on the same 10 seeds and the same 10 RTL variants as the default configuration, and we compare the pairs as in Section~\ref{sec:method-verdicts}. Of the 69 verdicts on the primary metrics, 16 are clear, 12 detectable, 32 not detectable, and 9 not testable; across the 95\% interval of $T^{\mathrm{high}}$, the clear verdicts go from 13 to 20 and the detectable ones from 8 to 15. The results show four things. First, some changes are clear and large: without timing in global placement, the clock period of ASAP7 \texttt{aes} is 9.6\% worse, and area, power, and wirelength are about 7\% to 12\% worse, with both types of pairs. Second, some changes do nothing: the routability mode never starts in three of the four cases, so all the runs are identical to the default. Where it starts (SKY130 \texttt{aes}), turning it off saves 6\% to 8\% of area, power, and wirelength, but detailed routing takes up to 6 times longer. Third, a change can be detectable but not clear. Without timing in global placement, SKY130 \texttt{aes} has 4.7\% less area in all 13 seed pairs, but the threshold of the case is 5.9\%, so a single run of the method cannot show this gain. The same change also failed in 12 of 35 runs of this case (mostly congestion in global routing), and the default configuration never failed. Fourth, a single run can mislead. On SKY130 \texttt{gcd}, a single run of \texttt{GPL\_TIMING\_DRIVEN=0} shows 19.3\% less power and 27.3\% less wirelength, but the medians over the seed pairs are only 3.3\% and 2.5\%, and the wirelength change is not detectable. All the RTL variants give the same result here, so the RTL pairs are not testable; with $T^{\mathrm{design}} = 0$ alone, every metric would look clear. Also, on SKY130 \texttt{aes}, a single run of \texttt{TNS\_END\_PERCENT=5} shows a 1.5\% better clock period, but the median over the seed pairs is 2.0\% worse.
\begin{table*}[t]
\centering
\caption{Three changes of the ORFS configuration compared with the default one, on the same equivalent inputs (main runs; values in \%). For each metric: change of a single run, and median change over the seed pairs (10; 13 for \texttt{GPL\_TIMING\_DRIVEN=0} on SKY130 \texttt{aes}) and over the RTL pairs (10). Bold: clear; plain: detectable; gray, in parentheses: not detectable, with $T^{\mathrm{high}}$ of the case (Section~\ref{sec:method-verdicts}). n.t.: not testable (all RTL variants give the same result). --: not tested (12 of 35 runs failed). Positive values are worse.}
\label{tab:paired}
\scriptsize
\setlength{\tabcolsep}{3pt}
\vspace{-4pt}\begin{tabular}{ll rrr rrr rrr rrr}
\toprule
 & & \multicolumn{3}{c}{Eff.\ clock period} & \multicolumn{3}{c}{Area} & \multicolumn{3}{c}{Power} & \multicolumn{3}{c}{Wirelength} \\
\cmidrule(lr){3-5}\cmidrule(lr){6-8}\cmidrule(lr){9-11}\cmidrule(lr){12-14}
Change & Case & single & seed & RTL & single & seed & RTL & single & seed & RTL & single & seed & RTL \\
\midrule
\texttt{GPL\_TIMING\_DRIVEN=0} & SKY130, \texttt{gcd} & $-$3.8 & \textcolor{gray}{(+2.0)} & n.t. & $-$12.9 & $-$5.0 & n.t. & $-$19.3 & $-$3.3 & n.t. & $-$27.3 & \textcolor{gray}{($-$2.5)} & n.t. \\
 & SKY130, \texttt{aes} & +0.3 & \textcolor{gray}{(+3.9)} & -- & $-$6.6 & $-$4.7 & -- & $-$4.0 & $-$3.4 & -- & +7.5 & \textbf{+7.1} & -- \\
 & NanGate45, \texttt{aes} & +2.0 & \textbf{+3.6} & \textbf{+2.8} & +0.6 & \textbf{$-$1.3} & \textcolor{gray}{($-$0.9)} & +1.0 & \textbf{$-$1.0} & \textcolor{gray}{($-$0.7)} & +1.6 & +0.5 & \textbf{+1.1} \\
 & ASAP7, \texttt{aes} & +8.0 & \textbf{+9.6} & \textbf{+8.6} & +11.2 & \textbf{+12.3} & \textbf{+11.1} & +10.1 & \textbf{+11.0} & \textbf{+9.9} & +6.6 & \textbf{+7.1} & \textbf{+6.6} \\
\addlinespace[3pt]
\texttt{GPL\_ROUTABILITY\_DRIVEN=0} & SKY130, \texttt{gcd} & \multicolumn{12}{c}{no change in any run} \\
 & SKY130, \texttt{aes} & +2.2 & \textcolor{gray}{(+2.1)} & \textcolor{gray}{(+0.7)} & $-$4.3 & \textbf{$-$5.9} & $-$4.7 & $-$5.8 & \textbf{$-$7.3} & \textbf{$-$6.4} & $-$7.6 & \textbf{$-$7.8} & \textbf{$-$7.5} \\
 & NanGate45, \texttt{aes} & \multicolumn{12}{c}{no change in any run} \\
 & ASAP7, \texttt{aes} & \multicolumn{12}{c}{no change in any run} \\
\addlinespace[3pt]
\texttt{TNS\_END\_PERCENT=5} & SKY130, \texttt{gcd} & $-$4.5 & \textcolor{gray}{(+1.0)} & n.t. & $-$12.7 & $-$6.3 & n.t. & $-$19.2 & $-$5.8 & n.t. & $-$32.2 & $-$14.3 & n.t. \\
 & SKY130, \texttt{aes} & $-$1.5 & +2.0 & \textcolor{gray}{(+1.8)} & $-$0.6 & $-$2.3 & \textcolor{gray}{($-$0.8)} & +0.3 & $-$3.0 & \textcolor{gray}{($-$0.2)} & +0.7 & \textcolor{gray}{($-$0.7)} & +1.5 \\
 & NanGate45, \texttt{aes} & +0.2 & \textcolor{gray}{(+1.2)} & \textcolor{gray}{(+0.6)} & +0.1 & \textcolor{gray}{(+0.1)} & \textcolor{gray}{(+0.3)} & +0.2 & \textcolor{gray}{($-$0.2)} & \textcolor{gray}{(+0.1)} & +0.0 & \textcolor{gray}{(+0.0)} & \textcolor{gray}{(+0.0)} \\
 & ASAP7, \texttt{aes} & +0.7 & +1.0 & \textcolor{gray}{($-$0.1)} & $-$1.7 & \textbf{$-$1.0} & \textbf{$-$1.8} & $-$1.8 & $-$0.8 & \textbf{$-$1.8} & $-$1.0 & \textcolor{gray}{($-$0.2)} & $-$1.1 \\
\bottomrule
\end{tabular}
\end{table*}

\subsection{The Null Tuner and Published Results}
\label{sec:res-nulltuner}

In our main runs, the null tuner finds an apparent improvement in almost every case (Table~\ref{tab:noise}). With 10 equivalent runs, the best run has a clock period between 0.5\% and 2.5\% better than the median in most cases of \texttt{aes}, \texttt{ibex}, and \texttt{jpeg}. The largest value is 5.1\% for the clock period, with the RTL variants of \texttt{aes} in LibreLane. So, a method that keeps the best of 10 runs can report an improvement of 1\% to 5\% even if it does nothing.

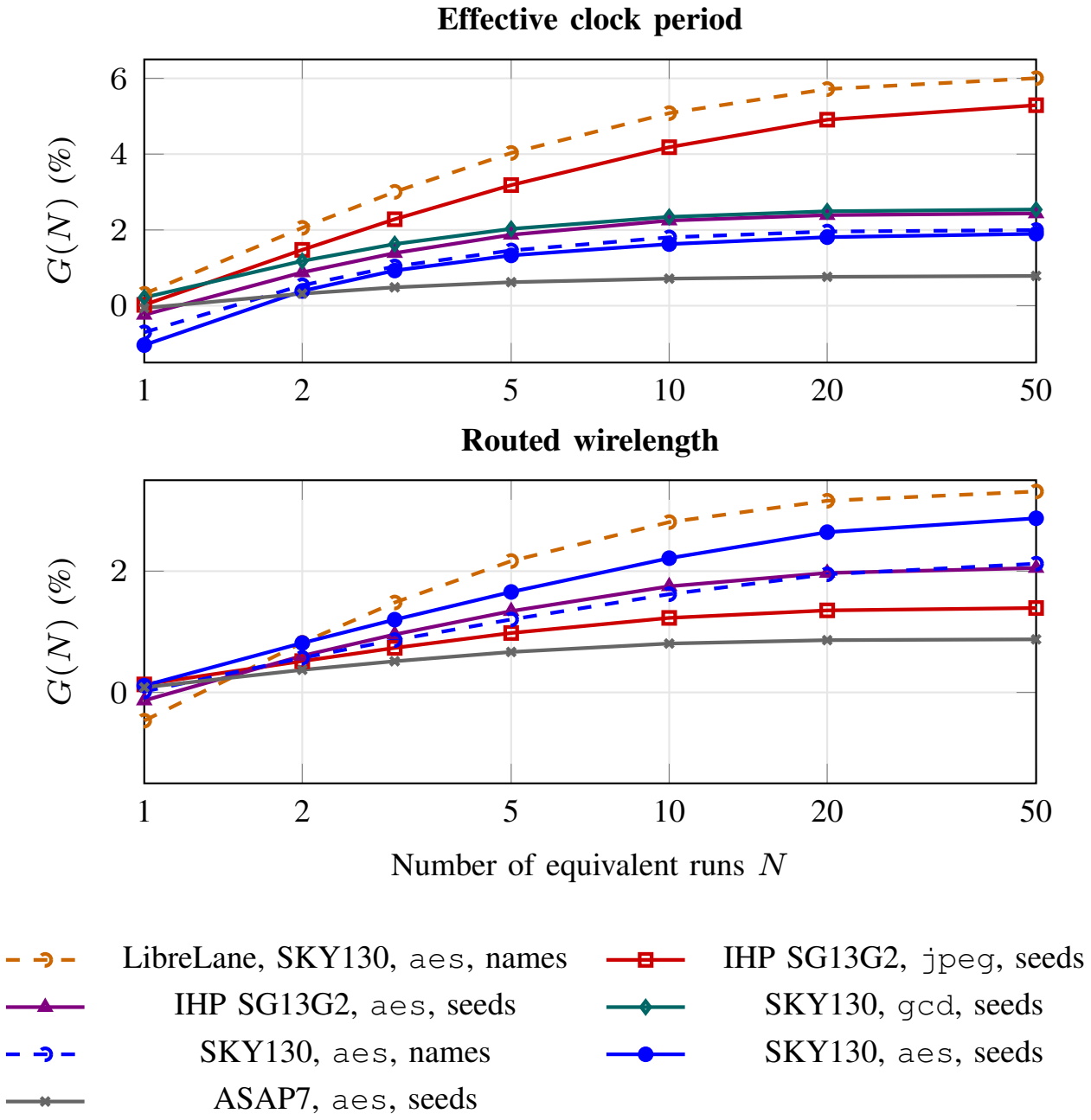
\begin{figure}[t]
\centering
\begin{tikzpicture}
\begin{groupplot}[
  group style={group size=1 by 2, vertical sep=0.9cm},
  width=8.4cm, height=3.9cm,
  xmode=log, log basis x=10, xmin=1, xmax=50,
  xtick={1,2,5,10,20,50}, xticklabels={1,2,5,10,20,50},
  ymin=-1.5,
  grid=major, grid style={black!10},
  tick label style={font=\scriptsize}, label style={font=\scriptsize},
  title style={font=\scriptsize\bfseries, yshift=-1ex},
  every axis plot/.append style={thick, mark size=1.3pt},
  clip=true,
]
\nextgroupplot[ylabel={$G(N)$ (\%)}, title={Effective clock period}, ymax=6.5,
  legend to name=gnlegend, legend columns=2,
  legend style={font=\scriptsize, draw=none, column sep=6pt}]
\addplot[Small!80!black, dashed, mark=o] table[x=N, y=llSkyAesRename] {figures/data/E2-gN-clk.dat};
\addlegendentry{LibreLane, SKY130, \texttt{aes}, names}
\addplot[Thr!80!black, mark=square] table[x=N, y=ihpJpegSeed] {figures/data/E2-gN-clk.dat};
\addlegendentry{IHP SG13G2, \texttt{jpeg}, seeds}
\addplot[Etwo, mark=triangle] table[x=N, y=ihpAesSeed] {figures/data/E2-gN-clk.dat};
\addlegendentry{IHP SG13G2, \texttt{aes}, seeds}
\addplot[Meas!80!black, mark=diamond] table[x=N, y=skyGcdSeed] {figures/data/E2-gN-clk.dat};
\addlegendentry{SKY130, \texttt{gcd}, seeds}
\addplot[Eone, dashed, mark=o] table[x=N, y=skyAesRename] {figures/data/E2-gN-clk.dat};
\addlegendentry{SKY130, \texttt{aes}, names}
\addplot[Eone, mark=*] table[x=N, y=skyAesSeed] {figures/data/E2-gN-clk.dat};
\addlegendentry{SKY130, \texttt{aes}, seeds}
\addplot[Flow!60, mark=x] table[x=N, y=asapAesSeed] {figures/data/E2-gN-clk.dat};
\addlegendentry{ASAP7, \texttt{aes}, seeds}

\nextgroupplot[ylabel={$G(N)$ (\%)}, xlabel={Number of equivalent runs $N$},
  title={Routed wirelength}, ymax=3.5]
\addplot[Small!80!black, dashed, mark=o] table[x=N, y=llSkyAesRename] {figures/data/E2-gN-wl.dat};
\addplot[Thr!80!black, mark=square] table[x=N, y=ihpJpegSeed] {figures/data/E2-gN-wl.dat};
\addplot[Etwo, mark=triangle] table[x=N, y=ihpAesSeed] {figures/data/E2-gN-wl.dat};
\addplot[Eone, dashed, mark=o] table[x=N, y=skyAesRename] {figures/data/E2-gN-wl.dat};
\addplot[Eone, mark=*] table[x=N, y=skyAesSeed] {figures/data/E2-gN-wl.dat};
\addplot[Flow!60, mark=x] table[x=N, y=asapAesSeed] {figures/data/E2-gN-wl.dat};
\end{groupplot}
\node[anchor=north] at ($(group c1r2.outer south)+(0,-0.1cm)$) {\pgfplotslegendfromname{gnlegend}};
\end{tikzpicture}
\caption{Apparent improvement $G(N)$ of the null tuner, the best of $N$ equivalent runs over the median (main runs), for the effective clock period (top) and the routed wirelength (bottom). Solid: seeds; dashed: new signal names. From $N = 50$ on, the curves are flat and likely too small, because each pool has 11 runs. Not shown: wirelength of \texttt{gcd} on SKY130 (seeds), 8.7\% at $N = 10$.}
\label{fig:nulltuner}
\end{figure}

The apparent improvement grows quickly with $N$ and then stops growing (Fig.~\ref{fig:nulltuner}). For the clock period with the RTL variants of \texttt{aes} in LibreLane, $G$ is 0.3\% for $N = 1$, 4.0\% for $N = 5$, 5.1\% for $N = 10$, and 6.0\% for $N = 100$. The pools of 41 runs confirm the values for $N = 10$: in 7 of the 9 combinations, $G(10)$ from 41 runs is inside the bootstrap interval of the pool of 11 runs.

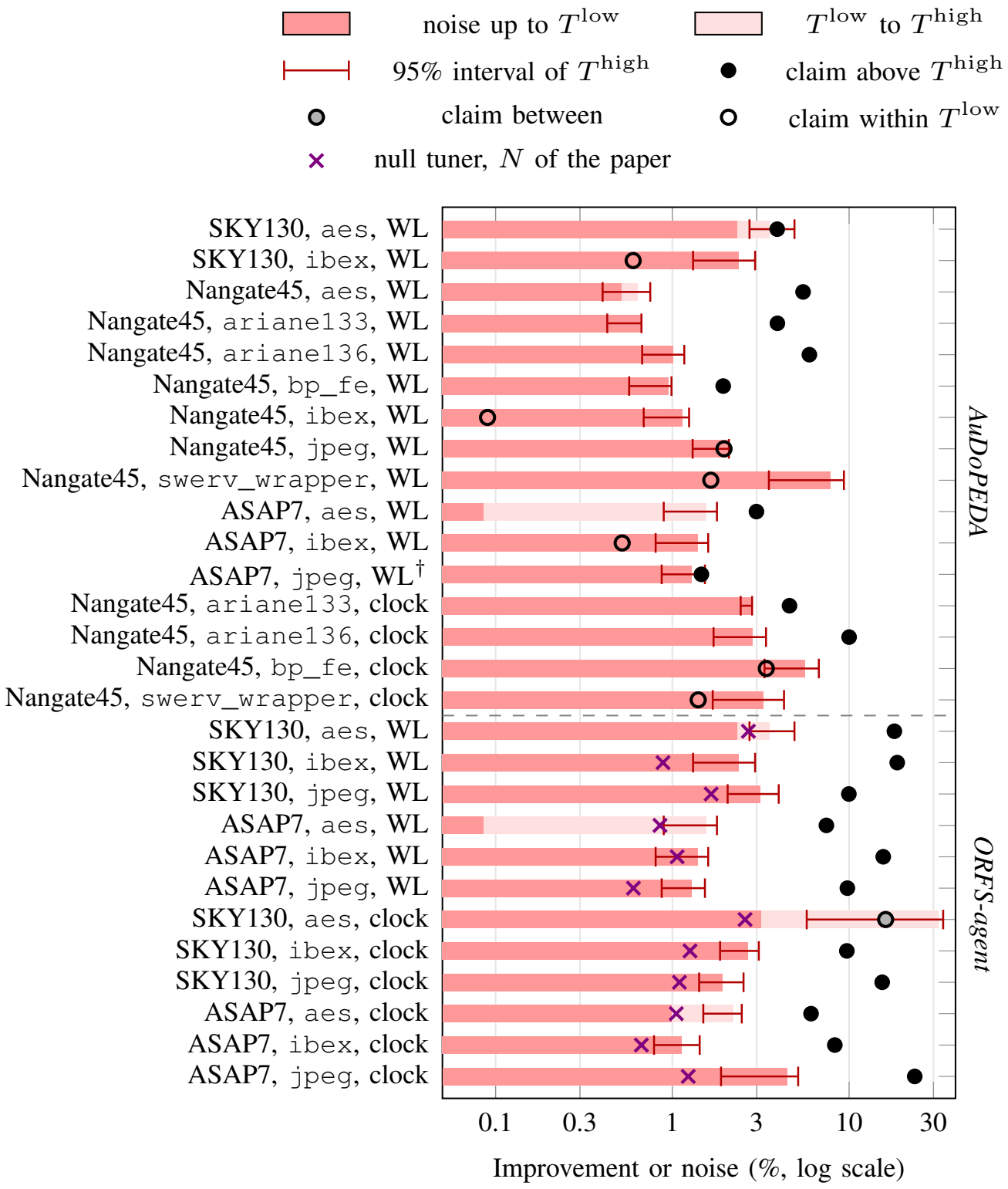
\begin{figure}[t]
\centering
\resizebox{\columnwidth}{!}{\begin{tikzpicture}
\begin{axis}[
  width=6.2cm, height=9.6cm,
  xmode=log, xmin=0.05, xmax=40,
  xtick={0.1,0.3,1,3,10,30}, xticklabels={0.1,0.3,1,3,10,30},
  xlabel={Improvement or noise (\%, log scale)},
  ymin=0.3, ymax=28.7,
  ytick={28,27,26,25,24,23,22,21,20,19,18,17,16,15,14,13,12,11,10,9,8,7,6,5,4,3,2,1}, yticklabels={{SKY130, \texttt{aes}, WL},{SKY130, \texttt{ibex}, WL},{Nangate45, \texttt{aes}, WL},{Nangate45, \texttt{ariane133}, WL},{Nangate45, \texttt{ariane136}, WL},{Nangate45, \texttt{bp\_fe}, WL},{Nangate45, \texttt{ibex}, WL},{Nangate45, \texttt{jpeg}, WL},{Nangate45, \texttt{swerv\_wrapper}, WL},{ASAP7, \texttt{aes}, WL},{ASAP7, \texttt{ibex}, WL},{ASAP7, \texttt{jpeg}, WL$^{\dagger}$},{Nangate45, \texttt{ariane133}, clock},{Nangate45, \texttt{ariane136}, clock},{Nangate45, \texttt{bp\_fe}, clock},{Nangate45, \texttt{swerv\_wrapper}, clock},{SKY130, \texttt{aes}, WL},{SKY130, \texttt{ibex}, WL},{SKY130, \texttt{jpeg}, WL},{ASAP7, \texttt{aes}, WL},{ASAP7, \texttt{ibex}, WL},{ASAP7, \texttt{jpeg}, WL},{SKY130, \texttt{aes}, clock},{SKY130, \texttt{ibex}, clock},{SKY130, \texttt{jpeg}, clock},{ASAP7, \texttt{aes}, clock},{ASAP7, \texttt{ibex}, clock},{ASAP7, \texttt{jpeg}, clock}},
  tick label style={font=\scriptsize}, label style={font=\scriptsize},
  xmajorgrids, grid style={black!10},
  clip=false,
  legend style={font=\scriptsize, draw=none, at={(0.4,1.02)}, anchor=south, legend columns=2, column sep=4pt},
]
\addlegendimage{area legend, draw=none, fill=Thr!40}\addlegendentry{noise up to $T^{\mathrm{low}}$}
\addlegendimage{area legend, draw=none, fill=Thr!12}\addlegendentry{$T^{\mathrm{low}}$ to $T^{\mathrm{high}}$}
\fill[Thr!40] (axis cs:0.05,27.72) rectangle (axis cs:2.3388,28.28);
\fill[Thr!12] (axis cs:2.3388,27.72) rectangle (axis cs:3.5494,28.28);
\fill[Thr!40] (axis cs:0.05,26.72) rectangle (axis cs:2.3832,27.28);
\fill[Thr!40] (axis cs:0.05,25.72) rectangle (axis cs:0.5154,26.28);
\fill[Thr!12] (axis cs:0.5154,25.72) rectangle (axis cs:0.6347,26.28);
\fill[Thr!40] (axis cs:0.05,24.72) rectangle (axis cs:0.6641,25.28);
\fill[Thr!40] (axis cs:0.05,23.72) rectangle (axis cs:1.0061,24.28);
\fill[Thr!40] (axis cs:0.05,22.72) rectangle (axis cs:0.9510,23.28);
\fill[Thr!40] (axis cs:0.05,21.72) rectangle (axis cs:1.1394,22.28);
\fill[Thr!40] (axis cs:0.05,20.72) rectangle (axis cs:2.0723,21.28);
\fill[Thr!40] (axis cs:0.05,19.72) rectangle (axis cs:7.8481,20.28);
\fill[Thr!40] (axis cs:0.05,18.72) rectangle (axis cs:0.0855,19.28);
\fill[Thr!12] (axis cs:0.0855,18.72) rectangle (axis cs:1.5472,19.28);
\fill[Thr!40] (axis cs:0.05,17.72) rectangle (axis cs:1.4001,18.28);
\fill[Thr!40] (axis cs:0.05,16.72) rectangle (axis cs:1.2856,17.28);
\fill[Thr!40] (axis cs:0.05,15.72) rectangle (axis cs:2.8429,16.28);
\fill[Thr!40] (axis cs:0.05,14.72) rectangle (axis cs:2.8318,15.28);
\fill[Thr!40] (axis cs:0.05,13.72) rectangle (axis cs:5.6564,14.28);
\fill[Thr!40] (axis cs:0.05,12.72) rectangle (axis cs:3.2602,13.28);
\fill[Thr!40] (axis cs:0.05,11.72) rectangle (axis cs:2.3388,12.28);
\fill[Thr!12] (axis cs:2.3388,11.72) rectangle (axis cs:3.5494,12.28);
\fill[Thr!40] (axis cs:0.05,10.72) rectangle (axis cs:2.3832,11.28);
\fill[Thr!40] (axis cs:0.05,9.72) rectangle (axis cs:3.1373,10.28);
\fill[Thr!40] (axis cs:0.05,8.72) rectangle (axis cs:0.0855,9.28);
\fill[Thr!12] (axis cs:0.0855,8.72) rectangle (axis cs:1.5472,9.28);
\fill[Thr!40] (axis cs:0.05,7.72) rectangle (axis cs:1.4001,8.28);
\fill[Thr!40] (axis cs:0.05,6.72) rectangle (axis cs:1.2856,7.28);
\fill[Thr!40] (axis cs:0.05,5.72) rectangle (axis cs:3.1718,6.28);
\fill[Thr!12] (axis cs:3.1718,5.72) rectangle (axis cs:31.9184,6.28);
\fill[Thr!40] (axis cs:0.05,4.72) rectangle (axis cs:2.6750,5.28);
\fill[Thr!40] (axis cs:0.05,3.72) rectangle (axis cs:1.9151,4.28);
\fill[Thr!40] (axis cs:0.05,2.72) rectangle (axis cs:0.9879,3.28);
\fill[Thr!12] (axis cs:0.9879,2.72) rectangle (axis cs:2.2027,3.28);
\fill[Thr!40] (axis cs:0.05,1.72) rectangle (axis cs:1.1290,2.28);
\fill[Thr!40] (axis cs:0.05,0.72) rectangle (axis cs:4.4600,1.28);
\draw[Thr!70!black, line width=0.5pt, |-|] (axis cs:2.6974,28) -- (axis cs:4.9719,28);
\draw[Thr!70!black, line width=0.5pt, |-|] (axis cs:1.2933,27) -- (axis cs:2.9768,27);
\draw[Thr!70!black, line width=0.5pt, |-|] (axis cs:0.3980,26) -- (axis cs:0.7595,26);
\draw[Thr!70!black, line width=0.5pt, |-|] (axis cs:0.4227,25) -- (axis cs:0.6772,25);
\draw[Thr!70!black, line width=0.5pt, |-|] (axis cs:0.6661,24) -- (axis cs:1.1827,24);
\draw[Thr!70!black, line width=0.5pt, |-|] (axis cs:0.5625,23) -- (axis cs:1.0013,23);
\draw[Thr!70!black, line width=0.5pt, |-|] (axis cs:0.6797,22) -- (axis cs:1.2593,22);
\draw[Thr!70!black, line width=0.5pt, |-|] (axis cs:1.2860,21) -- (axis cs:2.1161,21);
\draw[Thr!70!black, line width=0.5pt, |-|] (axis cs:3.4725,20) -- (axis cs:9.4661,20);
\draw[Thr!70!black, line width=0.5pt, |-|] (axis cs:0.8822,19) -- (axis cs:1.8105,19);
\draw[Thr!70!black, line width=0.5pt, |-|] (axis cs:0.7939,18) -- (axis cs:1.6153,18);
\draw[Thr!70!black, line width=0.5pt, |-|] (axis cs:0.8591,17) -- (axis cs:1.5478,17);
\draw[Thr!70!black, line width=0.5pt, |-|] (axis cs:2.4046,16) -- (axis cs:2.8625,16);
\draw[Thr!70!black, line width=0.5pt, |-|] (axis cs:1.6888,15) -- (axis cs:3.4314,15);
\draw[Thr!70!black, line width=0.5pt, |-|] (axis cs:3.2786,14) -- (axis cs:6.8297,14);
\draw[Thr!70!black, line width=0.5pt, |-|] (axis cs:1.6705,13) -- (axis cs:4.3378,13);
\draw[Thr!70!black, line width=0.5pt, |-|] (axis cs:2.6974,12) -- (axis cs:4.9719,12);
\draw[Thr!70!black, line width=0.5pt, |-|] (axis cs:1.2933,11) -- (axis cs:2.9768,11);
\draw[Thr!70!black, line width=0.5pt, |-|] (axis cs:2.0285,10) -- (axis cs:4.0485,10);
\draw[Thr!70!black, line width=0.5pt, |-|] (axis cs:0.8822,9) -- (axis cs:1.8105,9);
\draw[Thr!70!black, line width=0.5pt, |-|] (axis cs:0.7939,8) -- (axis cs:1.6153,8);
\draw[Thr!70!black, line width=0.5pt, |-|] (axis cs:0.8591,7) -- (axis cs:1.5478,7);
\draw[Thr!70!black, line width=0.5pt, |-|] (axis cs:5.6854,6) -- (axis cs:34.5004,6);
\draw[Thr!70!black, line width=0.5pt, |-|] (axis cs:1.8383,5) -- (axis cs:3.1243,5);
\draw[Thr!70!black, line width=0.5pt, |-|] (axis cs:1.3998,4) -- (axis cs:2.5600,4);
\draw[Thr!70!black, line width=0.5pt, |-|] (axis cs:1.4775,3) -- (axis cs:2.5016,3);
\draw[Thr!70!black, line width=0.5pt, |-|] (axis cs:0.7778,2) -- (axis cs:1.4454,2);
\draw[Thr!70!black, line width=0.5pt, |-|] (axis cs:1.8613,1) -- (axis cs:5.2161,1);
\addlegendimage{Thr!70!black, line width=0.5pt, |-|}\addlegendentry{95\% interval of $T^{\mathrm{high}}$}
\addplot[only marks, mark=*, mark size=1.8pt, Flow] coordinates {(3.9200,28) (5.4900,26) (3.9300,25) (5.9600,24) (1.9400,23) (2.9900,19) (1.4600,17) (4.6000,16) (10.0000,15) (18.0400,12) (18.7200,11) (9.9700,10) (7.4400,9) (15.6000,8) (9.7800,7) (9.7100,5) (15.3900,4) (6.0900,3) (8.3000,2) (23.5200,1)};
\addlegendentry{claim above $T^{\mathrm{high}}$}
\addplot[only marks, mark=*, mark size=1.8pt, Flow, thick, mark options={fill=Flow!30}] coordinates {(16.1000,6)};
\addlegendentry{claim between}
\addplot[only marks, mark=o, mark size=1.8pt, Flow, thick] coordinates {(0.6000,27) (0.0900,22) (1.9600,21) (1.6500,20) (0.5200,18) (3.4000,14) (1.4000,13)};
\addlegendentry{claim within $T^{\mathrm{low}}$}
\addplot[only marks, mark=x, mark size=2.4pt, Etwo, thick] coordinates {(2.6932,12) (0.8853,11) (1.6575,10) (0.8511,9) (1.0643,8) (0.6020,7) (2.5784,6) (1.2589,5) (1.0964,4) (1.0524,3) (0.6677,2) (1.2299,1)};
\addlegendentry{null tuner, $N$ of the paper}
\draw[black!50, dashed] (axis cs:0.05,12.5) -- (axis cs:40,12.5);
\node[rotate=-90, anchor=south, font=\scriptsize\itshape] at (axis cs:40,20.25) {AuDoPEDA};
\node[rotate=-90, anchor=south, font=\scriptsize\itshape] at (axis cs:40,6.50) {ORFS-agent};
\end{axis}
\end{tikzpicture}}
\caption{Published improvements of AuDoPEDA and ORFS-agent compared with the noise of the same case (normal mode of global routing, 11 runs; log scale). Dots: improvement; bars: noise up to $T^{\mathrm{low}}$ (dark) and up to $T^{\mathrm{high}}$ (light); crosses: null tuner of ORFS-agent with the number of runs of the paper (about 15{,}000; 7{,}200 for \texttt{jpeg}); red bar: 95\% bootstrap interval of $T^{\mathrm{high}}$ from the 11 runs, likely too narrow (Section~\ref{sec:res-fragile}). Filled dot: larger than $T^{\mathrm{high}}$; gray dot: between the two thresholds; open dot: inside the noise. $^{\dagger}$The group changes with 41 runs. The clock results of AuDoPEDA use the clock targets of the paper.}
\label{fig:claims}
\end{figure}

\textbf{Published results.} We collected 28 results reported by ORFS-agent~\cite{ghose2025orfsagent} and AuDoPEDA~\cite{ghose2026audopeda}: 26 improvements and two increases of the wirelength. We checked all the values against the papers. For the four results of AuDoPEDA on the clock period, we run at the clock target of the paper (Fig.~\ref{fig:claims}). The baselines of ORFS-agent are default runs of ORFS, while the wirelength results of AuDoPEDA use their own floorplan settings (Table~1 of~\cite{ghose2026audopeda}). We use the default configurations and the thresholds of the normal mode of global routing, which differ from the ones of Table~\ref{tab:noise}. With the groups of Section~\ref{sec:method-nulltuner}, 7 results are not larger than $T^{\mathrm{low}}$, 1 is between the two thresholds, and 20 are larger than $T^{\mathrm{high}}$; across the 95\% interval of the thresholds, the groups have 5 to 8, 0 to 2, and 18 to 23 results, and 5 results change group. For the wirelength, the groups have 5, 0, and 13 results; for the effective clock period, 2, 1, and 7.

The 7 results within the noise all come from AuDoPEDA. Five are changes of the wirelength, from $-1.96\%$ to $+0.52\%$ (for \texttt{ibex} on ASAP7, the wirelength grows from 80{,}402 to 80{,}823, so this result is not an improvement), and two are changes of the clock period on NanGate45 ($-3.4\%$ for \texttt{bp\_fe} and $-1.4\%$ for \texttt{swerv\_wrapper}). Their thresholds go from 1.14\% (\texttt{ibex} on NanGate45) to 7.85\% (\texttt{swerv\_wrapper}), and for these cases, more than 5\% of the pairs of runs with different seeds differ by more than the reported change. The other results of AuDoPEDA are larger than both thresholds, for example $-10.0\%$ for the clock period of \texttt{ariane136} ($2.83\%$), $-4.6\%$ for the one of \texttt{ariane133} ($2.84\%$, 95\% interval $[2.40\%, 2.86\%]$) and $-5.49\%$ for the wirelength of \texttt{aes} on NanGate45 ($0.63\%$). The increase of $+1.94\%$ of the wirelength of \texttt{bp\_fe} is also larger than its threshold ($0.95\%$), so it is a real loss.

Of the 12 improvements of ORFS-agent (6\% to 24\%, with the Sonnet 3.5 backend, which gives the averages of 13.3\% and 13.2\% that the paper reports), 11 are larger than $T^{\mathrm{high}}$, by at least 2.7 times. With Sonnet 4.6, the default backend of the last version of the paper, the improvements are even larger. The improvement of 16.1\% of the clock period of \texttt{aes} on SKY130 is between the two thresholds, because of the rare seed of Section~\ref{sec:res-fragile}, which makes its threshold large. With 41 runs, the threshold of this case goes from 31.9\% to 22.8\%, but the improvement is still between the two thresholds. ORFS-agent keeps the best of 600 iterations of 25 parallel runs (about 15{,}000 runs; 7{,}200 for \texttt{jpeg}). Our null tuner is flat from $N = 50$ and gives only 0.6\% to 2.7\% for the same cases and metrics in the normal mode; with pools of 11 runs, this value is likely too small, but the improvements of ORFS-agent are several times larger than the null tuner.

We check the four results closest to their threshold with pools of 41 runs, and two of them need a comment. The improvement of $-1.46\%$ of the wirelength of \texttt{jpeg} on ASAP7 is just above the threshold of 11 runs ($1.29\%$), but inside the noise with 41 runs ($1.55\%$, 95\% interval $[1.24\%, 1.84\%]$), in both modes. The improvement of $-3.92\%$ of \texttt{aes} on SKY130 stays above the threshold with 41 runs in the normal mode ($3.71\%$), but the upper end of its 95\% interval ($4.26\%$) is larger than the improvement. So, with 41 runs, the groups are 8, 1, and 19. With fixed seeds, the groups are similar (4, 0, and 18 of 22 results).

These groups do not show that a result comes from noise: they show that our comparison cannot separate it from noise. The comparison also depends on the version of the flow and on its configuration. To check this, we ran the default flow of \texttt{aes} on SKY130 at the version of ORFS of each paper (Section~\ref{sec:setup-equiv}). At the version of ORFS-agent, the run gives exactly the published baseline (4.72~ns and 589{,}825). At the version of AuDoPEDA, the default flow gives a routed wirelength of 780{,}092, but with the floorplan settings of the paper it gives exactly the published baseline (659{,}778). So, both baselines are reproducible, and the configuration matters more than the version: our comparison is close for ORFS-agent, but less close for the wirelength results of AuDoPEDA. Overall, the noise does not explain the large improvements, but improvements of 1\% to 3\% on a single run, as several of AuDoPEDA, cannot be separated from the effect of a new seed. Section~\ref{sec:res-limits} discusses the limits of this comparison.

\subsection{Limits of the Study}
\label{sec:res-limits}

Five limits apply to our results. First, thresholds from 11 runs are uncertain estimates of the tail of the noise, and they are often too small: with 41 runs, they are larger in most cases, by up to 2.6 times, and rare events, such as a seed that breaks the flow, appear only in large pools (Section~\ref{sec:res-fragile}). So, the groups of the published results and the verdicts of the comparisons can change with more runs, in both directions. Second, our main runs of ORFS use the randomized mode of the global router, which makes the noise of new signal names larger (Section~\ref{sec:res-fragile}); we compare the published results with the normal mode. Third, our designs are small or medium, and the only larger case, \texttt{ariane133}, has fewer runs. The noise of large designs can be different. Fourth, we test the hidden factors of L1 to L4 on 3 to 10 cases, and the CPU architecture only with LibreLane, on two cases; the Mac also differs from the server in the operating system. So, our result on hidden factors holds for these configurations, and it may not extend to other machines. Fifth, we compare published improvements with the noise of our versions and default configurations of the flows, and we do not repeat the methods of the papers; the wirelength results of AuDoPEDA use other floorplan settings. Runs of the methods themselves, at their versions and settings, would make this comparison stronger.

\section{Recommendations}
\label{sec:recommendations}

Most of our recommendations are about the evaluation of methods (E2); a few are about reproducibility (E1).

\textbf{For the authors of papers.}
\begin{itemize}
  \item \emph{Do not use a single run as the baseline.} Run the baseline with equivalent inputs: new seeds and new signal names, at least 10 runs of each type, plus the reference run. Use larger pools when possible, because a threshold from 11 runs is uncertain and often too small. Report the noise threshold of each metric with its interval, and the number of runs. The seeds alone are not enough, because in some cases new signal names move the result more than new seeds (Section~\ref{sec:res-fragile}).
  \item \emph{Compare each improvement with the noise.} Call an improvement clear only when it is larger than the larger of the two thresholds. A smaller improvement can still be real, but only a paired comparison can show it, and more runs do not make it clear (Section~\ref{sec:res-paired}).
  \item \emph{Compare a tuner with the null tuner.} A method that chooses the best of $N$ runs must be better than the expected best of $N$ equivalent runs. In our main runs, with $N = 10$, this baseline already gives up to 5.1\% on the clock period (Section~\ref{sec:res-nulltuner}).
  \item \emph{Report the noise also as a change of the clock period.} The value $p^{\mathrm{eq}}$ tells the reader which real changes a single run can show.
  \item \emph{Use a margin for pass or fail decisions.} When the clock is within 1\% of the limit of the reference run, a new seed or new names often change the timing result; with 5\%, the changes almost disappear (Section~\ref{sec:res-fragile}).
\end{itemize}

\textbf{For the users and the developers of the flows.}
\begin{itemize}
  \item \emph{Fix and record all the inputs of a run.} Give the image by its digest and its platform, record the commits of all the tools (the official image of ORFS does not record the one of Yosys), and set the number of threads explicitly, because LibreLane takes it from the host by default (Section~\ref{sec:setup-ladder}). For an independent build, keep the source archives and turn off the remote cache of OpenROAD.
  \item \emph{Compare the design files, not all the output files.} Remove the metadata (versions, dates, and paths), keep the files that only check the design, such as the netlist extracted for LVS, outside the test, and hash the files after each stage to see where two runs become different.
  \item \emph{Make the flows easy to check.} Sort every list that comes from the file system, write the commit and the build of each tool into the outputs, and keep the metadata apart from the design.
\end{itemize}

\section{Conclusion}
\label{sec:conclusion}

Open RTL-to-GDS flows are reproducible but not robust. In our tests, with the same inputs, ORFS and LibreLane give the same metrics when we repeat a run, and when we change the state of the process, the threads, the build of the tools, or the CPU; the few files that change contain only metadata or databases. In pools of 11 runs, new seeds or new signal names move the effective clock period by up to 8.7\% (32\% with a rare seed) and the routed wirelength by up to 47\%, and they can change whether timing passes or fails near a margin. In our main runs, the best of 10 equivalent runs is up to 5.1\% better than the median run, although nothing real changes, and 7 of the 28 published results that we checked cannot be separated from this noise. Thresholds from 11 runs are uncertain, and usually too small.

So, a fixed seed gives a reproducible result, but not a reliable comparison. A method should be compared with its baseline on pairs of equivalent runs, and its gain should be reported together with the noise of the case. Our framework and our data are open~\cite{pilato2026code,pilato2026data}. In future work, we will study the noise at other versions and configurations of the flows, and we will extend the study to other flows.

\section*{Data and Code Availability}
The framework is available at \url{https://github.com/soclab-polimi/open-eda-repro} (tag \texttt{tcad-submission-v1}, MIT license)~\cite{pilato2026code}. The data of all the runs, the analysis files, and the input data of every figure and table, with the commands that regenerate them, are available at \url{https://doi.org/10.5281/zenodo.24771993} (CC BY 4.0 license)~\cite{pilato2026data}.

\section*{Acknowledgment}
ODE4EC-DIG is co-funded by the European Union under Grant Agreement No 101252715. The project is supported by the Chips Joint Undertaking and its members, including top-up funding by Austria, France, Germany, Greece, Hungary, Italy, Portugal, Spain, Sweden, and Switzerland. Views and opinions expressed are, however, those of the author only and do not necessarily reflect those of the European Union or the Chips Joint Undertaking. Neither the European Union nor the granting authorities can be held responsible for them.

\emph{Use of generative AI.} The author used Claude (Anthropic, Opus 5.5) to help write and improve the Python scripts that configure, run, and analyze the experiments, and the scripts that produce the figures and the tables. The author designed the study, checked the scripts, the data, and the statistical analyses, and takes full responsibility for the content of the paper.

\bibliographystyle{IEEEtran}
\bibliography{references}

\begin{IEEEbiography}[{\includegraphics[width=1in,height=1.25in,clip,keepaspectratio]{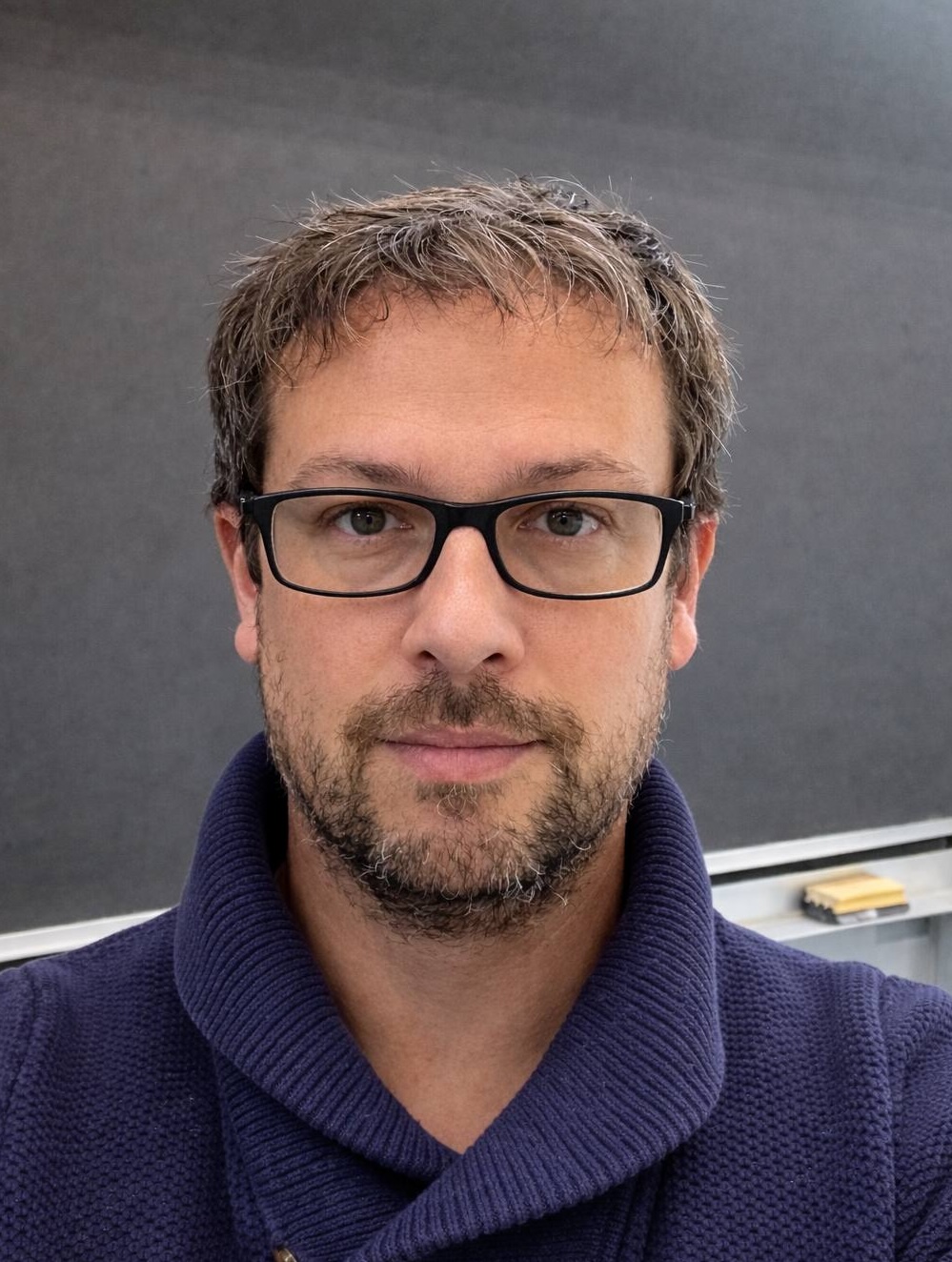}}]{Christian Pilato}
is an Associate Professor at Politecnico di Milano. He was a Postdoctoral Researcher at Columbia University and the University of Lugano and a Visiting Researcher at New York University, TU Delft, and Chalmers University of Technology. He received his Ph.D. in Information Technology from Politecnico di Milano in 2011.

His research focuses on heterogeneous architectures and, in particular, high-level synthesis, memory systems, hardware security, and open-source Electronic Design Automation (EDA) methodologies. He is currently the Coordinator of the ODE4EC-DIG project, funded by Chips JU, focused on open-source EDA flows for digital chip design. He was also the Scientific Coordinator of the H2020 EVEREST project.

He served as Program Chair for EUC 2014, ICCD 2022, SAMOS XXIII, ICCD 2023, and SAMOS XXIV, and as General Chair of ICCD 2024. He is an Associate Editor for IEEE TCAD and IEEE TVLSI.

He is a Senior Member of IEEE and ACM, a Member of HiPEAC and DISCOVER-US, and currently serves as Chair of ACM SIGDA.
\end{IEEEbiography}

\end{document}